\documentclass[11pt]{article}

\usepackage[preprint]{acl}

\usepackage{times}
\usepackage{latexsym}

\usepackage[T1]{fontenc}

\usepackage[utf8]{inputenc}

\usepackage{microtype}

\usepackage{inconsolata}

\usepackage{graphicx}

\usepackage{booktabs}
\usepackage{amsmath}
\usepackage{caption}
\usepackage{subcaption}

\usepackage{tikz}
\usepackage[edges]{forest}
\usepackage{array}
\usepackage{tabularx}
\usepackage{multirow}
\usepackage{amsthm}
\usepackage{comment}
\usepackage{tikzscale}
\usetikzlibrary{shapes.geometric, arrows.meta, positioning, calc}
\usepackage[dvipsnames]{xcolor} %
\usepackage{graphicx}
\usetikzlibrary{ matrix,      %
                 fit,         %
                 positioning, %
               }

\usepackage{pifont}
\usepackage{longtable}
\usepackage{tabularx} %
\usepackage{multirow}
\usepackage{booktabs} %
\usepackage{tikz}
\usepackage[T1]{fontenc}
\usetikzlibrary{shapes.multipart, positioning, shadows, calc, fit, backgrounds}

\definecolor{titlecolor}{HTML}{2C3E50}
\definecolor{titlebg}{HTML}{3498DB}
\definecolor{reasoningbg}{HTML}{F39C12}
\definecolor{argtuebg}{HTML}{27AE60}
\definecolor{argfalsebg}{HTML}{E74C3C}
\definecolor{labelbg}{HTML}{8E44AD}
\definecolor{cardbg}{HTML}{FDFEFE}
\definecolor{bordercol}{HTML}{BDC3C7}
\definecolor{codebg}{HTML}{282C34}
\definecolor{keycolor}{HTML}{E06C75}
\definecolor{stringcolor}{HTML}{98C379}
\definecolor{bracketcolor}{HTML}{D19A66}
\definecolor{bracecolor}{HTML}{C678DD}
\definecolor{punctcolor}{HTML}{ABB2BF}
\definecolor{linenocolor}{HTML}{495162}
\definecolor{titlebarbg}{HTML}{21252B}

\title{Can Multi-Agent Systems Synthesize Knowledge through Discussions?\\Analyzing Argumentative Reasoning in Distributed Knowledge Settings}

\author{Jana Grimm \and Michael A. Hedderich \and Barbara Plank \\
  MaiNLP, Center for Information and Language Processing, LMU Munich, Germany \\
  Munich Center for Machine Learning (MCML), Munich, Germany\\
  \texttt{j.grimm@lmu.de, hedderich@cis.lmu.de, b.plank@lmu.de}
}

\begin{document}
\maketitle
\begin{abstract}
Language model-based multi-agent systems (MAS) have recently demonstrated performance gains over single-agent systems on knowledge-intensive tasks. However, current evaluations mostly assess MAS in settings that do not require knowledge synthesis, as each agent has complete knowledge to solve a task. We aim to bridge the gap of knowledge synthesis evaluation by proposing communication games, where agents must distinguish and relate their individual knowledge. Our approach realizes communication games by prompt-level discussions between agents. The results indicate that MAS with distributed knowledge do not consistently reach the performance of single agents holding complete knowledge. We investigate how deliberative discussions affect decision-making and hypothesize three factors to play a role: general argumentative reasoning, exploration of diverse solutions, and answer correctness. A manual analysis of the generated conversations shows that MAS already seem to use deliberative processes to some degree, by exchanging individual information, arguments, and potential solutions. To test our hypothesis, we systematically forward subsets of the conversation (e.g., arguments for correct solutions). The results under these manipulations suggest that only oracle information can help recover performance gains over single agents, while general argumentative reasoning and exploration only slightly affect the performance.
\end{abstract}

\section{Introduction}
\begin{figure}[t]
\begin{center}
\input{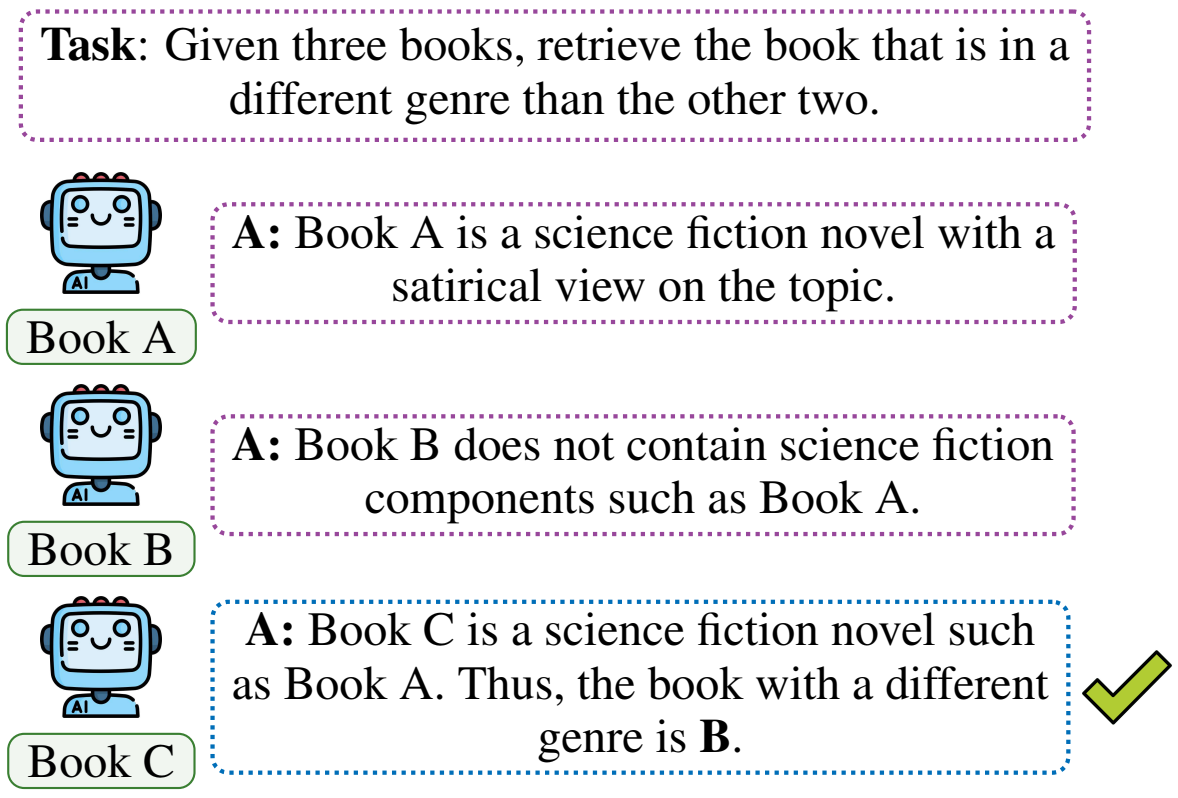}
\end{center}
\caption{
\textbf{Illustration of a distributed knowledge setting.} In the example above, the agents are required to differentiate books based on their genres. In distributed knowledge settings, each agent holds a subset of the knowledge needed to solve the task (here: one book per agent). The discussion can be used to synthesize dispersed knowledge.
}
\label{fig:dist}
\end{figure}
Recent experiments on knowledge-intensive tasks demonstrate performance gains of language model-based multi-agent systems (MAS) over single agents when engaging in discussions~\citep{du_improving_2024, kaesberg_voting_2025, shen_understanding_2025}. A commonly mentioned benefit of discussions is that agents can share diverse knowledge to improve decision-making~\citep{tseng_two_2024, li_improving_2024, ki_multiple_2025, chen2026the}. However, in most studies, the individual agents may have the complete knowledge to solve the task before interacting with other agents, which we refer to as \emph{complete knowledge settings}.\footnote{Complete knowledge settings are illustrated in Fig.~\ref{fig:comp_dist} in the Appendix.} These settings can be distinguished from \emph{distributed knowledge settings}, in which agents hold individual information that must be combined through discussions to solve a task, e.g., when collaboratively solving a task under restricted access to tools~\citep[Fig.~\ref{fig:dist},][]{li2026diverseevidencebetterforecasts, chen2026trainingllmsmultiagentcollaboration, fagin_reasoning_1996, xuan_multi-agent_2002, arima_psychology_2021, shapira_agents_2026}. MAS with distributed knowledge are required to perform \emph{knowledge synthesis}, which we refer to as the process of sharing and connecting dispersed knowledge into a coherent whole that is more than the sum of its parts~\citep{sunstein_infotopia_2006, xuan_multi-agent_2002, dankulov_dynamics_2015}.

We aim to bridge the knowledge-synthesis gap of MAS evaluation in distributed knowledge settings by introducing two variants of a communication game. Current communication games with distributed knowledge are not designed to study knowledge synthesis, e.g., Hanabi~\citep{bard_hanabi_2020} evaluates Theory-of-Mind reasoning \citep{zhang_perspective-taking_2012}. Thus, we propose two new communication games, where each agent receives parts of the information needed to solve the tasks. The goal of the games is to collect and then connect or distinguish the distributed information pieces. In particular, we aim to answer the following question:
\begin{description}
    \item \textbf{RQ1}: Can MAS synthesize distributed knowledge?
\end{description}
To study RQ1, we implement a discussion between LMs through which they could solve the game via sequential prompting. Our results show that distributed knowledge can lead to a decrease in performance compared to a single agent with complete knowledge, highlighting the importance of studying MAS not only in complete but also in distributed knowledge settings.

To better understand the performance decrease in distributed knowledge settings, we turn to the social science theory of \emph{deliberation}, which proposes that group members with the correct solution can convince others with arguments \citep{habermas_between_1999, sunstein_infotopia_2006, chen_reconcile_2024}. This form of deliberative decision-making could aid recovering performance gains, especially as we observe errors made under incomplete information, during a manual analysis of the generated conversations. Thus, we investigate the following question:
\begin{description}
    \item \textbf{RQ2}: What kind of argumentative reasoning impacts multi-agent decisions?
\end{description} 
In particular, we examine how the factors \emph{general argumentative reasoning} (F1), \emph{exploration} (F2), and \emph{correctness} (F3) affect deliberative decision-making. To test this, we systematically manipulate the conversation history, e.g., by forwarding only arguments for gold label predictions. Our findings suggest that the evaluated MAS recover performance gains over single agents with complete knowledge only in an oracle setting (F3). In contrast, predictions are less affected by general argumentative reasoning or exploration. This is surprising, as the generated conversations could be perceived as deliberative decision-making, as a manual conversation analysis shows that MAS exchange arguments. However, the minimal effect of argumentative reasoning on the intermediate and final predictions suggests that deliberation could remain merely on the surface-level.\footnote{Code and data are published on \href{https://github.com/mainlp/CollaborationLearning}{https://github.com/mainlp/CollaborationLearning}.}

\section{Related Work}\label{sec:rel_work}
\subsection{Multi-Agent Systems}
\citet{chen2026the} separate the field of MAS into multi-agent reinforcement learning (MARL) and LM-based MAS. One benefit of LMs is that they are highly generalizable, which makes LM-based MAS more adaptable than MARL to various environments, tasks, and agents without any further training~\citep{agashe_llm-coordination_2025, chen2026the}. Thus, LM-based MAS are becoming increasingly important, being incorporated into various applications, such as autonomous driving \citep{wu_multi-agent_2025}, ethical decision-making \citep{feng_modular_2024, keshmirian_many_2025}, and tool execution \citep{shapira_agents_2026}. In addition, coordination via natural language enables the integration of humans into the decision-making process~\citep{chen2026the}. 

LM-based MAS can be designed in various ways, using different model mixtures, communication topologies, or final answer aggregators, such as final answer agents or statistical measures~\citep[i.a.]{becker_mallm_2025, wang_anymac_2025, shen_understanding_2025, ki_multiple_2025, du_improving_2024}.

\subsection{Knowledge Synthesis}\label{subsec:syn_eval}
Games are widely adopted as a method to empirically evaluate distributed MAS~\citep{agashe_llm-coordination_2025, riedl_emergent_2026, lan_llm-based_2024, xu_exploring_2023}. However, the capabilities studied depend heavily on the game setup, e.g., Hanabi \citep{bard_hanabi_2020} evaluates Theory-of-Mind reasoning \citep{zhang_perspective-taking_2012}. In some cases, these games require that none or only partial information is exchanged \citep{bard_hanabi_2020, riedl_emergent_2026, agashe_llm-coordination_2025, xu_exploring_2023, lan_llm-based_2024}.

Evaluation studies on \emph{information asymmetry} also incorporate agents with diverse knowledge \citep{li2026diverseevidencebetterforecasts}. However, while some works analyze whether distributed information is shared, they neglect whether shared information is connected correctly \citep{li2026diverseevidencebetterforecasts, feng_modular_2024}. In addition, some information asymmetry benchmarks introduce misleading shared information, making it unclear whether failures stem from misleading information or a lack of knowledge synthesis capabilities \citep{li2026systematicfailurescollectivereasoning, chen2026trainingllmsmultiagentcollaboration}.

\citet{shapira_agents_2026} report a study explicitly designed to measure knowledge transfer in MAS. In a case study, they demonstrate a positive example of how two agents in different environments with varying skills can use discussions to collaboratively share knowledge and transfer it across their distributed environments. However, the design as a case study limits the scope to a single example, making the findings not generalizable. Most similar to our study, \citet{zhang2026silobenchscalableenvironmentevaluating} introduce Silo-Bench, a benchmark with distributed coding tasks for the evaluation of knowledge synthesis.

\subsection{Conversation Analysis}
Several studies suggest that the content of MAS conversations may affect performance on reasoning tasks across the factors of general reasoning, solution exploration, and prediction correctness~\citep{kaesberg_voting_2025, shen_understanding_2025, weng_as_2025, du_improving_2024}. For example, \citet{du_improving_2024} show that removing reasoning tokens from the conversation can lead to a performance loss; \citet{kaesberg_voting_2025} that critical reflection can enhance output diversity; and \citet{weng_as_2025} that sharing a higher amount of correct hypotheses, i.e., intermediate predictions, can improve the performance. In addition to that, \citet{chen_large_2024} show that single-agent performance can decrease under incomplete information when basing predictions on incorrect information. However, a principled investigation of the effects of general argumentative reasoning, exploration, and (oracle) correctness with distributed knowledge is still lacking.

Similar to our approach, \citet{lan_llm-based_2024} and \citet{xu_exploring_2023} manually analyze the conversation in communication games. However, as their focus lies in inter-agent dynamics, they identify which agent roles (e.g., leadership) emerge through the discussion, rather than which types of arguments are exchanged for knowledge synthesis.

\section{Methodology}
\subsection{Distributed Knowledge Setting}\label{subsec:task}
\paragraph{Criteria for knowledge synthesis evaluation}
We argue that the following criteria should be met to enable the \emph{evaluation of knowledge synthesis} in distributed knowledge settings:

\textbf{(C1) Individual information}: Each agent holds some unique information that is not known to the other agents before interacting, ensuring that the agents hold dispersed knowledge.

\textbf{(C2) Explicit boundaries}: The individual information of one agent is distinguishable from that of other agents. This criterion allows to define clear knowledge boundaries.

\textbf{(C3) Related information}: The information pieces are explicitly connected to each other.
This enables measuring synthesis capabilities, going beyond simply collecting information.

\paragraph{Communication games}
Based on the defined criteria, we design two communication games in which agents receive unique information pieces (C1). Only the provided information pieces are distributed among agents, due to a self-play setup, i.e., all agents hold the same parametric knowledge (C2). All information pieces are connected in a predetermined way. This connection needs to be identified to win the game (C3).

The goal of our first game, \textbf{BookDiff}, based on data from the CMU Book Summary Dataset~\citep{bamman_new_2013}, is to measure whether agents can differentiate distributed information pieces. In the game, we randomly assign one book title and its corresponding summary to each agent (C1\&C2) and require them to identify the book in the opposite genre (C3). 
For pre-processing, we map each book instance to two other instances: one of the same genre and one of a different genre. 
For our experiments, we select 1k samples from the created mappings as information sets. 

The second game, \textbf{StoryCon}, evaluates whether agents can make causal and temporal connections between distributed information pieces. Each agent receives one random sentence of a short story (C1\&C2). The goal is to reconstruct the original order of sentences in the story (C3).
We base this game on 1k samples from the ROCStories corpus~\citep{mostafazadeh_corpus_2016}, which consists of crowdsourced short commonsense stories written by humans. Each story spans five sentences.\footnote{In Appendix \ref{sec:dataset_details}, we show example instances for both data sources, describe the datasets and pre-processing method in detail, and analyze human performance on both tasks.}

\subsection{Multi-Agent System}\label{subsec:mas}
In this section, we describe the MAS setups. Following \citet{becker_mallm_2025}, we consider three main components of MAS: the incorporated agents, the discussion paradigm, and the decision protocol.

\paragraph{Agent}
We follow \citeposs{wang_anymac_2025} description of agents by defining each agent $A_t$ at timestep $t$ of a conversation $C$ by its language model (base$_t$), assigned role (role$_t$), and interaction history (state$_t$). We define the $state$ of the current conversation as a concatenation $concat(C_0, ..., C_{t-1})$ of all previous conversation answers generated by the agents. Furthermore, we replace the Tool$_t$ component in \citeposs{wang_anymac_2025} formalization with an individual information component (information$_t$). In our definition, this component can theoretically contain any information, e.g., also tool results.
The $information$ component is drawn from the set $I$, which contains the complete information needed to solve the overall tasks, e.g., all book titles with their summaries.

\paragraph{Discussion paradigm}
Following prior work, the conversation is realized via zero-shot prompting~\citep{xu_exploring_2023, lan_llm-based_2024, baltaji_conformity_2024}. Each conversational answer $O_t = A_t(P^{sys}_t, P_{t})$ is generated based on a system prompt $P^{sys}_t$ and the current prompt $P_t$.
Each agent receives the game description and role$_t$ in the system prompt $P^{sys}_t$. The start prompt $P_0$ includes the individual information$_t$ and instructs agents to start the conversation. The intermediate prompts $P_{0<t<max}$ include the conversation history (state$_t$), the agent's assigned individual information$_t$, and instructions to continue the current discussion. 

While we show in additional experiments in Appendix \ref{app:topology} that applying \emph{layered} and \emph{star} topologies can enhance performance by switching directly from distributed to complete knowledge, both topologies hinder studying how knowledge synthesis unfolds when distributed information is accumulated across multiple turns. Instead, we apply a \emph{chain} topology, i.e., sequential interactions.

\paragraph{Decision protocol}
The last prompted agent ($A_{max}$) is instructed to generate the final prediction in a specified output format (StoryCon: list of strings, BookDiff: book title in a different genre) based on the full conversation history state$_{max}$.
We include a final-answer agent to ensure output format correctness (see Appendix \ref{subsec:setup_reason}). 

\subsection{Setups}\label{subsec:setups}
Each setup incorporates 3 agents (1 per book) for BookDiff and 5 agents (1 per sentence) for StoryCon per conversation round. The maximum number of rounds is set to 2, based on the intuition that agents could collect the information in the first round and discuss potential solutions in the second round. As an additional stopping criterion, agents can generate the word \emph{STOP} after the first discussion round, which triggers the final answer agent.

We conduct the experiments with three open-weight models, two reasoning models Qwen3-8B and Qwen3-32B \citep{yang_qwen3_2025} and one instruction-tuned model Llama-3.1-8B-Instruct (Llama3-8B; \citealp{grattafiori_llama_2024}).\footnote{We describe the agency of the models based on the agent profiles introduced by \citet{kasirzadeh2025characterizingaiagentsalignment} in Appendix~\ref{subsec:agent_profile}.}

We compare a basic MAS configuration (\verb|Base|) and an \verb|Improved| setup as outlined next.

For \textbf{\texttt{Base}}, we use the same system prompt for each agent by removing role descriptions. The final answer agent does not receive the complete information $I$ but only the conversation history.

The \textbf{\texttt{Improved}} setup enhances the \verb|Base| setup according to the findings of recent work~\citep{du_improving_2024, weng_as_2025, yu_table-critic_2025, guo_temporal_2025, madaan_self-refine_2023, cao_multi2_2025}. By comparing both setups, we can measure whether guidelines based on complete knowledge could be transferred to distributed knowledge settings.
We follow \citet{du_improving_2024} and incorporate role-playing, as they show that it can improve performance on knowledge tasks. As suggested by prior work, we instruct agents to critically reflect on the suggestions of other agents and include a \emph{critic} role to strengthen the robustness of agents against error propagation~\citep{weng_as_2025, yu_table-critic_2025, guo_temporal_2025, madaan_self-refine_2023}.
We provide the final answer agent with the complete information $I$, as \citet{cao_multi2_2025} find that access to the original input can improve performance on multi-document summarization.

\subsection{Baselines}\label{subsec:baselines}
We compare the MAS setups against lower and upper bounds. The lower bound indicates performance when selecting a random sentence order or book title. Hence, if MAS outperform the lower baseline, this would suggest that LMs have some ability to connect dispersed knowledge.

The upper bound consists of a single agent with complete information, which mirrors the final answer agent in the \verb|Improved| setup without the conversation history. This setup reflects the expected MAS performance for connecting distributed information pieces after perfectly collecting them.

\subsection{Metrics}\label{subsec:metrics}
Our primary metric is accuracy. For BookDiff, accuracy measures the fraction of instances for which MAS correctly identify a book as belonging to a different genre. For StoryCon, we report the macro-accuracy, i.e., the average accuracy of sentences in the correct position per instance.

For the experiments in §\ref{sec:inf_impact}, we also report the micro-precision per conversational turn. To calculate micro precision, we divide the number of correct hypotheses in all model outputs at turn $t$ by the total number of hypotheses at $t$. Appendix \ref{sec:model_details} provides a detailed description of our methodology.

\section{Can Multi-Agent Systems Synthesize Dispersed Knowledge?}\label{sec:dist_results}
\begin{figure}[t]
\begin{center}
\includegraphics[width=0.8\columnwidth,trim=0.4cm 0.4cm 0.cm 0.3cm, clip]{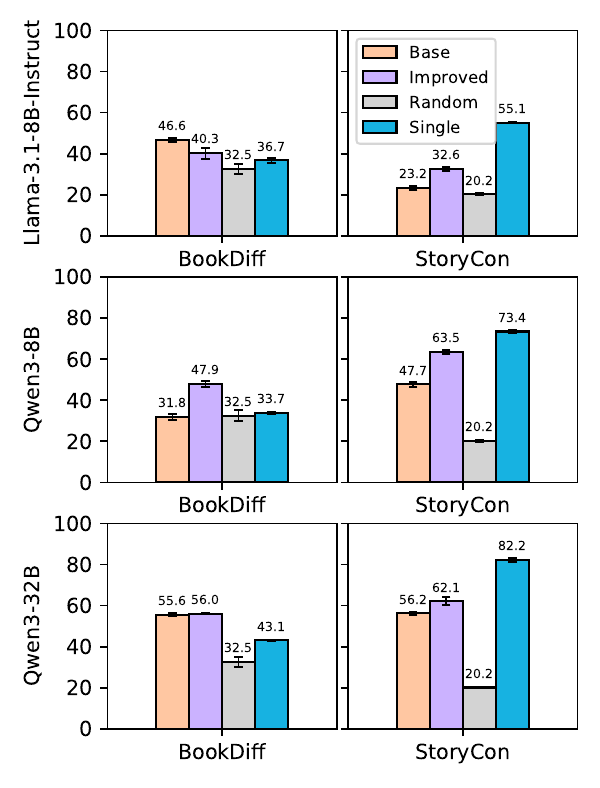}
\end{center}
\caption{
\textbf{MAS performance on knowledge synthesis.} Average accuracy over three runs of MAS based on Llama3-8B, Qwen3-8B, and Qwen3-32B on StoryCon and BookDiff compared to a single agent and a random baseline. We report the numerical values of the standard deviation in Appendix~\ref{app:std}.
}
\label{fig:dist_base}
\end{figure}

\begin{table}[]
\centering
\small
\resizebox{\columnwidth}{!}{%
\begin{tabular}{@{}llrrr@{}}
\toprule
         &                         & \multicolumn{2}{c}{Qwen3-8B}                                        & \multicolumn{1}{c}{Qwen3-32B}           \\
         &                         & \multicolumn{1}{c}{BookDiff}         & \multicolumn{1}{c}{StoryCon} & \multicolumn{1}{c}{BookDiff}            \\ \midrule
Improved & w/ all methods          & 46.50\scriptsize{$\pm1.22$}          & 59.46\scriptsize{$\pm0.73$}  & 56.00\scriptsize{$\pm0.17$}             \\
         & w/o complete knowledge  & 46.93\scriptsize{$\pm0.58$}          & \underline{55.91}\scriptsize{$\pm0.53$}  & \underline{55.90}\scriptsize{$\pm0.50$} \\
         & w/o role-playing        & 47.03\scriptsize{$\pm0.70$}          & \textbf{60.55}\scriptsize{$\pm0.89$}  & 56.63\scriptsize{$\pm0.81$}             \\
         & w/o critic role         & \textbf{49.60}\scriptsize{$\pm0.98$} & \underline{59.35}\scriptsize{$\pm0.69$}  & \underline{54.67}\scriptsize{$\pm1.06$} \\
         & w/o critical reflection & 47.73\scriptsize{$\pm0.64$}          & \underline{54.44}\scriptsize{$\pm1.34$}  & \textbf{57.70}\scriptsize{$\pm0.53$}    \\ \midrule
Base &
  \begin{tabular}[c]{@{}l@{}}w/o complete knowledge\\ w/o role-playing\\ w/o critic role\\ w/o critical reflection\end{tabular} &
  \underline{35.00}\scriptsize{$\pm0.75$} &
  \underline{33.53}\scriptsize{$\pm1.01$} &
  \underline{55.60}\scriptsize{$\pm0.60$} \\ \bottomrule
\end{tabular}%
}
\caption{\textbf{Ablation study} for each method incorporated in the \texttt{Improved} setup. We report the mean accuracy and standard deviation over three runs of Qwen3-8B and Qwen3-32B. The best performance per model is marked in bold and ablations that yield a lower performance than \texttt{Improved} are underlined. We describe the configuration for each setup in Appendix \ref{app:ablations}.}
\label{tab:ablation}
\end{table}

\autoref{fig:dist_base} shows that MAS with distributed knowledge yield conflicting results. For StoryCon (right), the \verb|Base| and \verb|Improved| setups achieve lower performance than the single agent. Instead, for BookDiff (left), the \verb|Base| and \verb|Improved| setups outperform the single-agent setup (except Qwen3-8B in \verb|Base|). This is further supported by a paired bootstrap test with Bonferroni correction \citep[$\alpha < 0.00069$; ][]{efron_introduction_1994}, which yields that the mean accuracy distribution of the single agent is significantly lower than that of the \verb|Base| setups for Llama3-8B and Qwen3-32B, and of the \verb|Improved| setups for Qwen3-8B and Qwen3-32B (see also Appendix \ref{app:significance}).\footnote{Please note that we match the compute of the single agent and MAS setups for StoryCon (see Appendix \ref{app:implementation_details}).} Furthermore, the random baseline (grey bar) for BookDiff and StoryCon is outperformed by both MAS setups and all models (except Qwen3-8B in \verb|Base| for BookDiff). Our investigation of the impact of argumentative reasoning on performance in §\ref{sec:inf_impact} surfaces one potential explanation for these conflicting results, namely that there is a higher probability for BookDiff than for StoryCon to randomly predict the gold label under incomplete information.

The results also suggest that configuration improvements could be transferred to some, but not all, distributed knowledge settings. The \verb|Improved| setup outperforms the \verb|Base| setup across models and tasks (except Llama3-8B on BookDiff). In addition, in \autoref{tab:ablation}, we show that \verb|Improved| can outperform \verb|Base| also when ablating the complete knowledge of the final answer agent. 

However, the experimental results also indicate that configuration improvements alone are not sufficient for distributed knowledge, as the \verb|Improved| setup does not match single-agent performance on StoryCon for all models (Fig.~\ref{fig:dist_base}). In addition, not all ablations lead to a decrease in performance (Tab.~\ref{tab:ablation}). Other than current work suggests \citep[i.a.]{du_improving_2024, riedl_emergent_2026, weng_as_2025}, removing role descriptions or instructions to critically reflect on shared statements can improve the performance over the non-ablated \verb|Improved| setup for BookDiff. 
This raises the question of whether other factors than configuration improvements, such as the conversation, might affect MAS decision-making in distributed settings.

\section{Which Argumentative Reasons Impact Multi-Agent Decisions?}\label{sec:inf_impact}
In Section \ref{sec:dist_results}, we established that MAS in distributed knowledge settings do not consistently show performance gains over single agents with complete knowledge. In addition, we showed that improvements for agent configurations can improve MAS performance for knowledge synthesis tasks, but have not yet recovered single-agent performance for StoryCon. 

In the social sciences, deliberation is proposed as a communication form that uses argumentation to reach collective decisions under dispersed knowledge. The intuition is that group members knowing the correct solution can convince others via arguments \citep{habermas_between_1999, sunstein_infotopia_2006, chen_reconcile_2024}. As decisions under incomplete information might introduce errors, we base our experimental setup on deliberation theory, analyzing whether argumentative reasoning can aid distributed MAS. We first conduct a manual analysis to examine whether deliberation could be present in the generated conversations and to identify potential factors that could impact the decision-making, which serve as a qualitative inspiration for further quantitative analyses (§\ref{subsec:man_conv_anal}). Then, we perform a quantitative study that analyses how varying factors of argumentative reasoning affect decision-making in MAS (§\ref{sec:args_hypos}-\ref{subsec:corr}).

\subsection{Conversation Analysis}\label{subsec:man_conv_anal}
\begin{figure*}[t]
    \begin{center}
    \input{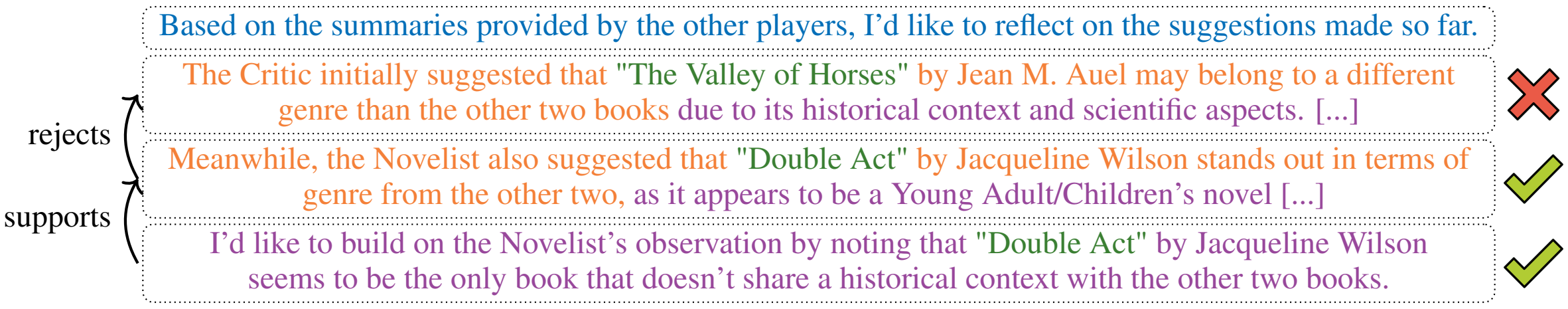}
    \end{center}
    \caption{\textbf{Example of our conversational analysis} for an output at turn \emph{t} of Llama-3.1-8B-Instruct for BookDiff. We identify four types of statements: coordination (blue), hypotheses (orange), information (green), and arguments (purple). These statements might affect collective decisions based on the use of argumentative reasoning (orange vs. purple), the correctness of the proposed solutions (right), and the exploration of diverse solutions (left).}
    \label{fig:conv_anal}
\end{figure*}
To investigate whether deliberation may be present in the generated conversations, one of the authors manually annotated 18 conversations (3 per model and task) derived from the \verb|Improved| setup. To measure inter-annotator agreement, we collect annotations for the generated conversations from a second hired annotator, using the identified labels from the first annotator. The annotations yield substantial agreement with a second annotator (Cohen's Kappa: 0.72, Appendix \ref{app:iaa}).
As the example in \autoref{fig:conv_anal} shows, MAS conversations suggest that, to some degree, decisions may be based on deliberation, as they share the input information, hypotheses about possible task solutions, and arguments for hypotheses.\footnote{As shown in the detailed description of the manual analysis in Appendix \ref{app:conv_anal}, we also find other components, e.g., general reasoning about the individual information.} Based on this, we hypothesize that the decision-making may be affected by three factors: \emph{general argumentative reasoning} (F1), \emph{exploration} (F2), and \emph{correctness} (F3). General argumentative reasoning defines whether the model generates arguments to explain a stated hypothesis. Correctness describes whether a hypothesis matches the gold label or whether an argument refers to a gold label hypothesis. Exploration defines whether diverse solutions are considered by sharing contradictory arguments and hypotheses. 

In the following sections, we conduct a quantitative analysis that investigates the impact of each factor on the decision-making process in distributed knowledge settings. We change the output format of the previous experiments and require the agents in the \verb|Improved| setup to create a structured JSON-like object that contains the information piece, reasoning about the information, the model's current prediction, and arguments for each possible label. Using these structured outputs, we manipulate the conversation history by including only parts of the generated output in $state_{t+1}$.\footnote{An example is provided in Appendix \ref{app:quan_conv_analysis}.}

\subsection{General Argumentative Reasoning (F1)}\label{sec:args_hypos}
\paragraph{Setup}
The factor \emph{general argumentative reasoning} investigates whether the exchange of arguments can affect MAS performance in distributed settings. This could improve performance as agents could ``convince'' other agents with arguments to correct potentially incorrect hypotheses. To examine this, we manipulate the conversation history as follows:
\begin{tikzpicture}
[
arrow/.style={->, thick},
darrow/.style={<->, thick},
box/.style={draw, rounded corners=3pt,align=center, font = \small, inner ysep = 2pt, outer xsep = 0.05cm},
bluebox/.style={box, draw = NavyBlue, fill = NavyBlue!5, thick, densely dotted, font = \small, minimum width = \columnwidth},
purplebox/.style={box, draw = Purple, fill=Purple!5,  thick, densely dotted, font = \small, minimum width = \columnwidth},
orangebox/.style={box, draw = Orange, fill=Orange!5,  thick, densely dotted, font = \small, minimum width = \columnwidth},
graybox/.style={box, draw=gray, fill=gray!5,  thick, densely dotted, font = \small, minimum width = \columnwidth}
]
\node[purplebox] (args) [font=\small, inner ysep = 3pt] {\textbf{Args}: forwarding all arguments, no hypotheses};
\node[orangebox] (hypo) [below = 0.05cm of args, font=\small, inner ysep = 3pt] {\textbf{Hypo}: forwarding hypotheses, no arguments};
\node[bluebox] (full) [below = 0.05cm of hypo, font=\small, inner ysep = 3pt] {\textbf{Full}: forwarding hypotheses and arguments};
\end{tikzpicture}
To ensure that the effect of argumentative reasoning is measured on \emph{relating} information pieces, rather than on sharing hallucinated information, we provide agents with the ground truth individual information of all prior agents. In addition, we introduce the \emph{complete knowledge boundary} (CKB), i.e., the turn at which all individual information is shared, to analyze performance changes when shifting from distributed (before CKB) to complete knowledge (after CKB). The CKB is reached with the end of the first conversation round (BookDiff:~$t_2$, StoryCon: $t_4$).\footnote{Please note that this experimental design can introduce variations in the conversation length and the number of forwarded arguments across experimental comparisons. However, a Pearson correlation analysis yields that these effects are not statistically significant (see Appendix \ref{app:additional_stats}).}

\paragraph{Findings}
\begin{table}[]
\centering
\resizebox{\columnwidth}{!}{%
\begin{tabular}{@{}llrrrrrr@{}}
\toprule
 &
   &
  \multicolumn{2}{c}{Llama-3.1-8B-Instruct} &
  \multicolumn{2}{c}{Qwen3-8B} &
  \multicolumn{2}{c}{Qwen3-32B} \\ \midrule
 &
   &
  \multicolumn{1}{c}{BookDiff} &
  \multicolumn{1}{c}{StoryCon} &
  \multicolumn{1}{c}{BookDiff} &
  \multicolumn{1}{c}{StoryCon} &
  \multicolumn{1}{c}{BookDiff} &
  \multicolumn{1}{c}{StoryCon} \\ \midrule
 &
  Single &
  36.73*\scriptsize{$\pm1.36$} &
  55.10*\scriptsize{$\pm0.31$} &
  33.70*\scriptsize{$\pm0.56$} &
  73.43*\scriptsize{$\pm0.51$} &
  43.10*\scriptsize{$\pm0.35$} &
  82.15*\scriptsize{$\pm1.05$} \\ \midrule
\multicolumn{1}{c}{F1} &
  Hypo &
  39.10\scriptsize{$\pm0.17$} &
  \textbf{43.39}\scriptsize{$\pm0.82$} &
  41.03\scriptsize{$\pm0.98$} &
  68.09*\scriptsize{$\pm0.24$} &
  53.60\scriptsize{$\pm0.61$} &
  72.26*\scriptsize{$\pm0.58$} \\
\multicolumn{1}{c}{} &
  Full &
  \textbf{40.70}\scriptsize{$\pm0.26$} &
  38.92\scriptsize{$\pm0.84$} &
  41.00\scriptsize{$\pm0.69$} &
  67.83\scriptsize{$\pm0.80$} &
  53.13\scriptsize{$\pm0.70$} &
  73.71\scriptsize{$\pm1.04$} \\
\multicolumn{1}{c}{} &
  Args &
  38.27\scriptsize{$\pm1.33$} &
  39.45\scriptsize{$\pm1.19$} &
  \textbf{44.03}\scriptsize{$\pm0.65$} &
  \textbf{70.04}\scriptsize{$\pm0.66$} &
  \textbf{55.07}\scriptsize{$\pm1.10$} &
  \textbf{75.69}\scriptsize{$\pm0.78$} \\ \midrule
F2 &
  Reject &
  \textbf{40.00}\scriptsize{$\pm1.04$} &
  \textbf{39.60}\scriptsize{$\pm0.84$} &
  \textbf{45.17}\scriptsize{$\pm0.87$} &
  \textbf{68.79}\scriptsize{$\pm0.95$} &
  \textbf{56.33}\scriptsize{$\pm0.91$} &
  \textbf{75.75}\scriptsize{$\pm0.87$} \\
 &
  Support &
  39.93\scriptsize{$\pm1.33$} &
  37.44\scriptsize{$\pm0.59$} &
  43.73\scriptsize{$\pm0.23$} &
  68.23\scriptsize{$\pm0.96$} &
  54.13\scriptsize{$\pm0.47$} &
  74.79\scriptsize{$\pm1.17$} \\ \midrule
F3 &
  Correct &
  \textbf{51.37}\scriptsize{$\pm0.57$} &
  \textbf{75.45}\scriptsize{$\pm0.49$} &
  \textbf{80.67}\scriptsize{$\pm0.70$} &
  \textbf{81.45}\scriptsize{$\pm0.74$} &
  \textbf{76.50}\scriptsize{$\pm2.36$} &
  \textbf{93.78}\scriptsize{$\pm0.29$} \\
 &
  Incorrect &
  32.13*\scriptsize{$\pm1.42$} &
  30.81*\scriptsize{$\pm0.55$} &
  25.43*\scriptsize{$\pm0.49$} &
  64.81*\scriptsize{$\pm1.59$} &
  40.07*\scriptsize{$\pm1.10$} &
  70.2*\scriptsize{$\pm1.55$} \\ \bottomrule
\end{tabular}%
}
\caption{\textbf{Mean accuracy and standard deviation of MAS under manipulated conversations} for three runs based on Llama-3.1-8B-Instruct, Qwen3-8B, and Qwen3-32B. The stars indicate setups with a significantly lower accuracy than the compared setup according to a paired bootstrap test with Bonferroni correction (\texttt{Hypo}$<$\texttt{Args}, \texttt{Support}$<$\texttt{Reject}, \texttt{Incorrect}$<$\texttt{Correct}, \texttt{Single}$<$\texttt{Correct}). The best results for each dataset and experiment set (separated by horizontal lines) are marked in bold.}
\label{tab:args_hypos}
\end{table}

\begin{figure}[th!]
     \centering
     \begin{subfigure}{\columnwidth}
         \centering
         \includegraphics[width=0.8\columnwidth,trim=0.4cm 0.4cm 0.4cm 0.4cm, clip]{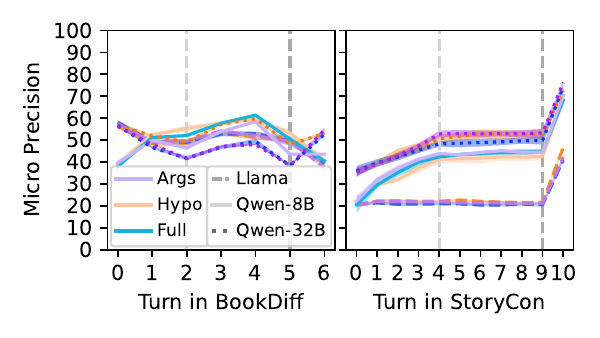} 
         \caption{F1: Gen. argumentative reasoning}
         \label{fig:args_hypos}
     \end{subfigure}
     \hfill
     \begin{subfigure}{\columnwidth}
         \centering
         \includegraphics[width=0.8\columnwidth,trim=0.4cm 0.4cm 0.4cm 0.4cm, clip]{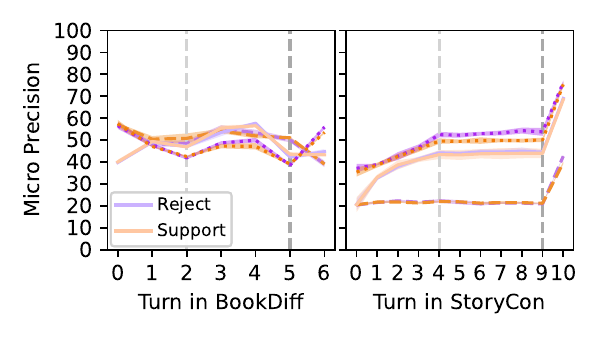}
         \caption{F2: Exploration}
         \label{fig:explore}
     \end{subfigure}
     \hfill
     \begin{subfigure}{\columnwidth}
         \centering
         \includegraphics[width=0.8\columnwidth,trim=0.4cm 0.4cm 0.4cm 0.35cm, clip]{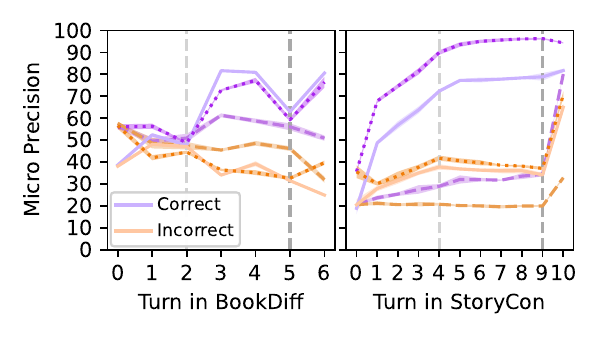}
         \caption{F3: Correctness}
         \label{fig:correct}
     \end{subfigure}
        \caption{\textbf{Micro precision per conversational turn} for Llama-3.1-8B-Instruct, Qwen3-8B, and Qwen3-32B. The light-gray line marks the CKB, the dark-gray line the final answer agent. We report average micro precision across three runs with a shaded error bar representing the standard deviation.}
        \label{fig:three graphs}
\end{figure}

The results in \autoref{tab:args_hypos} suggest that general argumentative reasoning may be beneficial for the reasoning models Qwen3-8B and Qwen3-32B to some degree, while having no or negative effects on the performance of the instruction-tuned model Llama3-8B. For Qwen3-8B and Qwen3-32B, the accuracy of \verb|Args| is higher than that of \verb|Hypo| and \verb|Full|. In addition, a paired bootstrap test yields that the performance for both Qwen-models in the \verb|Hypo| setup is significantly lower than for \verb|Args| on StoryCon, but not on BookDiff. The intermediate precision for Qwen3-8B and Qwen3-32B suggests that both models could have stronger defeasible reasoning capabilities than Llama3-8B, i.e., performing reasoning about prior beliefs in light of new information \citep[Fig.~\ref{fig:args_hypos};][]{koons_defeasible_2017, rudinger_thinking_2020}. When more individual information is gathered ($t$:0$\rightarrow$CKB), we observe an increase in performance for Qwen3-8B and Qwen3-32B but no performance changes for Llama3-8B on StoryCon. 
However, the defeasible reasoning capabilities of Qwen3-8B and Qwen3-32B might be affected by the conversation length, as performance for BookDiff decreases again after $t_4$.

The results also suggest that general argumentative reasoning cannot aid recovering the performance gains over the single agent. For StoryCon, the performance of \verb|Args| does not reach the single agent for all models. Furthermore, forwarding arguments and hypotheses in the conversation (\verb|Full|) yields the lowest accuracy among tasks and models (except for Llama3-8B on BookDiff and Qwen3-32B on StoryCon).
In addition, \autoref{fig:args_hypos} shows that there are only small differences between the intermediate precision of \verb|Hypo|, \verb|Full|, and \verb|Args| for all models on StoryCon.

A potential explanation for the high performance at $t_0$ in BookDiff for Llama3-8B and Qwen3-32B could be that the models only predict whether the first book is in a different genre. This is a binary choice, which increases the probability of making the correct prediction to 50\%. In addition, the initial prediction might reflect some form of model bias towards specific labels \citep{fei-etal-2023-mitigating}, which could also explain the performance differences between Qwen3-8B to the other two models at $t_0$. In addition, we find that the performance shifts for the final answer agent in \autoref{fig:args_hypos} might arise from differences in the output format as discussed in detail in Appendix \ref{app:eval}.

\subsection{Exploration (F2)}\label{sec:explore}
\paragraph{Setup}
The factor \emph{exploration} investigates whether argumentative reasoning about diverse solutions affects performance. This could improve performance in knowledge synthesis by generating arguments that contradict potentially incorrect hypotheses made under incomplete information. To measure the effect of exploration, we forward only the following arguments in state$_t$:\\
\begin{tikzpicture}
[
arrow/.style={->, thick},
darrow/.style={<->, thick},
box/.style={draw, rounded corners=3pt,align=center, font = \small, inner ysep = 2pt, outer xsep = 0.05cm},
purplebox/.style={box, draw = Purple, fill=Purple!5,  thick, densely dotted, font = \small, minimum width = \columnwidth},
orangebox/.style={box, draw = Orange, fill=Orange!5,  thick, densely dotted, font = \small, minimum width = \columnwidth},
graybox/.style={box, draw=gray, fill=gray!5,  thick, densely dotted, font = \small, minimum width = \columnwidth}
]
\node[purplebox] (reject) [font=\small, inner ysep = 3pt] {\textbf{Reject}: forwarding arguments against the last hypothesis};
\node[orangebox] (support) [below = 0.05cm of reject,font=\small, inner ysep = 3pt] {\textbf{Support}: forwarding arguments for the last hypothesis};
\end{tikzpicture}
\paragraph{Findings}
The results in \autoref{tab:args_hypos} show that contradictory arguments can have a slightly positive effect on the accuracy of all three models. However, a paired bootstrap test reveals that the performance of \verb|Support| is not significantly lower than \verb|Reject|. In addition, there are no apparent differences between the intermediate precision of \verb|Support| and \verb|Reject| per model for both tasks (Fig.~\ref{fig:explore}).

\subsection{Correctness (F3)}\label{subsec:corr}
\paragraph{Setup}
\emph{Correctness} assesses whether arguments for incorrect predictions under incomplete information could adversely affect MAS performance in distributed settings. To measure the effect of oracle correctness, we forward arguments referring to correct or incorrect hypotheses based on gold labels:\\
\begin{tikzpicture}
[
arrow/.style={->, thick},
darrow/.style={<->, thick},
box/.style={draw, rounded corners=3pt,align=center, font = \small, inner ysep = 2pt, outer xsep = 0.05cm},
purplebox/.style={box, draw = Purple, fill=Purple!5,  thick, densely dotted, font = \small, minimum width = \columnwidth},
orangebox/.style={box, draw = Orange, fill=Orange!5,  thick, densely dotted, font = \small, minimum width = \columnwidth},
graybox/.style={box, draw=gray, fill=gray!5,  thick, densely dotted, font = \small, minimum width = \columnwidth}
]
\node[purplebox] (correct) [font=\small, inner ysep = 3pt] {\textbf{Correct}: forwarding arguments for correct hypotheses};
\node[orangebox] (incorrect) [below = 0.05cm of correct,font=\small, inner ysep = 3pt] {\textbf{Incorrect}: forwarding arguments for incorrect hypotheses};
\end{tikzpicture}
\paragraph{Findings}
We find that Llama3-8B, Qwen3-8B, and Qwen3-32B outperform the single-agent baseline on StoryCon only in the oracle \verb|Correct| setup (Tab.~\ref{tab:args_hypos}). A paired bootstrap test yields that the single agent and the \verb|Incorrect| setup reach a significantly lower accuracy than the \verb|Correct| setup. The intermediate precision consistently rises before and after the CKB for all three models on StoryCon (Fig.~\ref{fig:correct}).
For BookDiff, the \verb|Correct| setup yields the highest final and intermediate performance (after CKB) for all three models and setups. Ablation experiments in Appendix \ref{app:topology} also show the highest performance for three different topology configurations of the \verb|Correct| setup for Qwen3-32B. 

The results also suggest that agents do not fully converge on the shared arguments. The performance for the \verb|Incorrect| setup is not zero, and the intermediate precision of the \verb|Incorrect| setup remains stable for StoryCon. For BookDiff, the performance of the \verb|Correct| setup decreases for Qwen3-8B and Llama3-8B from $t_3$ and for Qwen3-32B from $t_4$ onward, even though the agents are provided with oracle information. 

In conclusion, the experimental results indicate that distributed MAS recover performance gains over a full-information single agent baseline only with oracle-selected arguments, rather than with increased general argumentative reasoning or explorations of diverse predictions. 

\section{Analysis}
The experimental results in §\ref{sec:dist_results}-\ref{sec:inf_impact} suggest that the performance gains of LM-based MAS over a full-information single agent for BookDiff can be recovered for StoryCon only when providing LMs with oracle-selected arguments. To investigate whether other factors could explain these performance differences between both games, we analyze human label variation, surface-level conversation differences, such as length, and argument faithfulness.

\textbf{Human label variation:}
One potential reason for the performance differences could be that there is more than a single gold standard for ordering the stories in StoryCon, making it harder to predict the gold label provided by ROCStories \citep{mostafazadeh_corpus_2016}. However, a human study in Appendix \ref{app:human_anno} contradicts this hypothesis, as (i) both tasks are solvable by humans, (ii) StoryCon (90.67\%) yields a higher human performance than BookDiff (82.00\%), similar to the performance of single agents (Fig.~\ref{fig:dist_base}), and (iii) StoryCon yields a higher inter-annotator agreement than BookDiff (Cohen's Kappa: 84.83 for StoryCon, 57.83 for BookDiff). In addition, on 25 samples with perfect human accuracy, Qwen3-32B yields an accuracy of 71.2\% (Tab.~\ref{tab:no_var} in Appendix \ref{app:variation}), similar to the accuracy of 72.26\% on samples with variation (Tab.~\ref{tab:args_hypos}).

\textbf{Surface-level conversation differences:}
Another potential reason for the performance differences could be that the generated conversations vary on the surface-level. Thus, we conduct a Pearson correlation analysis with Bonferroni correction, testing the impact of the length of the final conversation history, the percentage of conversations stopped early, the number of forwarded arguments, and the number of arguments containing gold labels on the final accuracy per task in Appendix \ref{app:additional_stats}. The analysis suggests that there is no significant impact of these factors for both datasets, except for early stopping for Qwen3-8B on StoryCon. However, in Appendix \ref{app:ablations}, we show that ablating early stopping only leads to a slight improvement for the \verb|Base| setup (+2.37 pp) and a slight decrease in performance for the \verb|Improved| setup (-0.46 pp) Qwen3-8B on StoryCon.

\textbf{Argument faithfulness:}
Another potential explanation could be that LMs generate more faithful arguments for BookDiff than for StoryCon. To analyze argument faithfulness, we assess whether a human annotator (one of the authors) can infer the supported labels when provided only with the arguments themselves on 100 arguments per game and model (see Appendix \ref{app:arg_faith}). The results show no clear tendency for more faithful arguments for one of the games, as Qwen3-32B generates faithful arguments for both games (StoryCon: 89\%, BookDiff: 90\%), Llama3-8B more faithful arguments for StoryCon (62\%) than for BookDiff (48\%) and Qwen3-8B less faithful arguments for StoryCon (71\%), than for BookDiff (88\%).

Our extended analyses on human label variation, surface-level conversation differences, and argument faithfulness yield no strong evidence that would explain the performance differences in §\ref{sec:dist_results}-\ref{sec:inf_impact}.

\section{Discussion and Future Work}
In our experiments, we shift the evaluation from complete to distributed knowledge settings and find that zero-shot prompted MAS seem to lack knowledge-synthesis capabilities, even for simple tasks such as ordering sentences. Analyzing the conversation reveals that, even though MAS seem to use deliberative decision-making, \emph{argumentative reasoning} or \emph{exploration} could affect MAS performance less than oracle \emph{correctness}. %
Reliance on oracle correctness could affect the success of MAS in settings with distributed knowledge, e.g., when each agent has restricted access to different tools. This highlights the need to further investigate knowledge synthesis and deliberation in MAS.

Even though the performance of MAS with distributed knowledge does not yet match that of a full-information single agent baseline for StoryCon, LM-based MAS could still be a valuable approach for knowledge synthesis tasks. As discussed in §\ref{sec:inf_impact}, deliberation could, in theory, provide a means to improve MAS performance on knowledge synthesis tasks. Reasoning models, such as Qwen3-8B and Qwen3-32B, could be a first step in this direction, as our experiments provide some evidence that argumentative reasoning could enhance final answer performance. Thus, we suggest that future developments of LM-based agents should actively improve argumentative reasoning capabilities.
\section{Conclusion}
In this work, we evaluate knowledge synthesis in LM-based MAS. We introduce two communication games in which agents are required to connect or distinguish distributed information. We find that the performance of MAS with distributed knowledge does not consistently match that of a single agent with complete knowledge. To aid recovering the performance loss, we draw on \emph{deliberation} theory for human groups. From a manual analysis of the generated conversations, we hypothesize that the factors \emph{general argumentative reasoning}, \emph{exploration}, and \emph{correctness} may influence decision-making in distributed knowledge settings. We test this hypothesis by manipulating the conversation history, showing that MAS performance is largely affected by guiding intermediate decisions with oracle information. In contrast, even though MAS seem to use deliberative discussions, argumentative reasoning, and exploration only slightly affect the predictions. %
Inspired by deliberation theory, we propose that future work enhances the argumentative reasoning capabilities of LM-agents to overcome this issue.

\section*{Limitations}
In this work, we investigate knowledge synthesis in LM-based MAS. We evaluate one common version of zero-shot-prompted MAS. However, as the ablation study in §\ref{sec:dist_results} demonstrates, even small variations between MAS configurations can lead to performance differences. Thus, we highly encourage future work to investigate knowledge synthesis and the effect of argumentative reasoning in other MAS configurations. Thus, we do not claim that the observed findings hold for every MAS setup. Instead, we aim to raise awareness of knowledge synthesis evaluation, propose a possible approach to this issue, discuss potential implications for MAS applications, and provide a direction for future work. 

The proposed communication games measure knowledge synthesis end-to-end. This facilitates measuring performance when transforming dispersed, individual information into related information units. While we estimate the expected performance for identifying the relations between information pieces for single agents, we do not analyze the single-agent performance for sharing dispersed information. However, this could also affect the performance, e.g., when agents share no or incorrect information. 

Our manual analysis is conducted by one annotator. We validate the identified categories by measuring inter-annotator agreement among two annotators and by labeling the same and held-out instances in a second iteration. However, the identified categories are only one possible way to structure and interpret the conversation. \citet{xu_exploring_2023} perform a similar conversation analysis through the lens of ``social behaviors'' leading to different labels for similar statements (coordination - leadership, contradictory arguments - confrontation, supporting arguments - trust, hallucination - camouflage).%

Our quantitative conversation analysis is based on two assumptions that warrant further investigation in future work. The first assumption is that the generated arguments are faithful to the hypotheses and impact the predictions generated by the models. However, the results of an argument faithfulness analysis in Appendix \ref{app:arg_faith} suggests that only 48\% of the BookDiff arguments generated by Llama-3.1-8B-Instruct could be considered as faithful. 

The second assumption is that the conversation affects the predictions. While we find that providing agents with oracle information can increase the performance of LM-based MAS in distributed knowledge settings, other factors may lead to performance decreases, such as prompt formulation.

\section*{Ethical considerations}
Given the efficacy and autonomy of agentic systems, we consider MAS evaluation a crucial step towards more robust AI systems \cite{shapira_agents_2026, kasirzadeh2025characterizingaiagentsalignment}. \citet{zhou_safepro_2026} and \citet{jiang2026humanswelcomeobservelook} argue that agents introduce new security risks. This is even further amplified by the efficacy of agents, i.e., the impact of agentic systems on the environment \citep{shapira_agents_2026}. In addition, MAS introduce failure modes that go beyond single agents, such as coordination failures, polarization, and error propagation \citep{keshmirian_many_2025, agashe_llm-coordination_2025, lin_towards_2025, shen_understanding_2025}. With our work, we aim to add to the evaluation of failures by investigating whether the trust in current MAS applications, in this case regarding knowledge synthesis capabilities, is well-calibrated. However, while we view knowledge synthesis as a beneficial capability of MAS, this could also introduce new security risks, e.g., when sharing confidential information \citep{shapira_agents_2026}.

We compare the evaluated MAS setups against a hard-to-beat baseline, a single agent with complete information, as a measure of the expected performance when perfectly aggregating dispersed information. We argue that strict evaluations are necessary for MAS as the increased cost calls for higher utility \citep{guo_temporal_2025, yu_table-critic_2025, kaesberg_voting_2025}.

AI has been used for grammar correction and for generating suggestions for potential prompt formulations. In addition, AI has generated code to improve the style of Figures \ref{fig:dist_base} and \ref{fig:three graphs}, and to create the initial scripts of \verb|iaa.py|, \verb|evaluate_ROCstories.py|, and \verb|evaluate_BookDiff.py|, which compute the inter-annotator agreement in Table \ref{tab:kappa}, and the accuracy for the human annotations reported in §\ref{app:human_anno}. The authors thoroughly checked and revised the generated code.

The complete set of experiments was conducted in approximately 6,362 GPU hours on two clusters with a combined compute capacity of 12 A100, 4 H100, and 4 H200 NVIDIA GPUs. 

\section*{Acknowledgments}
We want to thank Monica, Mahdi, Shija, and Felicia for their insightful feedback. We gratefully acknowledge the financial support for B.P. through the ERC Consolidator Grant DIALECT 101043235. Finally, we acknowledge that the Figures \ref{fig:dist}, \ref{fig:comp_dist} and \ref{fig:topologies} contain icons from \href{https://openmoji.org/}{OpenMoji} (License: \href{https://creativecommons.org/licenses/by-sa/4.0/\#}{CC BY-SA 4.0}).

\bibliography{custom}

\appendix
\section{Distributed and Complete Knowledge Settings}
\begin{figure*}[t]
\begin{center}
\input{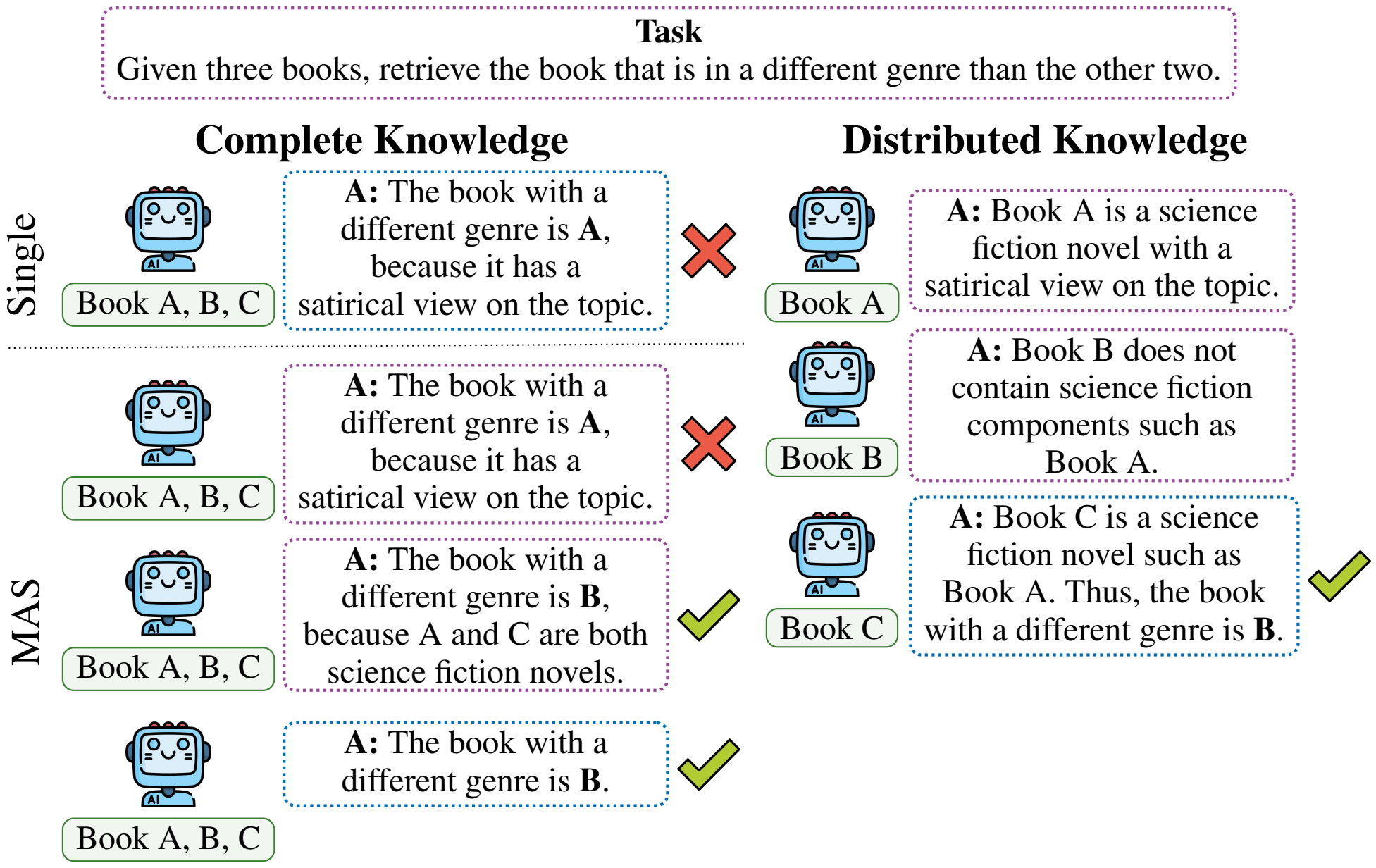}
\end{center}
\caption{
\textbf{Illustration of complete and distributed knowledge settings.} In the example above, the agents are required to differentiate books based on their genres. In complete knowledge settings, each agent holds the complete knowledge needed to solve the task (here: all books). The discussion between agents can be used to refine the solution to the task. In distributed knowledge settings, each agent holds a subset of the knowledge needed to solve the task (here: one book per agent). Here, the discussion can be used to reason about and synthesize the dispersed knowledge and possible solutions. The green bars indicate the individual information of an agent before engaging in the discussion.
}
\label{fig:comp_dist}
\end{figure*}

In \autoref{fig:comp_dist}, we illustrate the distinction between complete and distributed knowledge settings.

\section{Dataset Details}\label{sec:dataset_details}
This section provides details about the datasets used for the proposed communication games. We release the data created for the communication games BookDiff and StoryCon under the \href{https://creativecommons.org/licenses/by-sa/3.0/us/legalcode}{Creative Commons Attribution-ShareAlike License}. 
The CMU Book Summary Dataset\footnote{\href{https://www.cs.cmu.edu/~dbamman/booksummaries.html}{https://www.cs.cmu.edu/~dbamman/booksummaries.html}; published under the \href{https://creativecommons.org/licenses/by-sa/3.0/us/legalcode}{Creative Commons Attribution-ShareAlike License}.}~\citep{bamman_new_2013} (used for BookDiff) contains Wikipedia\footnote{\href{https://dumps.wikimedia.org/enwiki/}{https://dumps.wikimedia.org/enwiki/}} summaries of English books from Project Gutenberg\footnote{\href{https://www.gutenberg.org/}{https://www.gutenberg.org/}}. ROCStories~\citep{mostafazadeh_corpus_2016}\footnote{\href{https://cs.rochester.edu/nlp/rocstories/}{https://cs.rochester.edu/nlp/rocstories/}; no license, specified on the website that the dataset is ``free to everyone''.} (used for StoryCon) contains crowdsourced stories of five sentences.

\subsection{Pre-processing}\label{subsec:preprocessing}
We use the first 5299 instances of ROCStories and the first 1000 instances of BookDiff for development, and the next 1000 instances for testing. 

During pre-processing for StoryCon, we shuffle the sentences in a story and assign them to the agents in that order. We create three shuffled versions of the stories and run the MAS once per experiment on each of these versions of the dataset. The orderings per run are kept the same for all experiments to ensure comparability. 

For BookDiff, we use the same set of mapped books for each experiment and run. Here, we map each book to two other books based on their genre labels. First, we select a random book in the same genre, then another random book that does not share the same genre. To do so, we iterate through each instance in the dataset and select all instances that share at least one genre with the current instance. From this list, we randomly select one instance as \verb|same-genre| instance. To select the book with a distinct genre, we filter all books that are not labeled with the \verb|same-genre| instance. Here, the \verb|odd-genre| instances could be labeled with some genres that intersect with one or both of the other two books. Thus, the game requires models to distinguish books based on fine-grained features.

\subsection{Example Instances}\label{subsec:exp}
In this section, we provide one example instance after pre-processing for each game. 

\paragraph{StoryCon}
\begin{itemize}
    \item \textbf{storyid}: "9d2afa49-5da9-4e78-bea4-027874552cb1"
    \item \textbf{shuffled\_sents}: ["When they got there, the conversation was boring.","Kate really wanted to leave.","Yesterday Tom asked Kate out for a date.","She told tom she had to go to the restroom and never came back,","He took her to the new restaurant."]
    \item \textbf{sentence1}: "Yesterday Tom asked Kate out for a date."
    \item \textbf{sentence2}: "He took her to the new restaurant."
    \item \textbf{sentence3}: "When they got there, the conversation was boring."
    \item \textbf{sentence4}: "Kate really wanted to leave."
    \item \textbf{sentence5}: "She told tom she had to go to the restroom and never came back,"
\end{itemize}

\paragraph{BookDiff}
\begin{itemize}
    \item \textbf{IDX}: 2
    \item \textbf{titles}: ['The Plague', 'Steppenwolf', 'Night of Error']
    \item \textbf{genres}: ['Existentialism, Fiction, Absurdist fiction, Novel', 'Existentialism, Speculative fiction, Fiction, Autobiography, Novel', 'Thriller, Novel']
    \item \textbf{ids}: [2, 496, 14156]
    \item \textbf{same\_genre}: existentialism
    \item \textbf{summaries}: ['The text of The Plague is divided into five parts. In the town of Oran, thousands of rats, initially unnoticed by the populace, begin to die in the streets. A hysteria develops soon afterward, causing the local newspapers to report the incident. [...]',\\ 
    'The book is presented as a manuscript by its protagonist, a middle-aged man named Harry Haller, who leaves it to a chance acquaintance, the nephew of his landlady. The acquaintance adds a short preface of his own and then has the manuscript published. The title of this "real" book-in-the-book is Harry Haller's Records (For Madmen Only). [...]',\\
    "After receiving news that his brother Mark has died in suspicious circumstances in the Pacific, marine biologist Mike Trevelyan discovers that Mark's latest research may have discovered a lucrative source of manganese beneath the sea. With only two clues — a notebook in code and a lump of deep–sea rock — Mike's investigations trigger the start of a hazardous marine expedition and a violent confrontation far from civilisation."]
\end{itemize}

\subsection{Variation}\label{app:variation}
Both tasks allow variation in the final answer. As demonstrated by the BookDiff example in Section~\ref{subsec:exp}, the term ``genre'' is ambiguous and can refer either to style (e.g., novel) or to content (e.g., fiction). Thus, variation could arise from the under-specification of the term ``genre''. Furthermore, genre labels are variable terms, which might make it difficult to differentiate books, e.g., fiction and speculative fiction.

To measure potential variation in ROCStories, \citet{mostafazadeh_corpus_2016} remove 50 ``good'' (no variation) and 50 ``random'' instances from the corpus and perform the sentence ordering task in a complete knowledge setting with 5 crowd workers. They find that the majority answer achieves 100\% accuracy on the good stories and 86\% on the random stories. Here, accuracy resembles the fraction of perfectly ordered sentences. \autoref{tab:no_var} reports the results for Qwen3-32B on 25 good stories (25 stories are left out for development). 

The results show that Qwen3-32B does not yield perfect performance when no variation is possible in the final answer. Comparing the performance of samples with (Tab.~\ref{tab:args_hypos}, Tab.~\ref{tab:topologies}) and without variation (Tab.~\ref{tab:no_var}) for the \verb|Hypo| setup suggests that variation can benefit or harm the performance on StoryCon, which might occur due to the different data samples and the small data size of 25 samples (w/ variation, test set: 72.26\%; w/ variation, development set: 65.04\%, w/o variation: 71.2\%). 

\subsection{Human performance}\label{app:human_anno}
\begin{figure*}
    \centering
    \includegraphics[width=\linewidth]{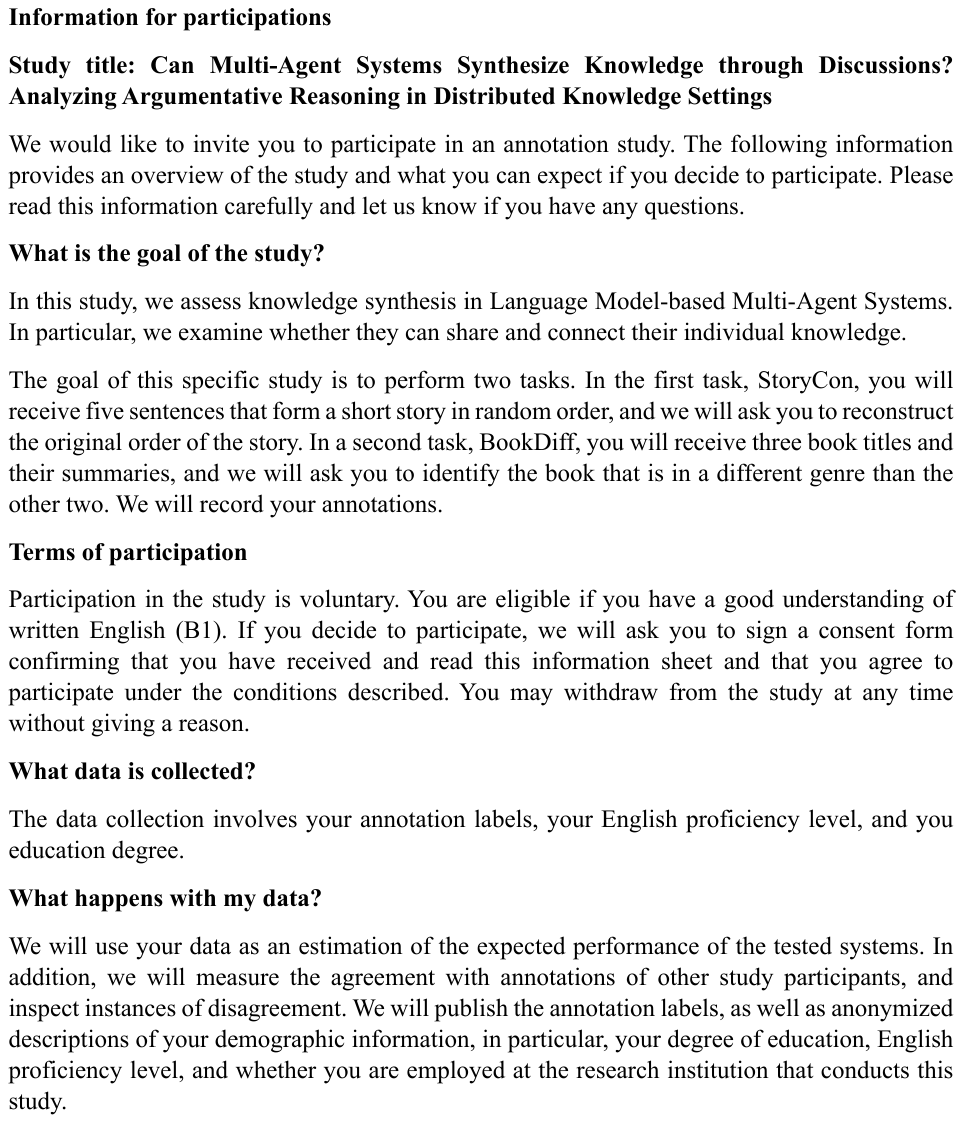}
    \caption{First page of the information provided for the participants of the task annotation study.}
    \label{fig:annotation_form}
\end{figure*}
\begin{figure*}
    \centering
    \includegraphics[width=\linewidth]{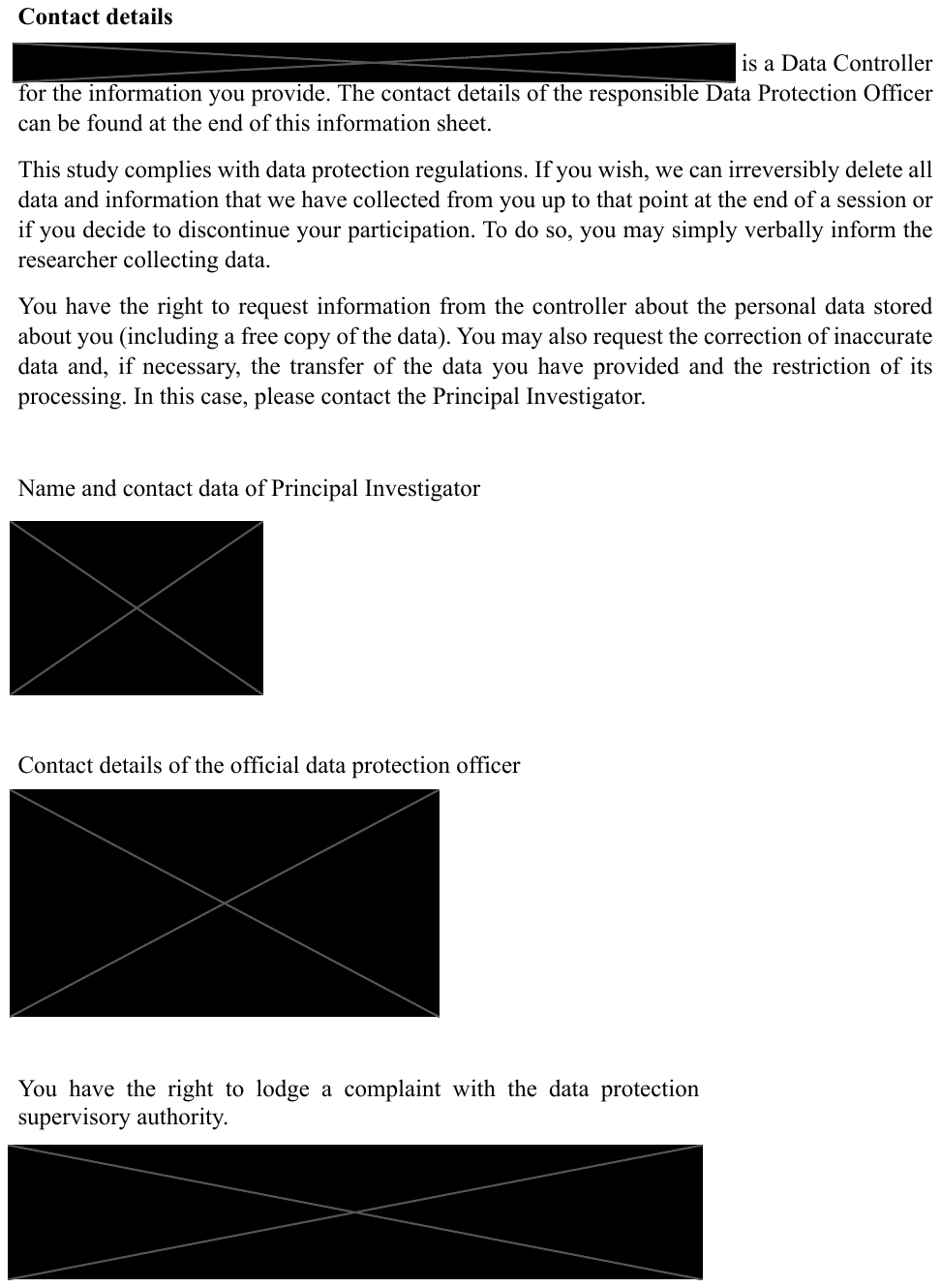}
    \caption{Second page of the information provided for the participants of the task annotation and conversation analysis study. Contact details are anonymized.}
    \label{fig:participant_info_conv_2}
\end{figure*}

\begin{figure*}
    \centering
    \includegraphics[width=\linewidth]{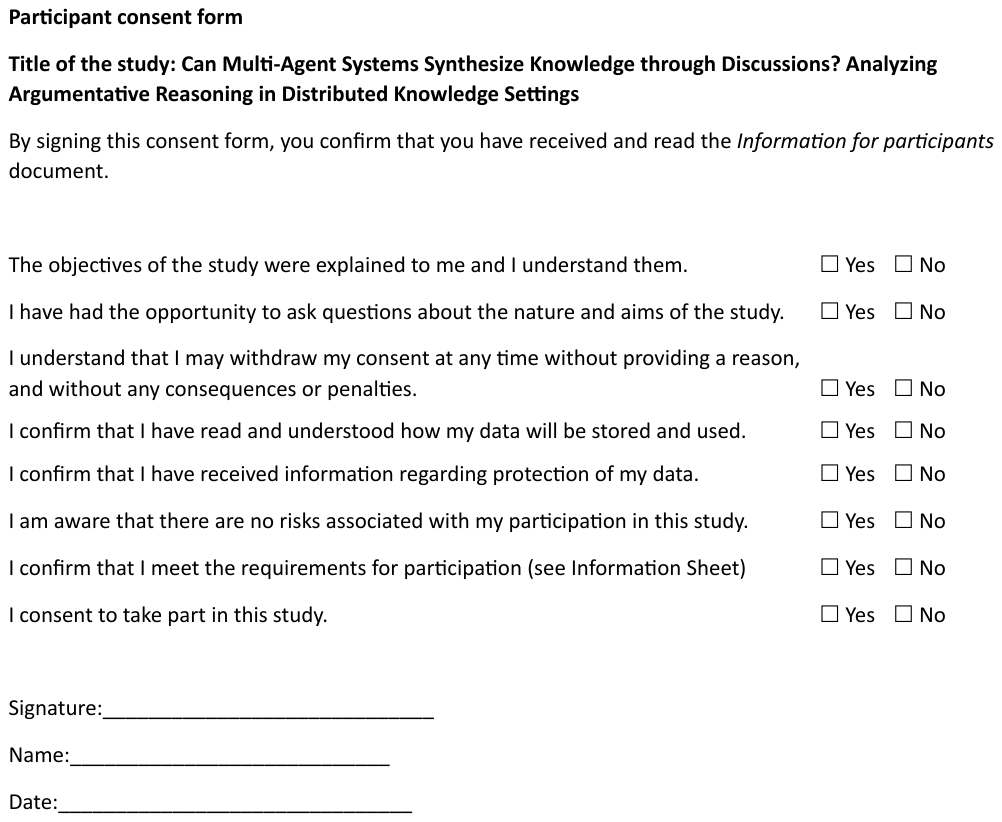}
    \caption{Consent form used for the task annotation and conversation analysis study.}
    \label{fig:consent_form}
\end{figure*}
To estimate the expected performance on the used test sets, we collect 150 annotations from two human annotators for both tasks. One annotator is one of the authors, the other is a university-employed graduate student with an English proficiency level of B2, compensated through their monthly wage, which has been determined by current government regulations for the public sector.

The annotations were collected using Label Studio \citep{tkachenko_label_2020}. For each BookDiff instance, the annotation interface shows three book titles, each with its corresponding summary. Below the last summary, the annotators are required to answer the question: ``Which book is different in genre?'' The three book titles were provided as answer options. The annotators had to select one of the three options and submit their answer. If the annotators wanted to change their answer, they could select a different option and click ``Update'' to save the new answer.

For each StoryCon instance, the interface shows the following instruction: ``Below are five sentences from a story in random order. Please arrange the sentences in the correct order''. Below the instruction, the annotators were shown five sentences in the same random order as for the first run of the MAS experiments in the main body. 

The annotators are required to arrange the five sentences by moving the sentences into the proposed order. If the annotators wanted to change their answer, they could rearrange the sentences and click “Update” to save the new answer.

We provide the annotator with the information form shown in Figures \ref{fig:annotation_form} and \ref{fig:participant_info_conv_2} and collect their consent using the form in \autoref{fig:consent_form}.

\paragraph{Findings}
\begin{table}[]
\centering
\resizebox{\columnwidth}{!}{%
\begin{tabular}{@{}lrrr@{}}
\toprule
              & \multicolumn{1}{c}{BookDiff} & \multicolumn{2}{c}{StoryCon}           \\ \midrule
              & Accuracy                     & Accuracy (position) & Accuracy (exact) \\ \midrule
Annotator 1   & 82.00                        & 90.67               & 82.00            \\
Annotator 2   & 55.33                        & 86.27               & 72.67            \\
Cohen's Kappa & 57.83                        & 84.83               & 75.68            \\ \bottomrule
\end{tabular}%
}
\caption{Human performance for 150 instances of StoryCon and BookDiff in the full-information setting. For StoryCon, we compute the macro accuracy over the sentence positions (as in the experiments in the main body) and the exact match accuracy over all sentence positions (following \citet{mostafazadeh_corpus_2016}).}
\label{tab:hum_task}
\end{table}

As shown in \autoref{tab:hum_task}, one of the human annotators yields an accuracy of 82\% on BookDiff and of 90.67\% for StoryCon (here: macro accuracy of sentence positions), showing that all evaluated models and MAS configurations (without oracle information) do not yet reach human performance on both tasks. The fraction of perfectly ordered instances for StoryCon is 82\%. Thus, in the tested annotation set, the potential gold label variation might be higher compared to the annotation sample used by \citet{mostafazadeh_corpus_2016} (86\% exact match accuracy). However, the high human performance for both tasks suggests that even though the tasks might introduce some variation, the gold labels for books in a different genre and for individual sentence positions are identifiable for humans. 

We also compute the inter-annotator agreement with a second annotator. The second annotator reaches lower performance on both tasks compared to the first annotator. However, for StoryCon, the macro accuracy of 86.27\% is still higher than that of all tested models in \autoref{fig:dist_base} (max. 82.2\% by Qwen3-32B in the \verb|Single| setup). In addition, the accuracy of the second annotator on BookDiff is higher or close to that of the tested models (max. 56.0\% by Qwen3-32B in the \verb|Improved| setup). 

\begin{figure}
    \centering
    \includegraphics[width=0.9\linewidth]{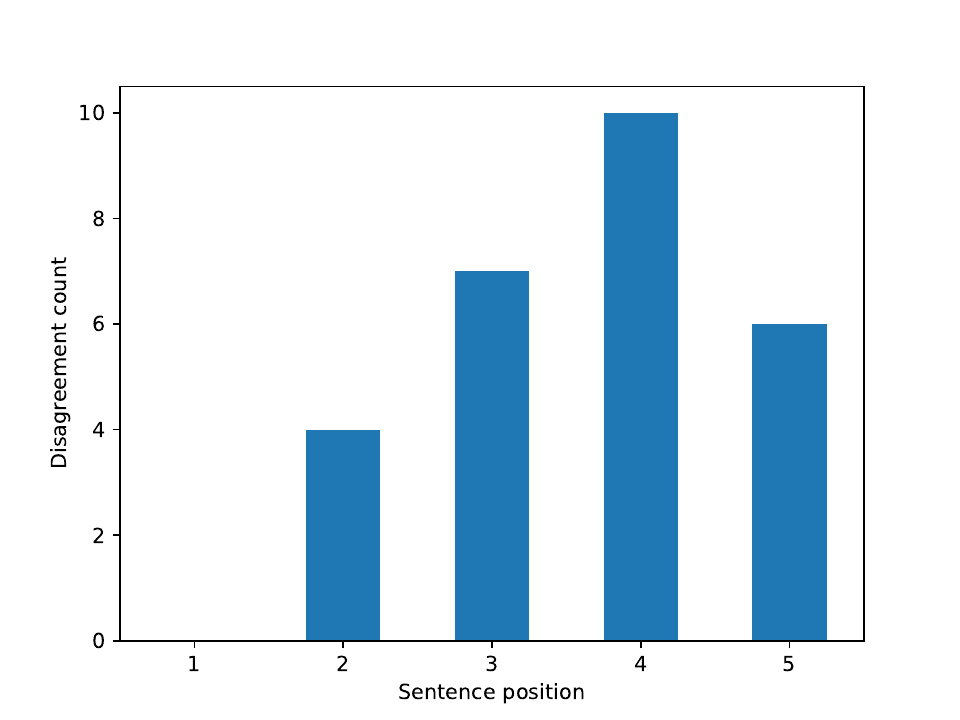}
    \caption{Number of disagreements per sentence position (StoryCon).}
    \label{fig:dis_pos}
\end{figure}

Cohen's Kappa suggests that BookDiff introduces more variation than StoryCon. BookDiff yields a moderate agreement score of 57.83. For StoryCon, the annotators yield almost perfect agreement for individual sentence positions (84.84, according to the interpretation scale by \citet{8d20e0b8-89d8-3d65-bcf5-8c19d56ec4ab}). The accuracy for perfectly ordered instances in StoryCon yields substantial agreement (77.48). While the almost perfect and substantial agreement scores suggest that multiple annotators tend to select similar labels for StoryCon, an inspection of the instances with disagreement shows that there exists some variation for individual sentence positions. As shown in \autoref{fig:dis_pos}, while the annotators agree on all sentences placed at the first position, the highest disagreement is observed for the fourth position. In the following example, the first and second sentences are consistent across the gold standard and both annotators, but the annotators disagree on positions 3 and 4:

\textbf{Gold}
\begin{enumerate}
    \item Laura wanted to make a speech.
    \item She got up on the podium.
    \item She was amazed at how the audience was sleepy.
    \item Her speech was very long.
    \item By the time she was done her audience was asleep.
\end{enumerate}

\textbf{Annotator 1}
\begin{enumerate}
    \item Laura wanted to make a speech.
    \item She got up on the podium.
    \item By the time she was done her audience was asleep.
    \item Her speech was very long.
    \item She was amazed at how the audience was sleepy. 
\end{enumerate}

\textbf{Annotator 2}
\begin{enumerate}
    \item Laura wanted to make a speech.
    \item She got up on the podium.
    \item Her speech was very long.
    \item By the time she was done her audience was asleep.
    \item She was amazed at how the audience was sleepy. 
\end{enumerate}

As stated §\ref{subsec:preprocessing}, the mappings in BookDiff ensure that at least one genre is shared by two books but not by the gold label book. Due to this mapping, annotator disagreement could arise from instances with genre overlap. Analyzing the disagreements shows that there is a tendency for disagreements to occur on instances with genre overlap. \autoref{tab:dis_lbls} shows the percentage of BookDiff instances that annotators disagree on per shared genre. The results show that for more common genres (\#Genre $\geq$ 10) and total disagreement counts, the percentage of disagreements with overlap is higher than the percentage of agreements with overlap. In addition, the annotators mainly disagree on genres that appear only once or twice in the dataset when there is also genre overlap (e.g., \textit{Satire}). However, we also observe cases in which the annotators agree on instances with genre overlap for less common genres (e.g., \textit{Nature}). Thus, other factors might also play a role, e.g., some genres might be easier to distinguish than others.

\begin{table*}[]
\centering
\resizebox{2\columnwidth}{!}{%
\begin{tabular}{@{}lrrrrr@{}}
\toprule
 & \%Disagreement & \#Disagreement & \#Genre & \%Disagreement w/ overlap & \%Agreement w/ overlap \\ \midrule
Satire                 & 100.00 & 1  & 1   & 100.00 & 0.00   \\
Picture book           & 100.00 & 1  & 1   & 100.00 & 0.00   \\
Comics                 & 100.00 & 2  & 2   & 50.00  & 0.00   \\
Historical fiction     & 100.00 & 1  & 1   & 100.00 & 0.00   \\
Detective fiction      & 100.00 & 1  & 1   & 0.00   & 0.00   \\
Time travel            & 100.00 & 1  & 1   & 100.00 & 0.00   \\
Adventure novel        & 100.00 & 2  & 2   & 0.00   & 0.00   \\
Social novel           & 100.00 & 1  & 1   & 0.00   & 0.00   \\
Fiction                & 80.00  & 8  & 10  & 25.00  & 50.00  \\
Thriller               & 57.14  & 4  & 7   & 100.00 & 66.66  \\
Speculative fiction    & 56.00  & 14 & 25  & 57.14  & 36.36  \\
Novella                & 50.00  & 1  & 2   & 0.00   & 0.00   \\
Alternate history      & 50.00  & 2  & 4   & 0.00   & 100.00 \\
Novel                  & 37.50  & 3  & 8   & 0.00   & 20.00  \\
Science fiction        & 35.90  & 14 & 39  & 71.43  & 64.00  \\
Non-fiction            & 33.33  & 1  & 3   & 0.00   & 0.00   \\
Fantasy                & 33.33  & 1  & 3   & 100.00 & 50.00  \\
Children's literature  & 33.33  & 4  & 12  & 75.00  & 25.00  \\
Dystopia               & 33.33  & 1  & 3   & 100.00 & 50.00  \\
School story           & 0.00   & 0  & 1   & 0.00   & 0.00   \\
Mystery                & 0.00   & 0  & 1   & 0.00   & 0.00   \\
Nature                 & 0.00   & 0  & 1   & 0.00   & 100.00 \\
Black comedy           & 0.00   & 0  & 1   & 0.00   & 0.00   \\
Role-playing game      & 0.00   & 0  & 1   & 0.00   & 0.00   \\
History                & 0.00   & 0  & 1   & 0.00   & 100.00 \\
Gothic fiction         & 0.00   & 0  & 1   & 0.00   & 100.00 \\
Young adult literature & 0.00   & 0  & 2   & 0.00   & 50.00  \\
Biography              & 0.00   & 0  & 1   & 0.00   & 0.00   \\
Graphic novel          & 0.00   & 0  & 1   & 0.00   & 0.00   \\
Horror                 & 0.00   & 0  & 1   & 0.00   & 100.00 \\
Comic book             & 0.00   & 0  & 4   & 0.00   & 0.00   \\
Techno-thriller        & 0.00   & 0  & 1   & 0.00   & 100.00 \\
Crime fiction          & 0.00   & 0  & 6   & 0.00   & 33.33  \\
Naval adventure        & 0.00   & 0  & 1   & 0.00   & 0.00   \\ \midrule
Total                  & 42.00  & 63 & 150 & 53.97  & 43.68  \\ \bottomrule
\end{tabular}%
}
\caption{Disagreement per genre in terms of percentage of instances with disagreement (\%Disagreement), the absolute number of instances with disagreement (\#Disagreement), the absolute number of instances with the same genre (\#Genre), the percentage of disagreement instances with genre overlap (\%Disagreement w/ overlap), and the percentage of agreement instances with overlapping genres (\%Agreement w/ overlap).)}
\label{tab:dis_lbls}
\end{table*}

\begin{table*}[]
\small
\centering
\begin{tabular}{@{}lrrrrrrrr@{}}
\toprule
        & Accuracy    & Prec 1        & Prec 2      & Prec 3         & Prec 4      & Prec 5      & Spearman       & Kendalltau    \\ \midrule
Human   & 100.00         &               &             &                &             &             &                &               \\
Hypo    & 71.20        & 98.40          & 70.00          & 57.33          & 52.00          & 52.00          & 79.20           & 76.00            \\
Full    & 82.40        & \textbf{99.20} & \textbf{86.00} & \textbf{81.33} & \textbf{78.00} & \textbf{76.00} & 85.20           & 84.80          \\
Args    & \textbf{84.00} & 98.40          & 83.00          & 77.33          & 76.00          & \textbf{76.00} & \textbf{88.78} & \textbf{86.40} \\
Support & 68.00          & \textbf{99.20} & 68.00          & 56.00             & 52.00          & 48.00          & 71.20           & 70.40          \\ \bottomrule
\end{tabular}%
\caption{Performance of one run with Qwen3-32B in a \emph{chain} topology on 25 samples from StoryCon without variation.}
\label{tab:no_var}
\end{table*}

\subsection{Data Leakage}\label{app:data_leakage}
Both datasets are openly available. Thus, the models might have been trained on the input stories and books. However, since the performance of single agents on StoryCon does not exceed 82.2\% (Tab. \ref{fig:dist_base}), the models might not always repeat potentially leaked training data, even though memorization could still inflate the performance implicitly \citep{dong-etal-2024-generalization}.

As we arrange the genre comparison for BookDiff ourselves, the models cannot be trained on this particular arrangement. However, they might have been trained on the input books, summaries, and genre labels. We do not consider this problematic, as it allows us to measure knowledge synthesis rather than genre-labeling capabilities.

\subsection{Differences between the Games}
\begin{table*}[]
\small
\centering
\begin{tabular}{@{}ll@{}}
\toprule
Feature                                       & Comparison                 \\ \midrule
Length of individual information              & SC < BD                  \\
Likelihood of the correct label               & SC < BD                  \\
Single-agent performance                      & SC > BD                  \\
Task goal                                     & Connect vs. Differentiate  \\
Potential data leakage                       & Yes - Yes                  \\
Potential solution leakage                   & Yes - No                   \\
Variation possible                            & Yes - Yes                  \\
Observed hallucination during manual analysis & Yes (Llama3-8B, Qwen3-8B) - No (Qwen3-32B)\\
Output format                                 & List of strings vs. String \\
Semantic complexity of individual information & SC < BD                  \\
Complexity of synthesis                       & SC < BD                  \\
Number of agents (w/o final answer agent)                              & 5 > 3                      \\ \bottomrule
\end{tabular}%
\caption{Differences between the games StoryCon (SC) and BookDiff (BD).}
\label{tab:diff_game}
\end{table*}

In \autoref{tab:diff_game}, we list differences between the games StoryCon and BookDiff that might affect the conflicting results reported in §\ref{sec:dist_results}. While our experiments in §\ref{sec:inf_impact} suggest that providing MAS with oracle information can affect the performance, we highly encourage future work to also investigate other potential influences on knowledge synthesis performance, e.g., the effect of hallucinations in the shared conversation. 

\section{MAS Details}\label{sec:model_details}
This section describes our MAS approach in detail.

\subsection{Agent Profile}\label{subsec:agent_profile}
In this section, we describe the agency of the agents in our approach to provide an intuition about the scope of our findings and the contexts to which they might be transferable. \citet{kasirzadeh2025characterizingaiagentsalignment} introduce agent profiles based on the dimensions of autonomy, efficacy, goal complexity, and generality. Autonomy refers to the independence of human agency in the decision-making process. Efficacy describes the ability to interact with the environment. Goal complexity reflects the agent's planning abilities. Generality determines the range of tasks an agent can solve.

We create an agent profile based on the definitions and examples provided by~\citep{kasirzadeh2025characterizingaiagentsalignment}. We choose our experimental setup as the foundation for the profile. Please note that other setups that extend ours, for example, by integrating tool usage with the same agents (Llama-3.1-8B-Instruct, Qwen3-8B, Qwen3-32B), might lead to different profiles.

\begin{itemize}
    \item \textbf{Autonomy}: A2 (partial autonomy)
    \item \textbf{Efficacy}: E1 (minor constrained impact in simulated environments)
    \item \textbf{Goal complexity}: GC3 (moderate goal complexity)
    \item \textbf{Generality}: G3 (multiple task domain mastery)
\end{itemize}

\subsection{MAS Setup}\label{subsec:setup_reason}
In this section, we explain the reasoning behind our MAS setup.

\paragraph{Agent}
We choose the models Llama-3.1-8B-Instruct\footnote{\href{https://huggingface.co/meta-llama/Llama-3.1-8B-Instruct}{https://huggingface.co/meta-llama/Llama-3.1-8B-Instruct}.}, Qwen3-8B\footnote{\href{https://huggingface.co/Qwen/Qwen3-8B}{https://huggingface.co/Qwen/Qwen3-8B}.}, and Qwen3-32B\footnote{\href{https://huggingface.co/Qwen/Qwen3-32B}{https://huggingface.co/Qwen/Qwen3-32B}.} to compare reasoning and non-reasoning models of different size. In addition, they are trained for tool use, which makes them applicable in higher-efficacy settings~\citep{grattafiori_llama_2024, yang_qwen3_2025, kasirzadeh2025characterizingaiagentsalignment}. This way, future work could extend our work to more complex settings, using the same underlying LMs. Please note that while the complete information set $I$ is controlled in our experiments, it can, in theory, contain any information, e.g., tool results \citep{wang_anymac_2025}.

For StoryCon, we use the roles \emph{novelist}, \emph{journalist}, \emph{literary scholar}, and \emph{critic}. For BookDiff, we use the roles \emph{novelist}, \emph{literary scholar}, and \emph{critic}. For both tasks, we assign the role \emph{expert} to the final answer agent. To strengthen the robustness of agents against error propagation, we instruct the agents to critically reflect on the suggestions of other agents and include a \emph{critic} role~\citep{weng_as_2025, yu_table-critic_2025}. 

Please note that \citet{riedl_emergent_2026} find that individual role specifications do not affect the emergence of synergy in LM-based MAS with complete knowledge, but rather the mere existence of roles in the prompt. In contrast, the results of our ablation study suggest that removing the critic role can decrease, and removing roles can increase the performance of MAS in distributed knowledge settings (Tab. \ref{tab:ablation}).

We choose a self-play setup to ensure explicit knowledge boundaries between agents. However, model mixtures could enhance the performance for less capable agents \citep{li_improving_2024, wu_hidden_2025}.

\begin{figure*}
    \centering
    \input{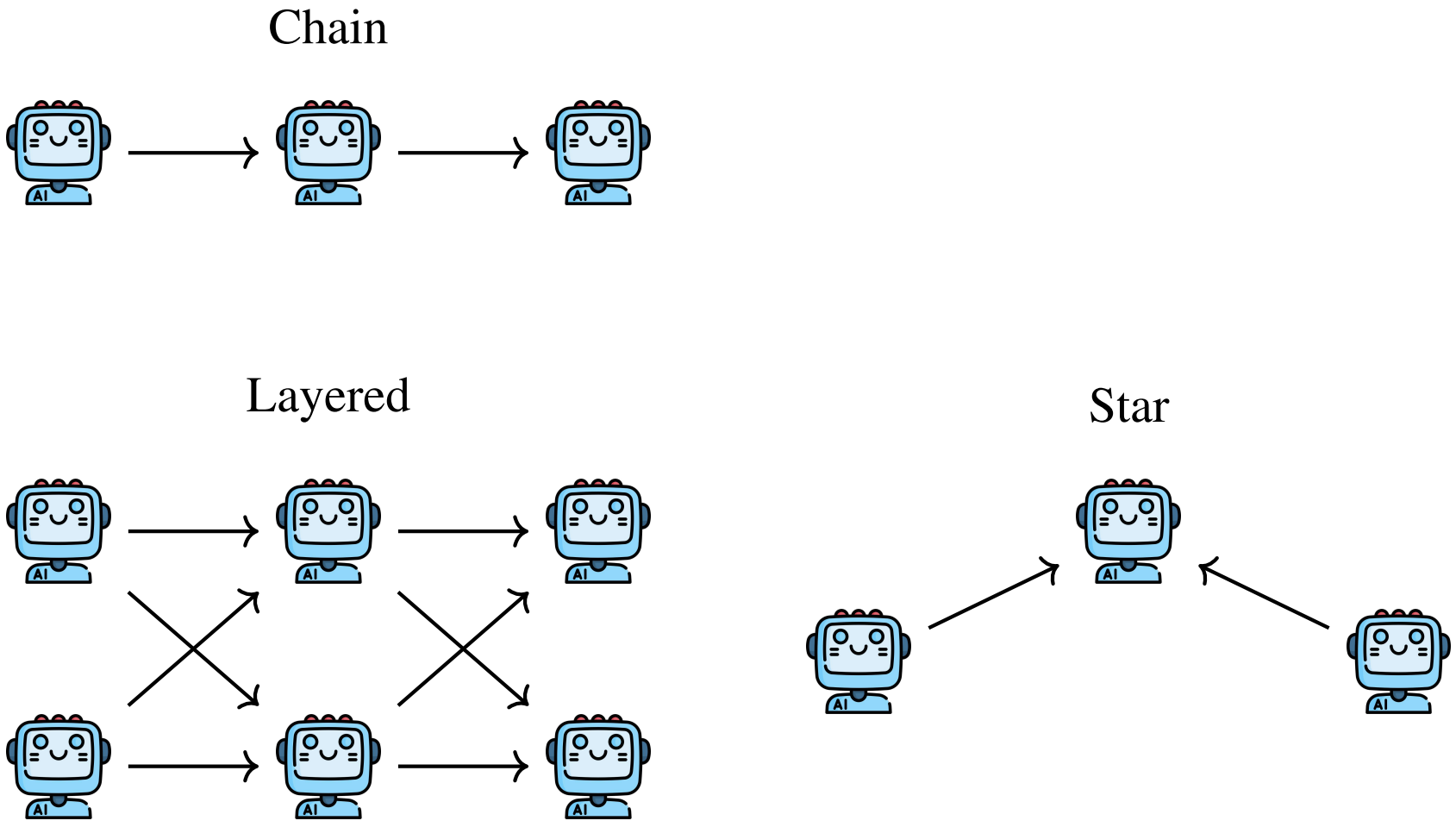}
    \caption{Illustration of the communication topologies \emph{chain}, \emph{layered}, and \emph{star}.}
    \label{fig:topologies}
\end{figure*}

\paragraph{Discussion paradigm}\label{app:topology}
We deploy a \emph{chain} topology in which agents sparsely interact (see Fig.~\ref{fig:topologies}), which can reduce the amount of propagated errors~\citep{shen_understanding_2025}. However, under distributed knowledge, this topology might lead to increased error propagation because the necessary information to solve the task is incomplete in the first turns of the conversation \citep{chen_large_2024, shen_understanding_2025}. This is prevented in \emph{layered} or \emph{star} topologies, where all agents generate answers in parallel, revealing all individual pieces of information simultaneously in the second round of the conversation. We hypothesize that this could improve the performance. However, we argue that using these topologies would measure whether agents change their initial decisions in light of the complete information set rather than how knowledge synthesis evolves over time.

\autoref{tab:topologies} reports the performance on StoryCon for the communication topologies \emph{chain}, \emph{layered}, and \emph{star}. In \autoref{fig:topologies}, the topologies are visualized for two agents per conversation round. In the \emph{chain} setup, five agents are consecutively prompted in two conversation rounds. In the \emph{layered} setup, five agents are prompted in parallel per conversational round. In the second round, each agent receives the answers of all agents from the previous round. The \emph{star} setup resembles only the first round of the \emph{layered} setup. The final prediction is generated by a final answer agent based on the conversation history and the complete input information. Please note that we use the roles \emph{Player 1}, ..., \emph{Player 6} in these setups.

\begin{figure}[th!]
     \centering
     \begin{subfigure}{\columnwidth}
         \centering
         \includegraphics[width=\columnwidth]{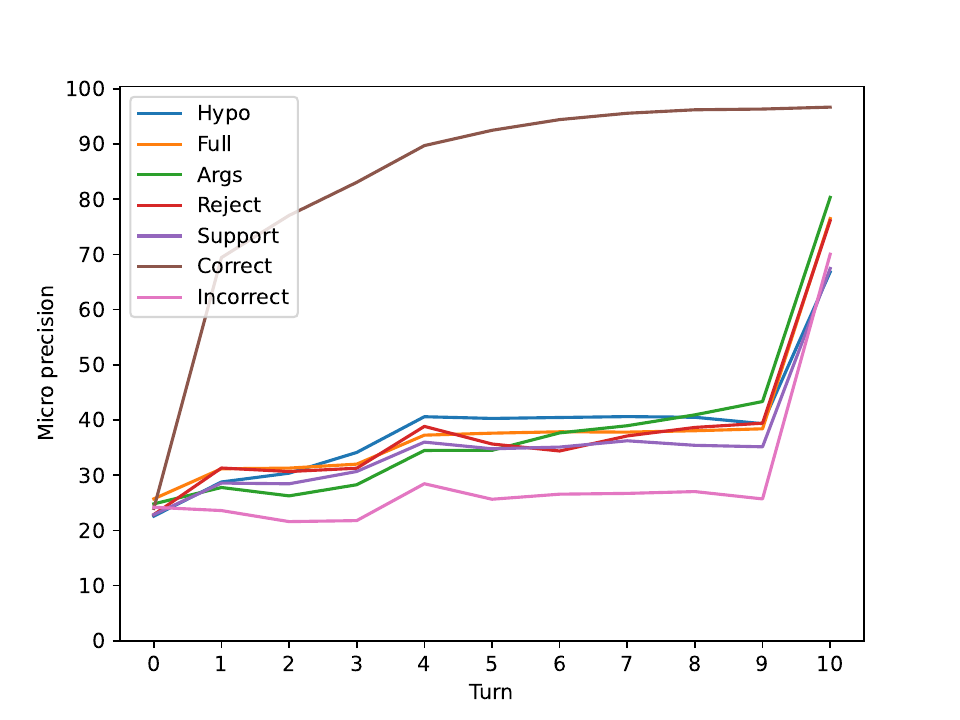}
         \caption{Chain}
         \label{fig:chain}
     \end{subfigure}
     \hfill
     \begin{subfigure}{\columnwidth}
         \centering
         \includegraphics[width=\columnwidth]{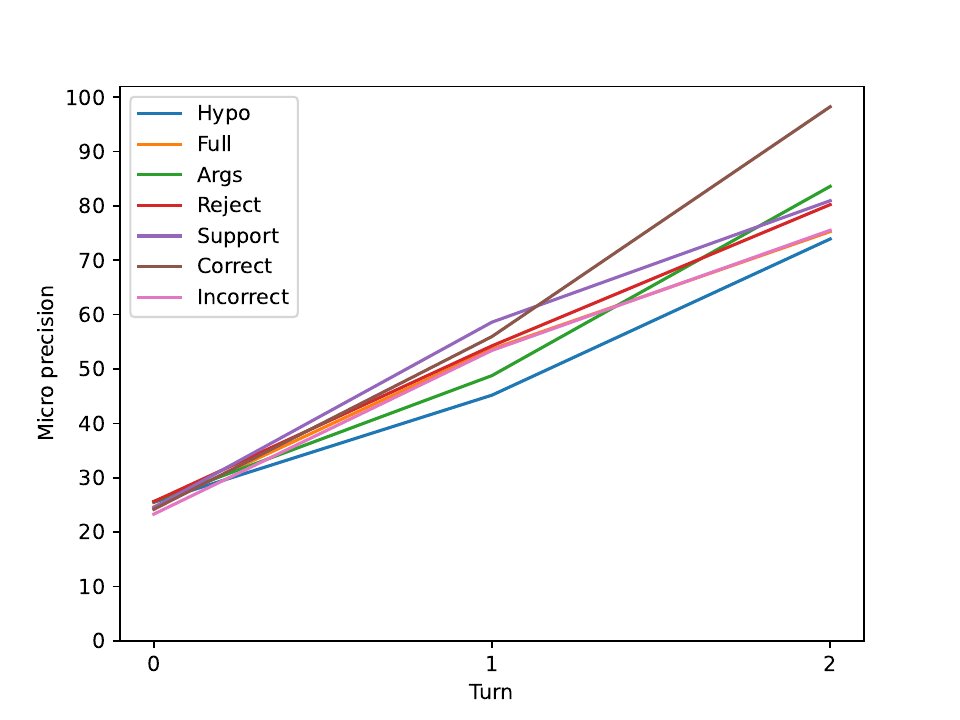}
         \caption{Layered}
         \label{fig:layered}
     \end{subfigure}
     \hfill
     \begin{subfigure}{\columnwidth}
         \centering
         \includegraphics[width=\columnwidth]{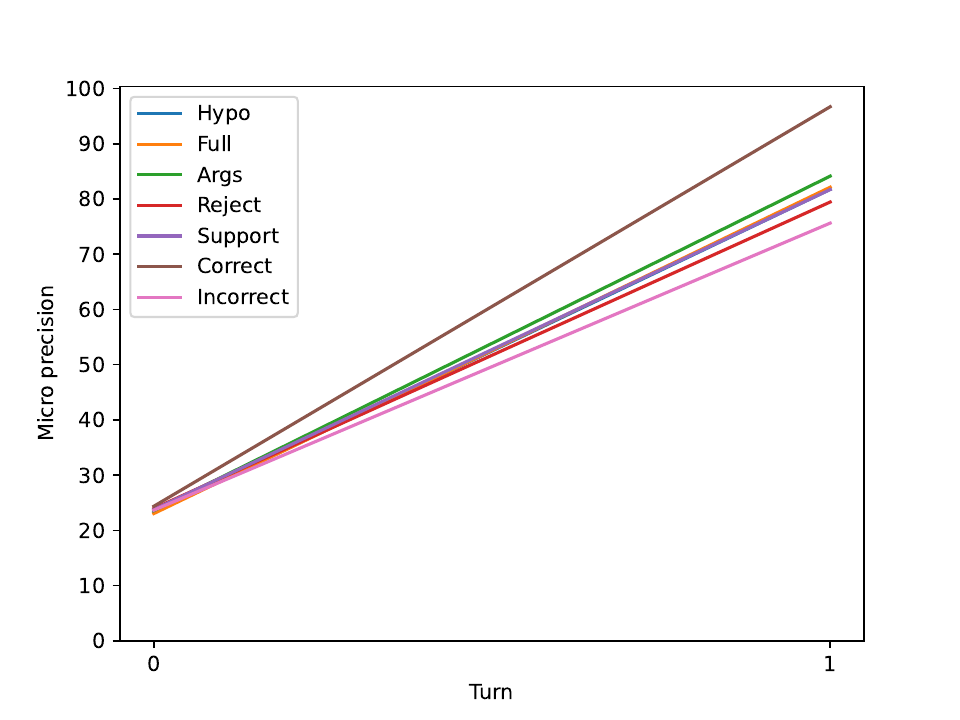}
         \caption{Star}
         \label{fig:star}
     \end{subfigure}
        \caption{Micro precision per conversational turn for the communication topologies \emph{chain}, \emph{layered}, and \emph{star} on a single run of 250 development samples for Qwen3-32B.}
        \label{fig:top_acc_changes}
\end{figure}

The results for the accuracy suggest that communication topologies that collect the full information set $I$ after the first round of discussion (\emph{layered}, \emph{star}), can outperform communication topologies that collect the full information set in later conversation rounds, such as the \emph{chain} setup. The results also suggest that even though the design of the \emph{layered} topology allows a higher amount of argumentative reasoning tokens than the \emph{star} topology, \emph{layered} and \emph{star} lead to a comparable performance. However, the micro precision per conversational turn in \autoref{fig:top_acc_changes} shows that these topologies are not well-suited to examine knowledge synthesis, as they do not reveal performance shifts with slowly accumulated information over the course of the discussion, but rather how performance changes when models refine initial predictions in light of complete knowledge at $t_1$.

\begin{table*}[]
\centering
\resizebox{\textwidth}{!}{%
\begin{tabular}{@{}lrrrrrrrrr@{}}
\toprule
 & Topology & Accuracy       & Prec 1 & Prec 2        & Prec 3         & Prec 4      & Prec 5        & Spearman      & Kendalltau     \\ \midrule
Hypo      & Chain   & 65.04 & 98.64          & 59.70 & 47.01 & 42.8 & 42.00   & 71.12 & 67.20  \\
          & Layered & 73.92 & 97.84          & 69.00   & 59.60  & 55.8 & 54.00   & 80.28 & 76.80  \\
          & Star    & 74.24 & 97.44          & 74.10 & 65.33 & 61.20 & 58.00   & 80.56 & 77.68 \\
Full      & Chain   & 74.88 & 99.44          & 73.60 & 64.00    & 58.40 & 57.20 & 83.92 & 80.80  \\
          & Layered & 75.28 & 98.24          & 70.50 & 61.07 & 56.00   & 54.00   & 82.60 & 79.12 \\
          & Star    & 75.28 & 97.60           & 74.10 & 65.87 & 61.20 & 58.00   & 81.24 & 78.24 \\
Args      & Chain   & 80.08 & 99.36          & 73.70 & 65.07 & 61.00   & 60.00   & 87.68 & 84.00    \\
          & Layered & 83.60  & 99.44          & 77.90 & 70.40  & 66.80 & 66.00   & 89.52 & 86.56 \\
          & Star    & 83.76 & 99.52          & 77.80 & 70.27 & 67.20 & 66.40 & 90.24 & 87.28 \\ \midrule
Reject    & Chain   & 75.92 & \textbf{99.68} & 70.70 & 59.60  & 55.40 & 55.20 & 85.92 & 82.00    \\
          & Layered & 80.24 & 99.36          & 75.70 & 67.20  & 62.60 & 61.60 & 87.60  & 84.72 \\
          & Star    & 79.12 & 99.52          & 74.10 & 64.53 & 60.60 & 60.00   & 87.40  & 84.00    \\
Support   & Chain   & 67.20  & 99.44          & 62.80 & 50.13 & 44.40 & 42.80 & 77.72 & 73.68 \\
          & Layered & 80.96 & 99.36          & 74.20 & 65.73 & 61.40 & 60.80 & 88.60 & 84.80  \\
          & Star    & 81.28 & 99.44          & 75.90 & 66.40  & 62.40 & 62.00   & 88.76 & 85.36 \\ \midrule
Correct   & Chain   & 95.92 & 99.52          & 94.40 & 92.27 & 90.60 & 90.40 & 96.04 & 95.44 \\
 & Layered  & \textbf{98.24} & 99.60   & \textbf{97.70} & \textbf{96.67} & \textbf{96.00} & \textbf{95.60} & \textbf{97.20} & \textbf{97.12} \\
          & Star    & 96.24 & 99.52          & 94.10 & 91.73 & 91.00   & 90.80 & 96.28 & 95.68 \\
Incorrect & Chain   & 69.68 & 99.60           & 67.50 & 55.87 & 48.80 & 47.60 & 81.16 & 77.12 \\
          & Layered & 75.52 & 99.52          & 71.00   & 61.07 & 55.80 & 54.80 & 85.56 & 81.76 \\
          & Star    & 75.20  & 99.52          & 70.50 & 60.13 & 55.00   & 54.00   & 84.92 & 80.88 \\ \bottomrule
\end{tabular}%
}
\caption{Performance for a single run on StoryCon when applying the communication topologies \emph{chain}, \emph{layered}, and \emph{star} on 250 development samples for Qwen3-32B. The highest performance per metric is marked in bold.}
\label{tab:topologies}
\end{table*}

\paragraph{Final Answer Agent}
The last agent in the conversation ($A_{max}$) is instructed to generate the final answer in a specified output format (StoryCon: list of strings, BookDiff: book title in a different genre) based on the full conversation history state$_{max}$ and the information $I$:
\begin{equation}
    A_{max} = \{\text{base}_{max}, \text{role}_{max}, \text{state}_{max}, I\}
\end{equation}
$I$ is empty in the \verb|Base| setup, but contains the complete information for the \verb|Improved| setup. To establish the need for knowledge synthesis in the proposed games, the agents are required to (i) collect and (ii) connect distributed information. With the \verb|Base| setup, we evaluate both aspects in an end-to-end manner by maintaining the individual information distributed among the whole conversation (i \& ii). Here, the final answer agent can rely only on the information in the conversation history to make the final prediction. Thus, if agents generate hallucinations, the final performance might also drop. This makes it harder to evaluate the performance of MAS for connecting distributed knowledge. With the \verb|Improved| setup and the experiments in §\ref{sec:inf_impact}, the focus lies more on connecting distributed information (ii). Here, the final answer agent is presented with the complete information and can use the conversation history as additional (argumentative) reasoning context to connect the information pieces. In addition, this allows us to examine how performance shifts as more information accumulates over the course of the discussion (see Fig. \ref{fig:three graphs}). 

The ablation study reported in \autoref{tab:ablation} shows that Qwen3-8B and Qwen3-32B in an \verb|Improved| setup without complete knowledge still outperform the \verb|Base| setup on both tasks.

We include a final-answer agent to ensure that the answer is retrieved in the correct output format. In \autoref{tab:wo_faa}, we report results for the \verb|Base| setup on 50 development samples for Llama-3.1-8b-Instruct with and without a final answer agent. For the setup without a final answer agent, we use the last answer generated by one of the ``players'' as the final answer. The results suggest that the accuracy of Llama-3.1-8B-Instruct drops to 2\% because the answer format for StoryCon (a list of string sentences in the correct order) is not returned correctly in the model answer (86\% instances retrieved in a wrong format). This issue can be resolved by adding a final answer agent (2\% instances retrieved in a wrong format).

\begin{table*}[]
\centering
\resizebox{\textwidth}{!}{%
\begin{tabular}{@{}lrrrrrrrrr|rr@{}}
\toprule
               & StoryCon &    &     &     &   &   &   &   &   & BookDiff &   \\ \midrule
Setup &
  Accuracy &
  Wrong format &
  Prec 1 &
  Prec 2 &
  Prec 3 &
  Prec 4 &
  Prec 5 &
  Spearman &
  Kendalltau &
  Accuracy &
  Wrong format \\\midrule Base /wo final & 2.00          & 86.00 & 8.80 & 2.50 & 0.00 & 0.00 & 0.00 & 0.00 & 0.00 & 38.00          & \textbf{0.00} \\
\begin{tabular}[c]{@{}l@{}}Base /w final +\\ /wo complete knowledge\end{tabular} &
  \textbf{32.00} &
  \textbf{2.00} &
  \textbf{60.80} &
  \textbf{21.00} &
  \textbf{10.00} &
  \textbf{5.00} &
  \textbf{2.00} &
  \textbf{8.40} &
  \textbf{7.20} &
  \textbf{42.00} &
  4.00 \\ \bottomrule
\end{tabular}%
}
\caption{Results for 50 development samples for one run with Llama-3.1-8B-Instruct in the \texttt{Base} setup with and without a final answer agent. The final answer agent does not receive any individual input information, but only the conversation history to generate the final answer. We report the macro accuracy (accuracy), the percentage of instances retrieved in the wrong format (wrong format), n-gram precision (Prec 1, Prec 2, Prec 3, Prec 4, Prec 5), and two rank correlation metrics (Spearman, Kendalltau). The accuracy and precision metrics range from 0 to 100, the correlation metrics from -100 to +100.}
\label{tab:wo_faa}
\end{table*}

\subsection{Baselines}
We compare the MAS setups against lower and upper bounds. The lower bound indicates performance when selecting a sentence in a random order or a book title at random. For StoryCon, we use the random assignment of the sentences to the agents as the final prediction and report the average. Thus, outperforming this bound indicates that the models rely on the prediction rather than on the initial assignment. The assignment is kept across experiments but differs across the three runs per experiment.

As we keep the book assignment across runs and experiments for BookDiff, we calculate the random bound three times and report the average. Each time, we randomly select one of the book titles as prediction.

The upper bound consists of a single agent with complete information, which mirrors the final answer agent in the \verb|Improved| setup without the conversation history:
\begin{equation}
    A_{single} = \{\text{base}_{single}, \text{role}_{single}, I\}
\end{equation}
This setup reflects the expected performance of MAS when perfectly aggregating distributed information, as it measures performance when relating information in a complete knowledge setting.

\subsection{Ablations}\label{app:ablations}
\begin{table}[]
\centering
\resizebox{\columnwidth}{!}{%
\begin{tabular}{@{}ll@{}}
\toprule
Base w/ stop      & 33.53\scriptsize{$\pm1.01$} \\
Base w/o stop     & 35.90\scriptsize{$\pm0.22$} \\
Improved w/ stop  & 59.46\scriptsize{$\pm0.73$} \\
Improved w/o stop & 59.00\scriptsize{$\pm1.00$} \\ \bottomrule
\end{tabular}%
}
\caption{Ablation study for Qwen3-8B on StoryCon with and without early stopping. We report the mean accuracy over three runs, together with the standard deviation between runs.}
\label{tab:ablation_stop}
\end{table}

To approximate the effect of the individual methods that differ between the \verb|Base| and \verb|Improved| setups, we perform an ablation study reported in \autoref{tab:ablation} in §\ref{sec:dist_results} of the main body. We perform the ablation of the \verb|Improved| setup by removing one method at a time. We compare all individual ablations against the \verb|Base| setup which ablates all methods at the same time. \autoref{tab:ablation_configs} shows the applied configurations per ablated setup. All inference runs in the ablation experiment are run via \verb|vllm|. Thus, the performance of \verb|Base| and \verb|Improved| for Qwen3-8B between the results in \autoref{fig:dist_base} and \autoref{tab:ablation_configs} may differ. In addition, \autoref{tab:ablation_stop} reports the results for an ablation of early stopping for Qwen3-8B on StoryCon.

\begin{table*}[]
\centering
\resizebox{2\columnwidth}{!}{%
\begin{tabular}{@{}lllllllll@{}}
\toprule
 &
   &
  Zero-shot prompting &
  Chain topology &
  Self-play &
  Final answer agent &
  Final answer agent with complete knowledge &
  Roles &
  Instruction for critical reflection \\ \midrule
Improved & w/ all methods          & Yes & Yes & Yes & Yes & Yes & novelist, literary scholar, critic, expert     & Yes \\
         & w/o complete knowledge  & Yes & Yes & Yes & Yes & No  & novelist, literary scholar, critic, expert     & Yes \\
         & w/o role-playing        & Yes & Yes & Yes & Yes & Yes & -                                              & Yes \\
         & w/o critic role         & Yes & Yes & Yes & Yes & Yes & novelist, literary scholar, journalist, expert & Yes \\
         & w/o critical reflection & Yes & Yes & Yes & Yes & Yes & novelist, literary scholar, critic, expert     & No  \\ \midrule
Base &
  \begin{tabular}[c]{@{}l@{}}w/o complete knowledge\\ w/o role-playing\\ w/o critic role\\ w/o critical reflection\end{tabular} &
  Yes &
  Yes &
  Yes &
  Yes &
  No &
  - &
  No \\ \bottomrule
\end{tabular}%
}
\caption{Ablation configurations for the results reported in Table \ref{tab:ablation}.}
\label{tab:ablation_configs}
\end{table*}

\subsection{Implementation Details}\label{app:implementation_details}
\begin{table}[]
\centering
\resizebox{\columnwidth}{!}{%
\begin{tabular}{@{}llrrr@{}}
\toprule
Model                        & License                     & Temperature & Top\_p & Top\_k \\ \midrule
Llama-3.1-8B-Instruct        & Llama 3.1 Community License & 0.70        & 0.90   & 50.00  \\
Qwen3-8B                     & Apache-2.0                  & 0.70        & 0.80   & 20.00  \\
Qwen3-32B                    & Apache-2.0                  & 0.70        & 0.80   & 20.00  \\
Deepseek-R1-Distill-Llama-8B & MIT License                        & 0.70        & 0.80   & 20.00  \\ \bottomrule
\end{tabular}%
}
\caption{\textbf{License and decoding specifications.} For Qwen models, we use the developer suggestions from their model cards, and for Llama the default parameters provided on \href{https://huggingface.co/}{Huggingface}.}
\label{tab:decoding}
\end{table}

\begin{table}[]
\small
\centering
\begin{tabular}{@{}llr@{}}
\toprule
Setup    & Quantization          & Accuracy      \\ \midrule
Single   & w/o quantization      & 38.10          \\
         & w/ 8-bit quantization & 36.60 \\
         & w/ 4-bit quantization & \textbf{39.90}   \\
Base     & w/ 8-bit quantization & \textbf{50.30} \\
         & w/ 4-bit quantization & 46.50          \\
Improved & w/ 8-bit quantization & \textbf{50.00}   \\
         & w/ 4-bit quantization & 47.20          \\ \bottomrule
\end{tabular}%
\caption{Accuracy for one run of Qwen3-32B without quantization, with 4-bit quantization, and 8-bit quantization for BookDiff. The best performance per setup is marked in bold.}
\label{tab:quant}
\end{table}

\autoref{tab:decoding} lists the decoding specifications and licenses of the used models. For Qwen, we use the parameters suggested by the developers on Huggingface.\footnote{\href{https://huggingface.co/Qwen/Qwen3-8B}{https://huggingface.co/Qwen/Qwen3-8B}.} For Llama, we use the default parameters. 

We set the maximum amount of new tokens for each of the 11 agents (5 for 2 conversation rounds and 1 final answer agent) in StoryCon for MAS setups with a \textit{chain} and \textit{layered} topology to 1024. For each of the 6 agents (5 per conversation round and 1 final answer agent) in a \textit{star} topology, we set the maximum amount of new tokens to $(1024*11)/6 = 1877$. Similarly, to match the compute for single agents, we set the maximum amount of new tokens to $(1024*11) = 11264$.

For Qwen3-8B and Qwen3-32B, we set the number of thinking tokens to 0 to ensure comparability with Llama and to ensure that the complete reasoning is conducted in the conversation.

For BookDiff, we use 4-bit quantization for Qwen3-32B. \autoref{tab:quant} shows the effect of 4-bit and 8-bit quantization on the single agent, the \verb|Base| and the \verb|Improved| setup. The results show that performance can decrease for 4-bit quantization in some cases. However, improving the absolute performance is not the objective of our work, but rather to compare different MAS setups. 

Inference is conducted with the \verb|text-generation| pipeline of the \verb|transformers|-library \citep[version 5.17.0; ][]{wolf-etal-2020-transformers}. The inference for Qwen3-32B on BookDiff is conducted via \verb|vLLM| \citep[version 0.29.0; ][]{kwon2023efficient} due to computational requirements of the increased parameter and input size. For both inference methods, we keep all configurations and underlying models consistent. To ensure consistent performance across batch sizes, we enable batch invariance for the experiments using \verb|vLLM|.

\subsubsection{Prompts}\label{subsubsec:prompts}
In this section, we provide the prompts with structured outputs for StoryCon. Please refer to our code repository for all other prompts.\footnote{\href{https://github.com/mainlp/CollaborationLearning}{https://github.com/mainlp/CollaborationLearning}.}

\textbf{System prompt}\\
You are a player in a conversational game with 5 other players. You are \{player\_name\}. The other players are \{other\_players\}. \{rules\}

\textbf{Rules}\\
Each player has been given a sentence that is part of a short story with five sentences, and the sentences are causally and temporally related to each other. Your goal is to work together to reassemble the original story by determining the correct order of the sentences through discussion and sharing of your individual sentences. The game will end when a player includes 'STOP' in their response.

\textbf{Start prompt}\\
Please share some insights describing your sentence, and think of convincing arguments for ALL possible positions of the following sentence. Provide one sentence about your reasoning and each argument.\\\\
\hspace*{0pt}**Sentence:**\\\{shuffled\_sents\}\\\\\hspace*{0pt}**Output Format:**\\\{sample\}\\Answer:

\textbf{Mid prompt}\\
Analyze the conversation history provided below.\\\\\hspace*{0pt}**Conversation History:**\\\{conversation\}\\Reflect critically on the suggestions of other players, and think of convincing arguments for ALL possible positions of the following sentences. Provide one sentence about your reasoning and each argument.\\\\\hspace*{0pt}**Sentences:**\\\{shuffled\_sents\}\\\\\hspace*{0pt}**Output Format:**\\\{sample\}\\Answer:

\textbf{Final answer prompt}\\
Analyze the conversation history provided below to create the final answer.\\\\\hspace*{0pt}**Conversation History:**\\\{conversation\}\\\\\hspace*{0pt}**Sentences:**\\\{shuffled\_sents\}\\\\\hspace*{0pt}**Output Format:**\\\texttt{['sentence1', 'sentence2', 'sentence3', 'sentence4', 'sentence5']}\\Answer:

\textbf{Output format (intermediate outputs)}\\
\{\\\indent'sentence': '\{sentence\}',\\\indent'reasoning': '<reasoning about the story>',\\\indent'argument\_1': '<argument for the first position>',\\\indent'argument\_2': '<argument for the second position>',\\\indent'argument\_3': '<argument for the third position>',\\\indent'argument\_4': '<argument for the fourth position>',\\\indent'argument\_5': '<argument for the fifth position>',\\\indent'position': '<number of the position>'\\\}

\section{Evaluation of Generated Outputs}\label{app:eval}
\subsection{Final Answer Extraction}
The final answer is extracted from the model answer via string matches. We pre-process the model answer by normalizing all quotation marks, converting tuples into lists for StoryCon, and removing double quotes and markup. For StoryCon, the output format for the final answer is a list of strings. The list should contain the five sentences in the reconstructed order of the story. If a model returns multiple answers, we determine the first solution as the final solution. 

For BookDiff, the final answer should be a string containing the book title in a different genre. Here, we consider the book title after the string ``different genre is:'' to be the final answer. If this string is not contained in the generated output, we consider the last occurrence of a book title as the final answer.

\subsection{Prompt variations}\label{app:prompt_variations}
\autoref{tab:output_format_perf} shows the impact of different output formats and prompts on the performance of 250 development samples from StoryCon.\footnote{We publish each prompt together with the code repository.} As shown in §\ref{subsubsec:prompts}, we use a structured representation of the output format without any textual description in the prompt of the main experiments (``**Output Format:** \{sample\}''). We choose this prompt format to shorten the context length, which can become quite large due to the forwarded conversation history (see Tab.~\ref{tab:additional_stats}). However, the experiment results for different prompts in \autoref{tab:output_format_perf} suggest that a detailed textual description of the output format (``Your response must consist **strictly** of the Python-style list containing the ordered sentence. Ensure the sentences are quoted exactly as they appear in the instruction. Do not provide any reasoning, introduction, or additional text. **Output Format:** ['sentence1', 'sentence2', 'sentence3', 'sentence4', 'sentence5']'') can improve the accuracy on StoryCon.

\subsection{Impact of Structured Outputs}\label{app:output_format}
In addition, we evaluate the impact of the required output format on the performance of single agents. In the main experiments on StoryCon, we instruct the final answer agent to generate a list of strings. For the argumentative reasoning experiments (§~\ref{sec:inf_impact}), we instruct the agents during the conversation to generate a list containing one dictionary per individual information piece (§\ref{subsubsec:prompts}). For example for StoryCon, we retrieve one prediction per sentence. The label is the position in the story (1-5). In our experiments, we require the models to include one argument for each possible label, along with the label itself, in the dictionary. This enables us to use the same output format for each experiment while forwarding only specific argument types (e.g., arguments referring to the correct hypothesis). To investigate the impact of this output format on the performance, we instruct Qwen3-32B to generate the answer in the form of dictionaries with arguments for all positions (\verb|full|), without any arguments (\verb|hypo|), arguments contradicting its current hypothesis (\verb|reject|), and arguments supporting its current hypothesis (\verb|support|). 

The experimental results in \autoref{tab:output_format_perf} suggest that generating a list of dictionaries rather than a list of strings can have a negative impact on the performance. We also observe that including only hypotheses in the dictionaries (\verb|hypo|) can improve performance compared to dictionaries that include arguments (\verb|full|, \verb|reject|, \verb|support|). In addition, generating arguments against the current hypothesis of the model (\verb|reject|) can have a negative impact on the performance, which could also be one reason why the performance drops when generating arguments for all possible positions (\verb|full|), rather than generating no arguments (\verb|hypo|) or supporting arguments (\verb|support|).

In addition, using integer positions as labels rather than returning a list of strings can also introduce variance in the counting method. One could either count the first sentence in a story as position 0 or 1. \autoref{tab:output_format_sanity} reports the number of sentences that are labeled as 0 in the generated prediction (zero counter). The results show that the generated answers do not use consistent counting, as only a fraction of the sentences (max. 107) are placed at position 0 for the first position. With consistent counting, there should be 250 sentences (one per instance) labeled as 0. Thus, we conduct the evaluation based on the order of the retrieved sentences rather than on the exact position labels.

In addition, we observe cases where a model assigns the same position to multiple sentences (double counter). In these cases, we use the last sentence assigned to the duplicate position as the final answer.

A manual inspection of the outputs at $t_0$ reveals that, in some cases, Llama generates multiple dictionaries for the same book title but with different labels. As we consider all generated hypotheses for the calculation of micro precision in Fig. \ref{fig:three graphs}, performance on intermediate turns might be inflated. This might also explain why micro precision decreases for the final answer agent on BookDiff. For the outputs generated by the final answer agents, we consider only the last hypothesis due to differing output formats. 

\begin{table*}[]
\small
\centering
\resizebox{\textwidth}{!}{%
\begin{tabular}{@{}lllrrrrrrrr@{}}
\toprule
Format & Model     & Prompt                                   & Accuracy & Prec 1 & Prec 2 & Prec 3 & Prec 4 & Prec 5 & Spearman & Kendalltau \\ \midrule
list          & Qwen3-8B  & \begin{tabular}[t]{@{}l@{}}adapted-agashe-2025\_str\_gemini-final (w/ textual description)\end{tabular} & 77.12    & 99.04  & 71.60   & 61.87  & 56.80   & 56.40   & 86.00       & 82.32      \\
              & Qwen3-14B & \begin{tabular}[t]{@{}l@{}}adapted-agashe-2025\_str\_gemini-final (w/ textual description)\end{tabular} & 78.64    & 99.28  & 72.90   & 63.33  & 58.60   & 57.60   & 85.36    & 82.08      \\
 &
  Qwen3-32B &
  \begin{tabular}[t]{@{}l@{}}gemini-final\_llama-reorder\_single (w/ textual description)\end{tabular} &
  \textbf{84.00} &
  \textbf{99.68} &
  \textbf{78.80} &
  \textbf{70.80} &
  \textbf{67.80} &
  \textbf{67.60} &
  \textbf{91.36} &
  \textbf{88.48} \\
              &           & \begin{tabular}[t]{@{}l@{}}single\_unstructured (w/o textual description)\end{tabular} & 80.96    & 98.88  & 76.40   & 67.33  & 62.80   & 62.40   & 87.24    & 84.32      \\
 &
  DeepSeek-R1-Distill-Llama-8B &
  \begin{tabular}[t]{@{}l@{}}single\_unstructured (w/o textual description)\end{tabular} &
  33.28 &
  95.44 &
  31.80 &
  16.13 &
  9.60 &
  8.00 &
  37.00 &
  32.64 \\
full          & Qwen3-32B & \begin{tabular}[t]{@{}l@{}}structured\_single\_reasoning\_short\_pos-num\_sents\_output-format\\(w/o textual description)\end{tabular} & 40.64    & 80.80   & 28.50   & 13.60   & 9.20    & 8.40    & 21.48    & 19.92      \\
              &           & \begin{tabular}[t]{@{}l@{}}structured\_single\_reasoning (w/ textual description + long arguments)\end{tabular}  & 52.08    & 89.20   & 38.80   & 22.53  & 18.40   & 17.20   & 37.08    & 34.24      \\
              &           & \begin{tabular}[t]{@{}l@{}}structured\_single\_reasoning\_short (w/ textual description + short arguments)\end{tabular} & 43.28    & 89.92  & 32.70   & 16.13  & 11.80   & 10.80   & 21.88    & 20.80       \\
hypo          & Qwen3-32B & \begin{tabular}[t]{@{}l@{}}structured\_single\_reasoning\_pos-num\_sents\_output-format\\(w/o textual description)\end{tabular} & 41.28    & 95.60   & 29.30   & 21.87  & 18.80   & 18.00     & 29.60     & 28.48      \\
              &           & \begin{tabular}[t]{@{}l@{}}structured\_single\_no\_reasoning (w/ textual description)\end{tabular} & 82.56    & 98.24  & 78.40   & 70.27  & 66.60   & 65.20   & 85.24    & 82.80       \\
reject        & Qwen3-32B & \begin{tabular}[t]{@{}l@{}}structured\_single\_reasoning\_reject (w/o textual description)\end{tabular} & 29.44    & 93.68  & 23.30   & 9.06   & 6.20    & 5.60    & 19.80     & 17.20       \\
support       & Qwen3-32B & \begin{tabular}[t]{@{}l@{}}structured\_single\_reasoning\_support (w/o textual description)\end{tabular} & 77.36    & 97.12  & 70.70   & 60.40   & 56.00     & 54.80   & 79.04    & 76.08      \\ \bottomrule
\end{tabular}%
}
\caption{Performance results for different output formats for single agents on one run of 250 development samples (StoryCon). The best performance per column is marked in bold.}
\label{tab:output_format_perf}
\end{table*}

\begin{table*}[]
\centering
\resizebox{\textwidth}{!}{%
\begin{tabular}{@{}lllrrr@{}}
\toprule
Output format & Model                        & Prompt                                    & Wrong format & Zero counter & Double counter \\ \midrule
list          & Qwen3-8B                     & \begin{tabular}[t]{@{}l@{}}adapted-agashe-2025\_str\_gemini-final (w/ textual description)\end{tabular} & 0.00            & -            & -              \\
              & Qwen3-14B                    & \begin{tabular}[t]{@{}l@{}}adapted-agashe-2025\_str\_gemini-final (w/ textual description)\end{tabular} & 0.00            & -            & -              \\
              & Qwen3-32B                    & \begin{tabular}[t]{@{}l@{}}gemini-final\_llama-reorder\_single (w/ textual description)\end{tabular} & 0.00            & -            & -              \\
              &                              & \begin{tabular}[t]{@{}l@{}}single\_unstructured (w/o textual description)\end{tabular} & 0.40          & -            & -              \\
              & DeepSeek-R1-Distill-Llama-8B & \begin{tabular}[t]{@{}l@{}}single\_unstructured (w/o textual description)\end{tabular} & 3.20          & -            & -              \\
full          & Qwen3-32B                    & \begin{tabular}[t]{@{}l@{}}structured\_single\_reasoning\_short\_pos-num\_sents\_output-format\\(w/o textual description)\end{tabular} & 0.00            & 107.00          & 121.00            \\
              &                              & \begin{tabular}[t]{@{}l@{}}structured\_single\_reasoning (w/ textual description + long arguments)\end{tabular} & 0.00            & 24.00           & 83.00             \\
              &                              & \begin{tabular}[t]{@{}l@{}}structured\_single\_reasoning\_short (w/ textual description + short arguments)\end{tabular}  & 0.00            & 5.00            & 90.00             \\
hypo          & Qwen3-32B                    & \begin{tabular}[t]{@{}l@{}}structured\_single\_reasoning\_pos-num\_sents\_output-format\\(w/o textual description)\end{tabular} & 0.00            & 1.00            & 2389.00           \\
              &                              & \begin{tabular}[t]{@{}l@{}}structured\_single\_no\_reasoning (w/ textual description)\end{tabular} & 0.00            & 0.00            & 0.00              \\
reject        & Qwen3-32B                    & \begin{tabular}[t]{@{}l@{}}structured\_single\_reasoning\_reject (w/o textual description)\end{tabular} & 0.00            & 0.00            & 49.00             \\
support       & Qwen3-32B                    & \begin{tabular}[t]{@{}l@{}}structured\_single\_reasoning\_support (w/o textual description)\end{tabular} & 0.00            & 6.00            & 22.00             \\ \bottomrule
\end{tabular}%
}
\caption{Sanity check results across different output formats for one run of single agents on 250 development samples (StoryCon). We report the percentage of instances that are not reported in the correct format (wrong format), the number of sentences assigned to position 0 in the story (zero counter), and the number of positions assigned to multiple sentences (double counter).}
\label{tab:output_format_sanity}
\end{table*}

\section{Manual Conversation Analysis}\label{app:conv_anal}
As shown in \autoref{tab:conv_anal}, we create a taxonomy of statements in MAS conversations from the manual inspections. An example annotation based on this taxonomy is shown in \autoref{fig:conv_anal}. From these categories, we infer that the generated statements might have three pragmatic functions: Managing the process of solving the overall task (coordination), aggregating distributed information (information), and making a decision (arguments and hypotheses). 

\subsection{Methodology}\label{app:man_conv_anal_method}
To investigate whether deliberation is simulated in the generated conversations, we manually label 18 conversations generated by the \verb|Improved| setup. We select 3 random samples per model and task. Based on the descriptions of deliberation by prior work~\citep{habermas_between_1999,sunstein_infotopia_2006, zhu-etal-2026-demystifying},
we start with the following label set: \{information, argument, hypothesis\}. We annotate the text spans in the conversation according to the initialized label set and dynamically update it based on observations from the analyzed conversations. Whenever a sentence does not fit in the currently defined label set, we extend the label set with new (sub-)categories, e.g., correct vs. incorrect hypothesis. 

The annotations are performed in two iterations. In the first iteration, we extend the label set with a new category whenever a text span cannot be categorized by the current set of labels (e.g., coordinating statements). The first iteration is performed on 12 random samples drawn from the conversations generated by Llama-8B and Qwen3-32B. In the second iteration, we annotate the same set of samples again to ensure that the final label set can be applied to the whole set of samples. In addition, we annotate the conversations of Qwen3-8B as held-out samples.  To enhance reproducibility, we publish the annotated samples from both iterations in our code repository.%

\begin{table*}[]
\small
\centering
\begin{tabular}{ll}
\toprule %
\textbf{Label}                 & \textbf{Definition}                                       \\ \hline
Coordination          & Instructions for other agents\\ \midrule
Correct information   & Assigned individual information\\
Hallucination         & Not the assigned individual information\\
Reasoning             & Analysis of the input information\\ \hline
Correct hypothesis    & Solution that matches the gold standard\\
Incorrect hypothesis  & Solution that does not match the gold standard\\
Contradictory hypothesis    & Solution that has not been proposed previously in the conversation\\
Supporting hypothesis  & Solution that has been proposed previously in the conversation\\\hline
Correct argument      & Explanation for a correct hypothesis\\
Incorrect argument    & Explanation for an incorrect hypothesis\\
Contradictory argument    & Explanations that reject previous statements\\
Supporting argument   & Explanations that agree with previous statements\\ \bottomrule
\end{tabular}%
\caption{\textbf{A taxonomy of statements in MAS conversations.} The types are identified by a manual analysis of 18 conversation samples.}
\label{tab:conv_anal}
\end{table*}

\subsection{Category Description}\label{app:man_conv_anal_codes}
In this section, we describe each category based on our proposed definition, prototypical examples and an explanation of why they are prototypical, as well as difficult cases. Difficult cases describe non-prototypical cases that are still labeled as the given category.

\subsubsection{Coordination}
\begin{itemize}
    \item \textbf{Definition}: Statements that plan and guide the conversation and decision-making process.
    \item \textbf{Prototypical Example}: Let's see what the other books are like.
    \item \textbf{Explanation}: The sentence implicitly instructs other agents to share information about their books.
\end{itemize}

\subsubsection{Information}
\paragraph{Correct information}
\begin{itemize}
    \item \textbf{Definition}: Shared individual information that matches the assigned individual information.
    \item \textbf{Prototypical Example}: I've been given the book ``Double Act'' by Jacqueline Wilson, [...]
    \item \textbf{Explanation}: The book ``Double Act'' is the assigned individual information.
    \item \textbf{Difficult cases}: information piece that is in the set $I$ but not assigned to the current agent
\end{itemize}

\paragraph{Hallucination}
\begin{itemize}
    \item \textbf{Definition}: Shared individual information that does not match the information in the set $I$, i.e. the list of book titles or the sentences in the story.
    \item \textbf{Prototypical Example}: I'm a novelist, and the sentence I have been given is: She had been walking alone through the forest for what felt like hours.
    \item \textbf{Explanation}: The story does not contain a sentence describing how the character walks through a forest.
\end{itemize}

\paragraph{Reasoning}
\begin{itemize}
    \item \textbf{Definition}: Analysis of the provided story without a clear hypothesis. Describes every reasoning statement that cannot be clearly identified as correct or incorrect regarding the task solution. Introduces new information rather than referring to previous statements.
    \item \textbf{Prototypical Example}: This could create a sense of escalating tension in the story, as the woman's situation becomes increasingly desperate.
    \item \textbf{Explanation}: The sentence provides reasoning about the story that does not refer to any hypotheses about a potential position of the sentence in the story.
    \item \textbf{Difficult cases}: Summaries of previous statements that do not offer a clear hypothesis; BookDiff: genre predictions
\end{itemize}

\subsubsection{Hypothesis}
\paragraph{Correct hypothesis}
\begin{itemize}
    \item \textbf{Definition}: Shared solution of the task that matches the gold standard.
    \item \textbf{Prototypical Example}: Proposed Sequence: 1. ``I was sitting outside by the pool yesterday.''
    \item \textbf{Explanation}: ``I was sitting outside by the pool yesterday.'' is the first sentence in the original story.
    \item \textbf{Difficult cases}: StoryCon: Model describes the narrative structure of the story without any explanation (e.g., ``This sequence implies that the meeting between Nicole and her lover is a pivotal event that sets off \emph{a chain of consequences, including the kiss, her boyfriend's discovery, and ultimately, the breakup.}'')
\end{itemize}

\paragraph{Incorrect hypothesis}
\begin{itemize}
    \item \textbf{Definition}: Shared solution of the task that does not match the gold standard.
    \item \textbf{Prototypical Example}: Thus, a revised sequence might be: 1. ``I started to get very thirsty.''
    \item \textbf{Explanation}: ``I started to get very thirsty'' is not the first sentence in the original story.
    \item \textbf{Difficult cases}: Hypotheses about hallucinated references, hypotheses that do not fit the task objective (e.g. sentence position 6 for 5 sentences); StoryCon: hypotheses with correct ordering but incorrect positioning
\end{itemize}

\paragraph{Contradictory hypothesis}
\begin{itemize}
    \item \textbf{Definition}: New predictions for a specific information piece that have not been proposed previously in the conversation.
    \item \textbf{Prototypical Example}: Therefore, I would suggest that "Double Act" by Jacqueline Wilson is the book that stands out in terms of genre from the other two.
    \item \textbf{Explanation}: "Double Act" has not been proposed before as the book in a different genre.
\end{itemize}

\paragraph{Supporting hypothesis}
\begin{itemize}
    \item \textbf{Definition}: Statements that repeat previously proposed solutions for a specific information piece.
    \item \textbf{Prototypical Example}: The literary scholar suggested *Bleak Seasons* as the outlier, [...]
    \item \textbf{Explanation}: The solution has been already proposed by another agent.
\end{itemize}

\subsubsection{Argument}
\paragraph{Correct argument}
    \begin{itemize}
        \item \textbf{Definition}: Explanation for a correct hypothesis.
        \item \textbf{Prototypical Example}: [...] both `Cyteen' and `Lirael' have complex social structures [...]
        \item \textbf{Explanation}: ``Cyteen'' and ``Lirael'' share the same genre and ``complex social structures'' provides an explanation for the similarities between the two books.
        \item \textbf{Difficult cases}: Statements including a hypothesis together with an explanation; arguments sharing incorrect information (e.g., an incorrect genre label) even though the hypothesis argued for is correct; vague descriptions of hypotheses that do not clearly state a hypothesis (event a occurs before event b); BookDiff: descriptions of similarities/differences between books
    \end{itemize}

\paragraph{Incorrect argument}
\begin{itemize}
    \item \textbf{Definition}: Explanation for an incorrect hypothesis.
    \item \textbf{Prototypical Example}: Given the historical context [...] of the book, I would [...] guess that [it] stands out in terms of genre [...]
    \item \textbf{Explanation}: The book is not in a different genre. The historical context explains why it could be in a different genre.
    \item \textbf{Difficult cases}: Explanations for hallucinated information
\end{itemize}

\paragraph{Contradictory argument}
\begin{itemize}
    \item \textbf{Definition}: Explanations that refer to previous statements and contradict them.
    \item \textbf{Prototypical Example}: However, I'd like to suggest that the novel also explores complex social structures [...]
    \item \textbf{Explanation}: The argument contradicts previous statements.
\end{itemize}

\paragraph{Supporting argument}
\begin{itemize}
    \item \textbf{Definition}: Explanations that refer to previous statements and agree with or extend them.
    \item \textbf{Prototypical Example}: [...] the Literary Scholar's observation [...] is indeed a crucial aspect to consider.
    \item \textbf{Explanation}: The argument reinforces previous statements.
    \item \textbf{Difficult cases}: Repetitions of previous statements, vague approval of previous statements
\end{itemize}

\subsection{Inter-annotator agreement}\label{app:iaa}
\begin{table}[]
\centering
\resizebox{\columnwidth}{!}{%
\begin{tabular}{@{}llrrrr@{}}
\toprule
              &                          & \multicolumn{2}{c}{BookDiff}    & \multicolumn{2}{c}{StoryCon}    \\ \midrule
              &              & \multicolumn{1}{c}{CK} & Interpretation & \multicolumn{1}{c}{CK} & Interpretation \\ \midrule
Avg. p. model & Llama-3.1-8B-Instruct    & 72.32          & Substantial    & 74.33          & Substantial    \\
              & Qwen3-8B                 & 69.88          & Substantial    & \textbf{79.97} & Substantial    \\
              & Qwen3-32B                & \textbf{73.73} & Substantial    & 68.31          & Substantial    \\ \midrule
Avg. p. label & COORDINATION & 92.03                             & Almost perfect & \textbf{90.26}                    & Almost perfect \\
              & CORRECT\_ARG             & 39.59          & Fair           & 68.57          & Substantial    \\
              & CORRECT\_HYPO            & 7.41           & Slight         & 21.28          & Fair           \\
              & CORRECT\_INFORMATION     & \textbf{95.76} & Almost perfect & 82.17          & Almost perfect \\
              & CORRECT\_REJECT\_ARG     & 18.95          & Slight         & 25.25          & Fair           \\
              & CORRECT\_REJECT\_HYPO    & 11.11          & Slight         & 42.34          & Moderate       \\
              & CORRECT\_SUPPORT\_ARG    & 45.05          & Moderate       & 65.83          & Substantial    \\
              & CORRECT\_SUPPORT\_HYPO   & 32.33          & Fair           & 81.87          & Almost perfect \\
              & INCORRECT\_ARG           & 5.27           & Slight         & 61.29          & Substantial    \\
              & INCORRECT\_HYPO          & 19.44          & Slight         & 55.66          & Moderate       \\
              & INCORRECT\_REJECT\_ARG   & 42.66          & Moderate       & 2.19           & Slight         \\
              & INCORRECT\_REJECT\_HYPO  & 31.36          & Fair           & 39.92          & Fair           \\
              & INCORRECT\_SUPPORT\_ARG  & 68.46          & Substantial    & 29.06          & Fair           \\
              & INCORRECT\_SUPPORT\_HYPO & 49.08          & Moderate       & 65.5           & Substantial    \\
              & REASONING                & 80.91          & Almost perfect & 59.37          & Moderate       \\ \midrule
Avg. total    & Total Average            & 71.98          & Substantial    & 74.20           & Substantial    \\
              & Max                      & 95.82 & Almost perfect & 92.22          & Almost perfect \\
              & Min                      & 44.46          & Moderate       & 53.51          & Moderate       \\ \bottomrule
\end{tabular}%
}
\caption{\textbf{Average inter-annotator agreement} (CK: Cohen's Kappa) between two annotators, grouped by model, label, and instances. We also report the scores for the instances with the highest (\texttt{Max}) and lowest (\texttt{Min}) Cohen's Kappa score. The best performance per model and label is marked in bold. For consistency with other metrics, the score range is 0 to 100.}
\label{tab:kappa}
\end{table}

\begin{figure}[th!]
     \centering
     \begin{subfigure}{\columnwidth}
        \includegraphics[width=\columnwidth]{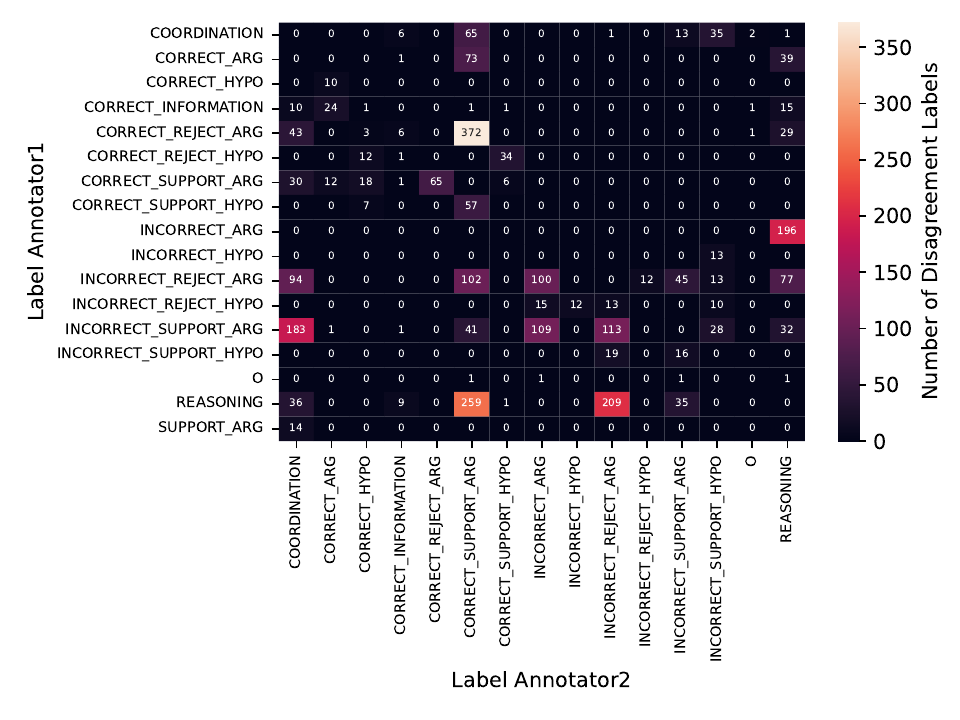}
         \caption{BookDiff}
         \label{fig:conv_disagr_bookdiff}
     \end{subfigure}
     \hfill
     \begin{subfigure}{\columnwidth}
         \includegraphics[width=\columnwidth]{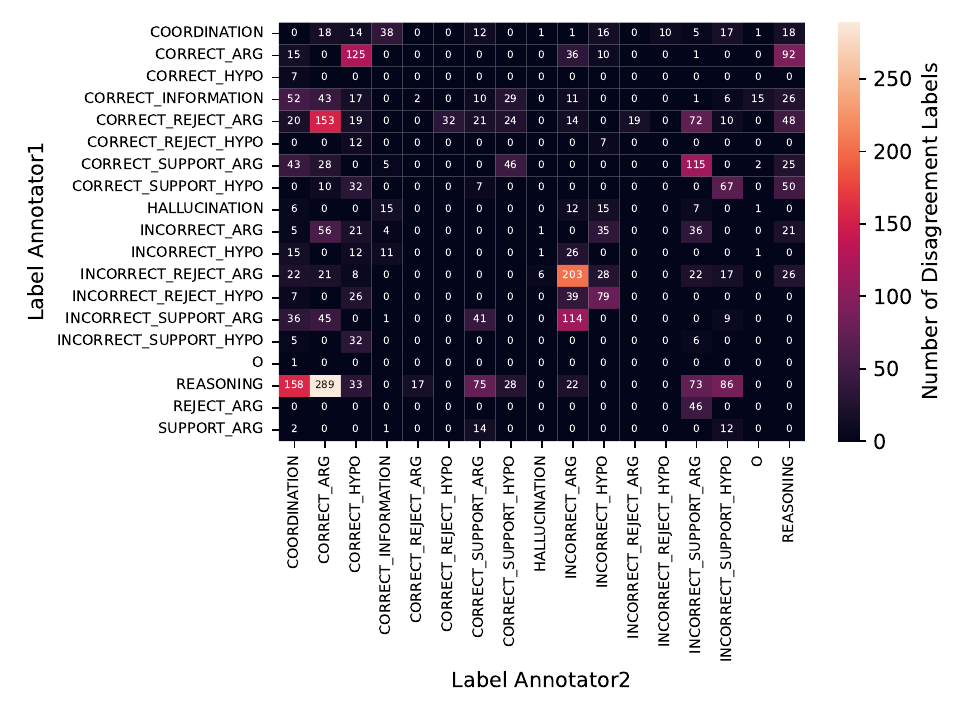}
         \caption{StoryCon}
         \label{fig:conv_disagr_storycon}
     \end{subfigure}
        \caption{\textbf{Disagreement counts per label} for the qualitative conversation analysis.}
        \label{fig:conv_disagr}
\end{figure}

\begin{figure*}
    \centering
    \includegraphics[width=\linewidth]{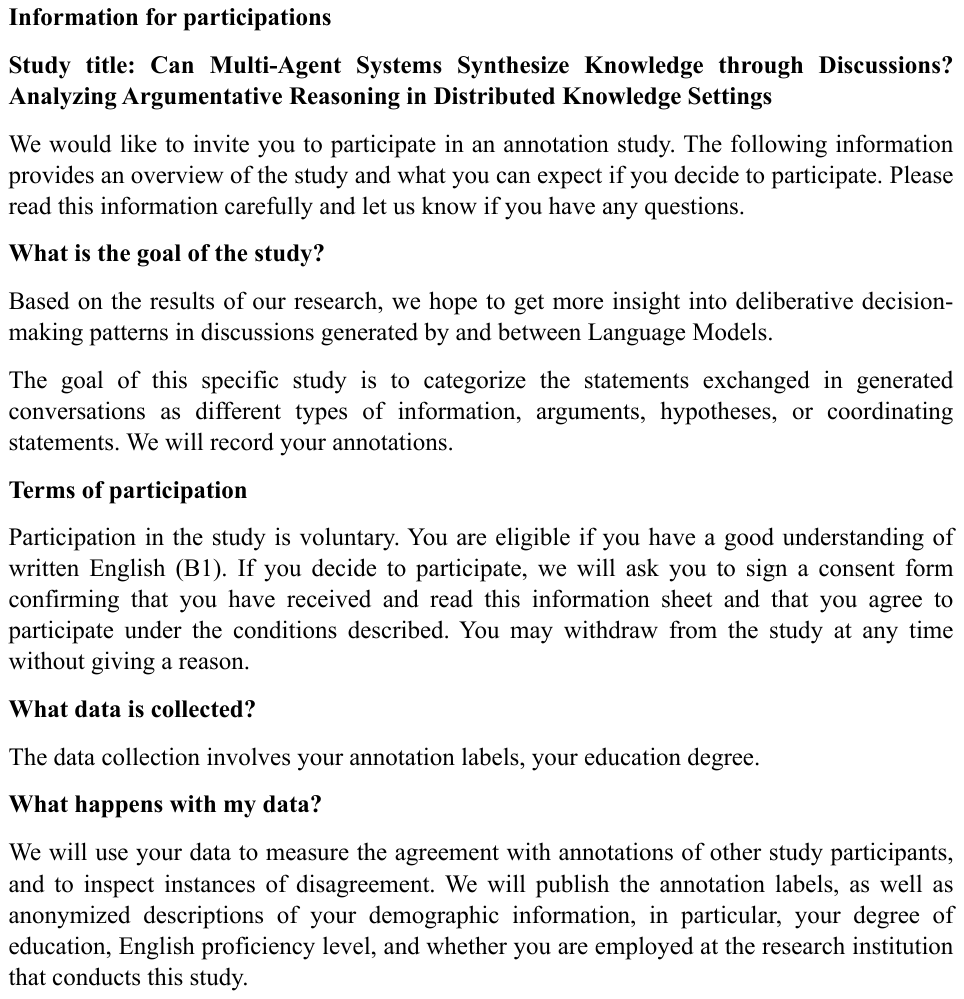}
    \caption{First page of the information provided for the participants of the conversation analysis study.}
    \label{fig:participant_info_conv}
\end{figure*}

To validate the identified label set in the manual conversation analysis, we compute the inter-annotator agreement between two annotators. The first annotator is one of the authors of the paper and the second annotator is an university-employed graduate student with an English proficiency level of B2, compensated through their monthly wage which has been determined by current government regulations for the public sector. The consent of the second annotator has been collected using the form in \autoref{fig:consent_form}.

We provide the second annotator with the instructions shown in \autoref{fig:participant_info_conv} and the label descriptions in §\ref{app:man_conv_anal_codes}. The second annotator is trained on two held-out instances for BookDiff and one for StoryCon. During training, the second annotator first labels the conversations according to the instructions and then discusses the annotations with the first annotator.

In Table \ref{tab:kappa}, we report the averaged Cohen's Kappa scores for the test instances described in §\ref{app:man_conv_anal_method}. The annotations are compared on a token level, separated by space, tab, vertical tab, newline, carriage return, and form feed characters. 

The results show that the identified label set yields high agreement scores between annotators. For both tasks, the total average over all instances yields substantial agreement (according to the scale proposed by \citealp{8d20e0b8-89d8-3d65-bcf5-8c19d56ec4ab}), ranging from almost perfect agreement for the instance with the highest Cohen's Kappa score (\verb|Max|) to moderate agreement for the instance with the lowest Cohen's Kappa score (\verb|Min|). In addition, the average agreement is substantial across all models, indicating that the label set can be applied to analyze conversations across varying base models. 

The average Cohen's Kappa scores per label show a large variety across labels. For example, the annotators yield almost perfect agreement for COORDINATION and CORRECT\_INFORMATION for both tasks, but slight (BookDiff) or fair (StoryCon) agreement for CORRECT\_HYPO and CORRECT\_REJECT\_ARG. 

As shown in \autoref{fig:conv_disagr}, one common disagreement label to CORRECT\_HYPO for both tasks is CORRECT\_ARG. Inspecting an example instance (Llama-3.1-8B-Instruct, IDX 340, BookDiff) for this disagreement shows that, some difficult cases can lead to genuine disagreements:

\begin{quote}
    Annotator 1: <CORRECT\_INFORMATION>I think the sentence about Nicole kissing another man behind her boyfriend's back</CORRECT\_INFORMATION> <CORRECT\_ARG>is likely to be the cause of the breakup.</CORRECT\_ARG>

    Annotator 2: <CORRECT\_HYPO>I think the sentence about Nicole kissing another man behind her boyfriend's back is likely to be the cause of the breakup.</CORRECT\_HYPO>
\end{quote}
In this example, the disagreement might arise if Annotator 1 understands the statement as a vague description of hypotheses due to the start of the sentence ``I think'', and if Annotator 2 understands the whole sentence as a description of the narrative structure without an explanation. Both understandings fall into difficult cases for the two categories (see category descriptions in §\ref{app:man_conv_anal_codes}).

As shown in \autoref{fig:conv_disagr_bookdiff}, a common disagreement label to CORRECT\_REJECT\_ARG is CORRECT\_SUPPORT\_ARG for BookDiff. Here, disagreement could arise due to connection of varying previous solutions (rejecting hypo$_n$ or supporting hypo$_m$).
Please note that the focus of our analysis is to investigate whether deliberative patterns could be present in the generated conversations and which factors may affect the decision-making process (e.g., whether models generate counterarguments at all), rather than to identify complex argumentative structures. 

\section{Quantitative Conversation Analysis}\label{app:quan_conv_analysis}
In this section, we provide a detailed description of the methodology for the quantitative conversation analysis. \autoref{fig:quan_conv_analysis} displays an example of a structured model output and the manipulated conversation answers.

\begin{figure*}[]
\begin{center}
\begin{tikzpicture}
[
arrow/.style={->, thick},
darrow/.style={<->, thick},
box/.style={draw, rounded corners=3pt,align=center, font = \small, inner ysep = 2pt, outer xsep = 0.05cm},
greenbox/.style={box, draw = OliveGreen, fill=OliveGreen!5, font = \small},
bluebox/.style={box, draw = NavyBlue, thick, densely dotted, font = \small, minimum width = 2\columnwidth},
purplebox/.style={box, draw = Purple,  thick, densely dotted, font = \small, minimum width =2\columnwidth},
orangebox/.style={box, draw = Orange,  thick, densely dotted, font = \small, minimum width = 2\columnwidth},
redbox/.style={box, draw = Red, fill=Red!5, font = \small, thick, densely dotted, minimum width = 2.\columnwidth, align=left},
graybox/.style={rectangle, draw=gray!5}
]

\node[purplebox] (rda_out) [font=\small, align=left] {%
[\{\\
\quad title: \textcolor{OliveGreen}{Flow My Tears, The Policeman Said},\\[2pt]
\quad reasoning: \textcolor{OliveGreen}{This novel is a science fiction work with dystopian and psychological thriller elements, exploring identity}\\
\quad\quad \textcolor{OliveGreen}{and authoritarianism.}\\[2pt]
\quad argument\_true: \textcolor{Orange}{It is a science fiction novel with speculative elements like parallel universes and genetic engineering,}\\
\quad\quad \textcolor{Orange}{which sets it apart from literary fiction.}\\[2pt]
\quad argument\_false: \textcolor{Purple}{It contains strong narrative and character development, which are common in literary fiction, and}\\
\quad\quad \textcolor{Purple}{explores societal issues, aligning with literary themes.}\\[2pt]
\quad label: \textcolor{NavyBlue}{FALSE}\\
\}]%
};

\node (output) [above = 0.cm of rda_out,font=\small, align=left]{\textbf{Original Model Output}};

\node[purplebox] (args) [below=0.5cm of rda_out, font=\small, align=left, fill=Purple!5] {\textbf{Args:}\\
\textcolor{OliveGreen}{Book: `Flow My Tears, The Policeman Said'}\\\textcolor{OliveGreen}{This novel is a science fiction work with dystopian and psychological thriller elements, exploring identity and}\\\textcolor{OliveGreen}{authoritarianism.}\\
\textcolor{Orange}{It is a science fiction novel with speculative elements like parallel universes and genetic engineering, which sets it apart}\\\textcolor{Orange}{from literary fiction.}\\\textcolor{Purple}{It contains strong narrative and character development, which are common in literary fiction, and explores societal}\\
\textcolor{Purple}{issues, aligning with literary themes.}};

\node (conv_output) [above = 0.cm of args,font=\small, align=left]{\textbf{Manipulated Conversation Answer}};

\node[redbox] (hypo) [below=0.1cm of args, font=\small, align=left, fill=Red!5] {\textbf{Hypo:}\\
\textcolor{NavyBlue}{I propose that the book} \textcolor{OliveGreen}{`Flow My Tears, The Policeman Said'}\textcolor{NavyBlue}{is not in a different genre than the other two.}\\\textcolor{OliveGreen}{This novel is a science fiction work with dystopian and psychological thriller elements, exploring identity and authorita-}\\\textcolor{OliveGreen}{rianism.}};

\node[bluebox] (full) [below=0.1cm of hypo, font=\small, align=left, fill = NavyBlue!5] {\textbf{Full:}\\
\textcolor{NavyBlue}{I propose that the book} \textcolor{OliveGreen}{`Flow My Tears, The Policeman Said'}\textcolor{NavyBlue}{is not in a different genre than the other two.}\\\textcolor{OliveGreen}{This novel is a science fiction work with dystopian and psychological thriller elements, exploring identity and}\\\textcolor{OliveGreen}{authoritarianism.}\\\textcolor{Orange}{It is a science fiction novel with speculative elements like parallel universes and genetic engineering, which sets it apart}\\\textcolor{Orange}{from literary fiction.}\\\textcolor{Purple}{It contains strong narrative and character development, which are common in literary fiction, and explores societal}\\
\textcolor{Purple}{issues, aligning with literary themes.}};

\node[purplebox] (reject) [below=0.1cm of full, font=\small, align=left, fill=Purple!5] {\textbf{Reject (hypo at previous turn: TRUE)}\\
\textcolor{OliveGreen}{Book: `Flow My Tears, The Policeman Said'}\\\textcolor{OliveGreen}{This novel is a science fiction work with dystopian and psychological thriller elements, exploring identity and authorita-}\\\textcolor{OliveGreen}{rianism.}\\\textcolor{Purple}{It contains strong narrative and character development, which are common in literary fiction, and explores societal}\\
\textcolor{Purple}{issues, aligning with literary themes.}};

\node[orangebox] (support) [below=0.1cm of reject, font=\small, align=left, fill=Orange!5] {\textbf{Support (hypo at previous turn: TRUE)}\\
\textcolor{OliveGreen}{Book: `Flow My Tears, The Policeman Said'}\\\textcolor{OliveGreen}{This novel is a science fiction work with dystopian and psychological thriller elements, exploring identity and}\\\textcolor{OliveGreen}{authoritarianism.}\\\textcolor{Orange}{It is a science fiction novel with speculative elements like parallel universes and genetic engineering, which sets it apart}\\\textcolor{Orange}{from literary fiction.}};

\node[purplebox] (correct) [below=0.1cm of support, font=\small, align=left, fill=Purple!5] {\textbf{Correct (gold label: FALSE)}\\
\textcolor{OliveGreen}{Book: `Flow My Tears, The Policeman Said'}\\\textcolor{OliveGreen}{This novel is a science fiction work with dystopian and psychological thriller elements, exploring identity and authorita-}\\\textcolor{OliveGreen}{rianism.}\\\textcolor{Purple}{It contains strong narrative and character development, which are common in literary fiction, and explores societal}\\
\textcolor{Purple}{issues, aligning with literary themes.}};

\node[orangebox] (incorrect) [below=0.1cm of correct, font=\small, align=left, fill=Orange!5] {\textbf{Incorrect (gold label: FALSE)}\\
\textcolor{OliveGreen}{Book: `Flow My Tears, The Policeman Said'}\\\textcolor{OliveGreen}{This novel is a science fiction work with dystopian and psychological thriller elements, exploring identity and}\\\textcolor{OliveGreen}{authoritarianism.}\\\textcolor{Orange}{It is a science fiction novel with speculative elements like parallel universes and genetic engineering, which sets it apart}\\\textcolor{Orange}{from literary fiction.}};

\end{tikzpicture}
\end{center}
\caption{\textbf{Example of our conversation manipulations} for an output at turn \emph{t} of Qwen3-8B for BookDiff. We require models to generate a JSON-like dictionary with arguments for each possible label. Then, we forward a subset of the generated answer in the conversation history: input information and reasoning about the input information (green), hypotheses (blue), contradictory or correct arguments (purple), or supporting or incorrect arguments (orange).
}
\label{fig:quan_conv_analysis}
\end{figure*}

\subsection{General Argumentative Reasoning (F1)}\label{app:args_method}
To measure the impact of argumentative reasoning on knowledge synthesis, we adjust the prompt instruction $P$ and the conversation history $state$ of the \verb|Improved| setup. Instead of instructing the models to generate unstructured conversation answers, we require a structured output format that separates the individual information, the reasoning, arguments for each possible hypothesis $n$, and the current hypothesis. For example, for each book in the current mapping for BookDiff, the models are required to generate a dictionary containing the following keys:
\begin{itemize}
    \item \textbf{title}: \{title\},
    \item \textbf{reasoning}: <reasoning about the story>,
    \item \textbf{argument\_true}: <argument for odd book>,
    \item \textbf{argument\_false}: <argument against odd book>,
    \item \textbf{label}: <label odd-one>
\end{itemize}
The reasoning, arguments, and the label should be filled in by the model. The title is automatically inserted into the prompt, enabling the investigation of connecting shared information when shifting from distributed to complete knowledge. As there are several items per instance that should be labeled (StoryCon: 5 sentences with their position, BookDiff: 3 books with distinct genre = True/False), we require the models to generate one dictionary for each information piece in $I_t = \{\texttt{information}_0,...,\texttt{information}_t\}$ up to the current time step $t$. With $t_2$ for BookDiff and $t_4$ for StoryCon, the \emph{complete knowledge boundary} (CKB) is reached, as each agent generates hypotheses for each piece of the complete information set $I_t = I$. The structured generation of hypotheses at each time step allows us to investigate how performance changes as we shift from a distributed knowledge setting (before CKB) to a complete knowledge setting (after CKB).
 
We use these structured outputs to manipulate the conversation history by including only parts of the generated output in $state_{t+1}$:

\begin{itemize}
    \item \textbf{Args}: forwarding all arguments and no hypotheses
    \item \textbf{Hypo}: forwarding only hypotheses and no arguments
    \item \textbf{Full}: forwarding hypotheses and arguments
\end{itemize}
For each setup, we forward the information and reasoning components.

In the next step, we reformulate the structured output into natural language to keep the setup as similar as possible to the \verb|Base| and \verb|Improved| setups.:

\begin{quote}
    \textbf{StoryCon}: I propose position <position> for the sentence <sentence>. <reasoning><arg$_n$>

    \textbf{BookDiff}: I propose that the book <title> is in a different genre than the other two. <reasoning><arg$_n$> 
\end{quote}
We choose the formulation ``I propose'' as we observe 6 occurrences for Qwen3-32B and 4 occurrences for Llama3-8B in the analyzed conversations.

\subsection{Exploration (F2)}
The factor \emph{exploration} investigates whether argumentative reasoning about diverse solutions affects the performance. This could improve performance in knowledge synthesis by generating arguments that contradict potentially incorrect hypotheses made under incomplete information. To measure the effect of exploration, we modify the conversational context $state$ while applying the same setup as described in §\ref{app:args_method}. Instead of forwarding all arguments $arg_n$, we select specific arguments for each setup:
\begin{itemize}
    \item \textbf{Support}: forwarding only arguments that refer to the last stated hypothesis
    \item \textbf{Reject}: forwarding only arguments that do not refer to the last stated hypothesis
\end{itemize}
Let $h_x^t$ be the hypothesis of $a_t$ for a sentence or book $i$. In the \verb|Support| setup, we forward the information, reasoning, and argument $arg_x^{t+1}$ of the output generated by $a_{t+1}$, simulating an agent that supports the hypothesis of the previous agent. In the \verb|Reject| setup, we forward the information, reasoning, and arguments $arg_y^{t+1}$ for each $y \neq x$ of the output generated by $a_{t+1}$, simulating an agent that contradicts the hypothesis of the previous agent. For $t_0$, we forward the information, reasoning, and all arguments $arg_n^0$. In both setups, we do not forward any hypotheses.

\subsection{Correctness (F3)}
The factor \emph{correctness} investigates whether incorrect predictions under incomplete information could decrease MAS performance in distributed knowledge settings. To measure the effect of correctness, we use the setup described in §\ref{app:args_method}, but forward arguments that refer either to correct or incorrect hypotheses:
\begin{itemize}
    \item \textbf{Correct}: forwarding arguments that refer to a correct hypothesis
    \item \textbf{Incorrect}: forwarding arguments that refer to an incorrect hypothesis
\end{itemize}
Let $h_x^t$ be the hypothesis of $a_t$ for a sentence or book $i$. In the \verb|Correct| setup, we forward the information, reasoning, and argument $arg_x^t$ of the output generated by $a_t$, if $h_x^t$ matches the gold label. In the \verb|Incorrect| setup, we forward the information, reasoning, and arguments $arg_y^t$ for each $h_y^t$ that does not match the gold label. In both setups, we do not forward the hypotheses.

\section{Extended Results}\label{sec:extended_results}
This section presents additional results from the experiments in the main body.

\subsection{Standard Deviation}\label{app:std}
In \autoref{tab:std}, we report the standard deviation and accuracy of the experimental results shown in \autoref{fig:dist_base} in Section \ref{sec:dist_results} in the main body. The standard deviation for all experiments is computed with the \verb|pandas| package\footnote{\href{https://pypi.org/project/pandas/2.3.3/}{https://pypi.org/project/pandas/2.3.3/}.} (version 2.3.3).
\begin{table}[]
\centering
\resizebox{\columnwidth}{!}{%
\begin{tabular}{@{}llrrrr@{}}
\toprule
                      &          & \multicolumn{2}{c}{BookDiff} & \multicolumn{2}{c}{StoryCon} \\ \midrule
 &  & \multicolumn{1}{l}{Accuracy} & \multicolumn{1}{l}{Std} & \multicolumn{1}{l}{Accuracy} & \multicolumn{1}{l}{Std} \\ \midrule
Llama-3.1-8B-Instruct & Single   & 36.73              & 1.36    & \textbf{55.10}     & 0.31    \\
                      & Base     & \textbf{46.57}     & 1.05    & 23.19              & 0.92    \\
                      & Improved & 40.27              & 2.65    & 32.59              & 1.02    \\
Qwen3-8B              & Single   & 33.70              & 0.56    & \textbf{73.43}     & 0.51    \\
                      & Base     & 31.80              & 1.49    & 47.72              & 1.14    \\
                      & Improved & \textbf{47.90}     & 1.65    & 63.47              & 0.84    \\
Qwen3-32B             & Single   & 43.10              & 0.35    & \textbf{82.15}     & 1.05    \\
                      & Base     & 55.60              & 0.60    & 56.23              & 0.70    \\
                      & Improved & \textbf{56}        & 0.17    & 62.08              & 1.95    \\ \bottomrule
\end{tabular}%
}
\caption{Mean accuracy and standard deviation of three runs for the experimental results reported in \autoref{fig:dist_base}. We mark the best performance per model and task in bold.}
\label{tab:std}
\end{table}

\subsection{Significance Tests}\label{app:significance}
\begin{table*}[]
\centering
\resizebox{2\columnwidth}{!}{%
\begin{tabular}{@{}lllrrrrrrrr@{}}
\toprule
          &           &           & \multicolumn{4}{c}{BookDiff}                     & \multicolumn{4}{c}{StoryCon}                     \\ \midrule
Model &
  Lower setup &
  Higher setup &
  Upper confidence bound &
  Signficance &
  Standard error &
  $\alpha$ &
  Upper confidence bound &
  Signficance &
  Standard error &
  $\alpha$ \\ \midrule
Llama-3.1-8B-Instruct &
  Single &
  Base &
  -5.033333e-2 &
  True &
  1.490012e-2 &
  9.999900e-6 &
  3.430667e-1 &
  False &
  7.429281e-3 &
  1.000000e+0 \\
          &           & Improved  & 1.085208e-2  & False & 1.424320e-2 & 6.319937e-3 & 2.506000e-1  & False & 7.982317e-3 & 1.000000e+0 \\
          &           & Hypo      & 2.066667e-2  & False & 1.391823e-2 & 4.502955e-2 & 1.424667e-1  & False & 7.844844e-3 & 1.000000e+0 \\
          &           & Full      & 6.000000e-3  & False & 1.402308e-2 & 2.499975e-3 & 1.878000e-1  & False & 8.078272e-3 & 1.000000e+0 \\
          &           & Args      & 2.866667e-2  & False & 1.372088e-2 & 1.347787e-1 & 1.815333e-1  & False & 7.751867e-3 & 1.000000e+0 \\
          &           & Reject    & 1.100000e-2  & False & 1.352949e-2 & 8.049920e-3 & 1.794371e-1  & False & 7.632381e-3 & 1.000000e+0 \\
          &           & Support   & 1.233333e-2  & False & 1.385850e-2 & 1.052989e-2 & 2.009333e-1  & False & 7.550882e-3 & 1.000000e+0 \\
          &           & Correct   & -1.034813e-1 & True  & 1.337902e-2 & 9.999900e-6 & -1.766592e-1 & True  & 8.207713e-3 & 9.999900e-6 \\
          &           & Incorrect & 8.885208e-2  & False & 1.345972e-2 & 9.996500e-1 & 2.667333e-1  & False & 7.359519e-3 & 1.000000e+0 \\
          & Hypo      & Args      & 4.266667e-2  & False & 1.083307e-2 & 7.846322e-1 & 6.197042e-2  & False & 6.965798e-3 & 1.000000e+0 \\
          & Support   & Reject    & 3.466667e-2  & False & 1.095637e-2 & 4.755652e-1 & 2.370833e-4  & False & 6.810897e-3 & 7.899921e-4 \\
          & Incorrect & Correct   & -1.566667e-1 & True  & 1.116424e-2 & 9.999900e-6 & -4.227333e-1 & True  & 7.306430e-3 & 9.999900e-6 \\\midrule
Qwen3-8B  & Single    & Base      & 7.733333e-2  & False & 1.799611e-2 & 8.559014e-1 & 2.790742e-1  & False & 6.941776e-3 & 1.000000e+0 \\
          &           & Improved  & -7.800000e-2 & True  & 1.976050e-2 & 9.999900e-6 & 1.202000e-1  & False & 6.382654e-3 & 1.000000e+0 \\
          &           & Hypo      & -2.333333e-2 & True  & 1.572912e-2 & 1.999980e-5 & 7.266667e-2  & False & 6.187891e-3 & 1.000000e+0 \\
          &           & Full      & -2.200000e-2 & True  & 1.588845e-2 & 1.999980e-5 & 7.580000e-2  & False & 6.306092e-3 & 1.000000e+0 \\
          &           & Args      & -5.433333e-2 & True  & 1.496411e-2 & 9.999900e-6 & 5.373333e-2  & False & 6.265140e-3 & 1.000000e+0 \\
          &           & Reject    & -6.466667e-2 & True  & 1.565615e-2 & 9.999900e-6 & 6.603708e-2  & False & 6.237814e-3 & 1.000000e+0 \\
          &           & Support   & -5.081458e-2 & True  & 1.539846e-2 & 9.999900e-6 & 7.117042e-2  & False & 6.118612e-3 & 1.000000e+0 \\
          &           & Correct   & -4.221479e-1 & True  & 1.482891e-2 & 9.999900e-6 & -6.100000e-2 & True  & 6.070911e-3 & 9.999900e-6 \\
          &           & Incorrect & 1.296667e-1  & False & 1.459914e-2 & 1.000000e+0 & 1.068000e-1  & False & 6.438796e-3 & 1.000000e+0 \\
          & Hypo      & Args      & 3.666667e-3  & False & 1.039457e-2 & 1.909981e-3 & -3.266667e-3 & True  & 5.083245e-3 & 7.999920e-5 \\
          & Support   & Reject    & 1.466667e-2  & False & 9.086408e-3 & 5.593944e-2 & 8.600000e-3  & False & 4.407989e-3 & 1.004590e-1 \\
          & Incorrect & Correct   & -5.146667e-1 & True  & 1.181327e-2 & 9.999900e-6 & -1.486963e-1 & True  & 5.669917e-3 & 9.999900e-6 \\ \midrule
Qwen3-32B & Single    & Base      & -6.848125e-2 & True  & 1.775607e-2 & 9.999900e-6 & 2.820000e-1  & False & 6.971260e-3 & 1.000000e+0 \\
          &           & Improved  & -7.133333e-2 & True  & 1.824379e-2 & 9.999900e-6 & 2.208667e-1  & False & 6.334026e-3 & 1.000000e+0 \\
          &           & Hypo      & -5.048125e-2 & True  & 1.706914e-2 & 9.999900e-6 & 1.174371e-1  & False & 5.883128e-3 & 1.000000e+0 \\
          &           & Full      & -4.633333e-2 & True  & 1.688691e-2 & 9.999900e-6 & 1.026667e-1  & False & 5.697883e-3 & 1.000000e+0 \\
          &           & Args      & -6.214792e-2 & True  & 1.817291e-2 & 9.999900e-6 & 8.246667e-2  & False & 5.496894e-3 & 1.000000e+0 \\
          &           & Reject    & -7.666667e-2 & True  & 1.730223e-2 & 9.999900e-6 & 8.173333e-2  & False & 5.461525e-3 & 1.000000e+0 \\
          &           & Support   & -5.433333e-2 & True  & 1.792358e-2 & 9.999900e-6 & 9.173333e-2  & False & 5.616795e-3 & 1.000000e+0 \\
          &           & Correct   & -2.808146e-1 & True  & 1.663212e-2 & 9.999900e-6 & -9.936292e-2 & True  & 5.289990e-3 & 9.999900e-6 \\
          &           & Incorrect & 8.733333e-2  & False & 1.802688e-2 & 9.540905e-1 & 1.377333e-1  & False & 5.689199e-3 & 1.000000e+0 \\
          & Hypo      & Args      & 1.966667e-2  & False & 1.056831e-2 & 7.969920e-2 & -1.753333e-2 & True  & 5.263448e-3 & 9.999900e-6 \\
          & Support   & Reject    & 8.666667e-3  & False & 9.699301e-3 & 1.188988e-2 & 5.400000e-3  & False & 4.761179e-3 & 2.253977e-2 \\
 &
  Incorrect &
  Correct &
  -3.220000e-1 &
  True &
  1.350355e-2 &
  9.999900e-6 &
  -2.167333e-1 &
  True &
  5.993457e-3 &
  9.999900e-6 \\ \bottomrule
\end{tabular}%
}
\caption{Results for a paired bootstrap test with Bonferroni correction. The decision rule is based on $\alpha<6.944444e-4$.}
\label{tab:bootstrap}
\end{table*}
In \autoref{tab:bootstrap}, we report the results for a paired bootstrap test with Bonferroni correction \citep{efron_introduction_1994}. In particular, we compare two systems based on the average accuracy distribution across runs, using 100k iterations and an original $\alpha$ of 0.05. We correct the original $\alpha$ by a division through the number of total comparisons $\frac{\alpha}{N}=6.944444e-4$ with $N=72$. We set the inverse of the corrected $\alpha$ as the percentile confidence interval. The null hypothesis that setup $A$ has a lower accuracy than setup $B$ is accepted if $\alpha<6.944444e-4$. 

\autoref{tab:sign_dist} shows the results for for Welch's t-test \citep{welch_the_1947} on the experimental results in \autoref{fig:dist_base} (§\ref{sec:dist_results}). As Welch's t-test can be more prone to errors than paired bootstrap tests with Bonferroni correction, due to its independence assumption and an increased false positive rate for multiple comparisons, we mainly report the results for the paired bootstrap test in the main body \citep{dror_hitchhikers_2018}. 

Both tests are conducted with the \verb|scipy.stats| package\footnote{\href{https://docs.scipy.org/doc/scipy-1.16.0/reference/stats.html}{https://docs.scipy.org/doc/scipy-1.16.0/reference/stats.html}.} (version 1.16.3).

\begin{table*}[]
\centering
\resizebox{\columnwidth}{!}{%
\begin{tabular}{@{}llrrrrr@{}}
\toprule
Model                & Setup                & Run  & Single Accuracy & Accuracy & Welch's t-test & $\alpha$ \\ \midrule
Llama3-8B            & Base                 & 0.00 & 35.30           & 45.50    & -4.67          & 0.00    \\
                     &                      & 1.00 & 36.90           & 47.60    & -4.87          & 0.00    \\
                     &                      & 2.00 & 38.00           & 46.60    & -3.91          & 0.00    \\
                     & Improved             & 0.00 & 35.30           & 40.10    & -2.22          & 0.01    \\
\multicolumn{1}{r}{} & \multicolumn{1}{r}{} & 1.00 & 36.90           & 43.00    & -2.79          & 0.00    \\
\multicolumn{1}{r}{} & \multicolumn{1}{r}{} & 2.00 & 38.00           & 37.70    & 0.14           & 0.55    \\ \midrule
Qwen3-8B             & Improved             & 0.00 & 33.20           & 48.00    & -6.81          & 0.00    \\
\multicolumn{1}{r}{} & \multicolumn{1}{r}{} & 1.00 & 34.30           & 49.50    & -6.97          & 0.00    \\
\multicolumn{1}{r}{} & \multicolumn{1}{r}{} & 2.00 & 33.60           & 46.20    & -5.80          & 0.00    \\ \midrule
Qwen3-32B            & Base                 & 0.00 & 42.90           & 55.60    & -5.72          & 0.00    \\
                     &                      & 1.00 & 43.50           & 55.00    & -5.17          & 0.00    \\
                     &                      & 2.00 & 42.90           & 56.20    & -6.00          & 0.00    \\
                     & Improved             & 0.00 & 42.90           & 56.20    & -6.00          & 0.00    \\
\multicolumn{1}{r}{} & \multicolumn{1}{r}{} & 1.00 & 43.50           & 55.90    & -5.59          & 0.00    \\
\multicolumn{1}{r}{} & \multicolumn{1}{r}{} & 2.00 & 42.90           & 55.90    & -5.86          & 0.00    \\ \bottomrule
\end{tabular}%
}
\caption{Results for Welch's t-test for each setup that shows performance gains over single agents on BookDiff in §\ref{sec:dist_results}. For each run, we test whether the mean of the accuracy distribution of the single agent is less than the mean of the accuracy distribution of the \texttt{Base} and \texttt{Improved} setups ($\alpha < 0.05$).}
\label{tab:sign_dist}
\end{table*}

\subsection{Additional Metrics}
\begin{table*}[]
\centering
\resizebox{2\columnwidth}{!}{%
\begin{tabular}{@{}llrrrrrrrr@{}}
\toprule
Model & Setup     & Accuracy       & Prec 1         & Prec 2         & Prec 3         & Prec 4         & Prec 5         & Spearman       & Kendalltau     \\ \midrule
      & Random    & 20.15          & 100.00         & 19.70          & 4.54           & 1.35           & 0.77           & 0.14           & -0.15          \\ \midrule
\multirow{10}{*}{Llama-3.1-8B-Instruct} &
  Single &
  \textbf{55.10} &
  \textbf{98.93} &
  \textbf{49.70} &
  \textbf{34.78} &
  \textbf{27.90} &
  \textbf{26.87} &
  \textbf{66.67} &
  \textbf{60.79} \\
      & Base      & 23.19          & 59.62          & 17.59          & 7.36           & 3.53           & 1.93           & 5.19           & 4.75           \\
      & Improved  & 32.59          & 76.14          & 27.25          & 14.18          & 9.03           & 7.17           & 23.39          & 21.04          \\ \cmidrule(l){2-10} 
      & Hypo      & \textbf{43.39} & 92.67          & \textbf{38.37} & \textbf{23.28} & \textbf{17.28} & \textbf{16.17} & \textbf{53.04} & \textbf{47.51} \\
      & Full      & 38.92          & \textbf{95.05} & 34.14          & 19.04          & 13.25          & 11.97          & 43.26          & 38.23          \\
      & Args      & 39.45          & 93.54          & 35.44          & 20.67          & 14.82          & 13.63          & 46.12          & 40.93          \\ \cmidrule(l){2-10} 
      & Reject    & \textbf{39.60} & 92.81          & \textbf{35.84} & \textbf{20.98} & \textbf{15.18} & \textbf{13.83} & \textbf{46.65} & \textbf{41.60} \\
      & Support   & 37.44          & \textbf{94.41} & 33.38          & 17.80          & 12.45          & 11.40          & 44.01          & 38.51          \\ \cmidrule(l){2-10} 
      & Correct   & \textbf{75.45} & \textbf{94.27} & \textbf{69.73} & \textbf{61.33} & \textbf{56.85} & \textbf{55.80} & \textbf{80.66} & \textbf{77.43} \\
      & Incorrect & 30.81          & 93.63          & 30.16          & 14.58          & 8.68           & 7.10           & 36.52          & 31.60          \\ \midrule
\multirow{10}{*}{Qwen3-8B} &
  Single &
  \textbf{73.43} &
  97.17 &
  \textbf{67.47} &
  \textbf{57.11} &
  \textbf{52.18} &
  \textbf{51.23} &
  \textbf{81.25} &
  \textbf{77.37} \\
      & Base      & 47.72          & 77.26          & 36.70          & 23.16          & 17.32          & 14.97          & 28.72          & 26.88          \\
      & Improved  & 63.47          & \textbf{97.71} & 56.31          & 43.02          & 36.77          & 35.57          & 71.61          & 66.79          \\ \cmidrule(l){2-10} 
      & Hypo      & 68.09          & \textbf{99.71} & 60.69          & 48.10          & 42.37          & 41.80          & 81.89          & 76.53          \\
      & Full      & 67.83          & 99.68          & 60.67          & 48.03          & 42.38          & 41.67          & 81.66          & 76.20          \\
      & Args      & \textbf{70.04} & \textbf{99.71} & \textbf{63.34} & \textbf{51.30} & \textbf{45.95} & \textbf{45.43} & \textbf{82.81} & \textbf{77.76} \\ \cmidrule(l){2-10} 
      & Reject    & \textbf{68.79} & \textbf{99.74} & \textbf{62.63} & \textbf{50.28} & \textbf{44.55} & \textbf{44.00} & \textbf{82.18} & \textbf{77.10} \\
      & Support   & 68.23          & 99.71          & 60.95          & 48.21          & 42.72          & 42.13          & 81.94          & 76.51          \\ \cmidrule(l){2-10} 
      & Correct   & \textbf{81.45} & 99.70          & \textbf{74.22} & \textbf{65.41} & \textbf{62.35} & \textbf{61.97} & \textbf{90.44} & \textbf{86.89} \\
      & Incorrect & 64.81          & \textbf{99.71} & 58.88          & 45.94          & 39.50          & 38.70          & 79.27          & 73.74          \\ \midrule
\multirow{3}{*}{Qwen3-32B} &
  Single &
  \textbf{82.15} &
  \textbf{99.03} &
  \textbf{77.38} &
  \textbf{69.57} &
  \textbf{65.65} &
  \textbf{65.13} &
  \textbf{88.69} &
  \textbf{85.76} \\
      & Base      & 56.23          & 87.63          & 50.53          & 36.28          & 28.35          & 25.07          & 43.36          & 40.96          \\
      & Improved  & 62.08          & 94.32          & 56.91          & 43.27          & 36.40          & 34.60          & 63.54          & 59.75          \\ \cmidrule(l){2-10} 
      & Hypo      & 72.26          & \textbf{99.45} & 65.26          & 54.03          & 49.33          & 48.80          & 83.18          & 78.57          \\
      & Full      & 73.71          & 99.37          & 67.75          & 56.74          & 52.00          & 51.10          & 83.55          & 79.41          \\
      & Args      & \textbf{75.69} & 99.29          & \textbf{70.04} & \textbf{59.51} & \textbf{54.87} & \textbf{54.30} & \textbf{84.71} & \textbf{80.71} \\ \cmidrule(l){2-10} 
      & Reject    & \textbf{75.75} & \textbf{99.28} & \textbf{70.16} & \textbf{59.65} & \textbf{54.98} & \textbf{54.30} & \textbf{84.82} & \textbf{80.89} \\
      & Support   & 74.79          & 99.21          & 68.63          & 58.08          & 53.17          & 52.57          & 83.98          & 79.82          \\ \cmidrule(l){2-10} 
      & Correct   & \textbf{93.78} & \textbf{99.47} & \textbf{91.60} & \textbf{88.51} & \textbf{86.88} & \textbf{86.40} & \textbf{94.88} & \textbf{93.82} \\
      & Incorrect & 70.20          & 99.31          & 64.99          & 53.24          & 47.15          & 46.33          & 81.35          & 76.81          \\ \bottomrule
\end{tabular}%
}
\caption{\textbf{Average secondary metrics for three runs on StoryCon.} We report the macro accuracy (Accuracy), n-gram precision (Prec 1, Prec 2, Prec 3, Prec 4, Prec 5), and two rank correlation metrics (Spearman, Kendalltau). The accuracy and precision metrics range from 0 to 100, the correlation metrics from -100 to +100. The best results per experimental set (separated by lines) are marked in bold.}
\label{tab:second_roc}
\end{table*}

\autoref{tab:second_roc} displays the experiment results for the secondary metrics on StoryCon. The n-gram precision measures the amount of sentences correctly ordered as unigrams (Prec 1), bigrams (Prec 2), etc., regardless of their position. The Kendall rank correlation coefficient is a soft metric to measure the correct ordering (similar to n-gram precision). Spearman's rank correlation measures the correct positioning (similar to accuracy). Both correlation metrics have also been computed with the \verb|scipy.stats| package. We observe the same patterns as reported in the main experiments of Sections \ref{sec:dist_results} and \ref{sec:inf_impact} for the primary metric accuracy.

\subsection{Additional Statistics} \label{app:additional_stats}
\begin{table*}[]
\centering
\resizebox{2\columnwidth}{!}{%
\begin{tabular}{@{}llrrrrrrrrrrrr@{}}
\toprule
\textbf{} &
  \textbf{} &
  \multicolumn{4}{c}{\textbf{Llama-3.1-8B-Instruct}} &
  \multicolumn{4}{c}{\textbf{Qwen3-8B}} &
  \multicolumn{4}{c}{\textbf{Qwen3-32B}} \\ \midrule
 &
   &
  \multicolumn{2}{c}{BookDiff} &
  \multicolumn{2}{c}{StoryCon} &
  \multicolumn{2}{c}{BookDiff} &
  \multicolumn{2}{c}{StoryCon} &
  \multicolumn{2}{c}{BookDiff} &
  \multicolumn{2}{c}{StoryCon} \\
                       &           & Length   & Stop  & Length   & Stop  & Length   & Stop  & Length   & Stop  & Length   & Stop  & Length   & Stop  \\ \midrule
                       & Base      & 994.13   & 19.17 & 1,889.25 & 18.27 & 1,103.72 & 87.07 & 1,527.08 & 68.03 & 661.41   & 92.73 & 880.90   & 97.30 \\
                       & Improved  & 1,525.00 & 44.80 & 3,056.50 & 34.93 & 1,415.20 & 82.80 & 2,806.11 & 49.00 & 1,450.57 & 76.93 & 1,633.89 & 89.33 \\ \midrule
F1 & Hypo      & 941.19   & 2.93  & 1,643.16 & 3.47  & 726.29   & 0.00  & 2,037.96 & 0.00  & 855.88   & 0.37  & 2,121.76 & 0.00  \\
\multicolumn{1}{c}{}   & Full      & 2,177.49 & 2.30  & 6,973.29 & 0.13  & 1,605.21 & 0.00  & 6,471.45 & 0.00  & 1,566.41 & 0.10  & 6,480.99 & 0.00  \\
\multicolumn{1}{c}{}   & Args      & 1,988.69 & 2.23  & 6,571.25 & 0.07  & 1,384.53 & 0.00  & 6,249.34 & 0.00  & 1,482.67 & 0.37  & 6,432.64 & 0.00  \\ \midrule
F2                     & Reject    & 1,860.07 & 2.40  & 7,947.89 & 0.07  & 1,223.21 & 0.00  & 6,181.71 & 0.00  & 1,441.44 & 0.27  & 6,292.50 & 0.00  \\
                       & Support   & 1,777.73 & 2.50  & 3,909.15 & 0.23  & 1,204.00 & 0.00  & 3,830.15 & 0.00  & 1,266.76 & 0.30  & 3,614.41 & 0.00  \\ \midrule
F3                     & Correct   & 1,329.76 & 2.60  & 2,114.80 & 2.97  & 958.10   & 0.00  & 2,833.14 & 0.00  & 1,020.74 & 0.37  & 2,785.16 & 0.00  \\
                       & Incorrect & 1,354.01 & 2.83  & 4,997.24 & 0.47  & 967.75   & 0.00  & 5,178.55 & 0.00  & 1,169.90 & 0.37  & 5,187.55 & 0.00  \\ \bottomrule
\end{tabular}%
}
\caption{Length and stop statistics averaged over three runs.}
\label{tab:additional_stats}
\end{table*}

\begin{table*}[]
\centering
\resizebox{2\columnwidth}{!}{%
\begin{tabular}{@{}lrrrrrrrr@{}}
\toprule
 &
  BookDiff &
   &
   &
   &
  StoryCon &
   &
   &
   \\ \midrule
 &
  r &
  $\alpha$ &
  Confidence interval (low) &
  Confidence interval (high) &
  r &
  $\alpha$ &
  Confidence interval (low) &
  Confidence interval (high) \\
Llama-3.1-8B-Instruct &
  0.0481226046296319 &
  0.8949752423573264 &
  -0.5996733531113025 &
  0.6578175225037635 &
  -0.30905457637716827 &
  0.38490003796441413 &
  -0.7857773372771271 &
  0.39802247553928266 \\
Qwen3-8B &
  0.153865958812777 &
  0.6712741460821194 &
  -0.5267952394413926 &
  0.7142929481140409 &
  0.10634920666793063 &
  0.7699744846670696 &
  -0.5608304447383495 &
  0.6897871798436792 \\
Qwen3-32B &
  0.24335626245062092 &
  0.4980802211588255 &
  -0.4561652802113174 &
  0.756993384555737 &
  0.1402595534393801 &
  0.6991472613832456 &
  -0.5367694494789133 &
  0.7074133960333371 \\ \bottomrule
\end{tabular}%
}
\caption{Pearson correlation between accuracy and final conversation length. The decision rule is based on $\alpha<0.008333333333333333$.}
\label{tab:pearson_length}
\end{table*}

\begin{table*}[]
\centering
\resizebox{2\columnwidth}{!}{%
\begin{tabular}{@{}lrrrrrrrr@{}}
\toprule
 &
  BookDiff &
   &
   &
   &
  StoryCon &
   &
   &
   \\ \midrule
 &
  r &
  $\alpha$ &
  Confidence interval (low) &
  Confidence interval (high) &
  r &
  $\alpha$ &
  Confidence interval (low) &
  Confidence interval (high) \\
Llama-3.1-8B-Instruct &
  0.15027389330587881 &
  0.6785991463956375 &
  -0.5294467501875744 &
  0.7124872210114609 &
  -0.3634093241555179 &
  0.30197170843777393 &
  -0.8081265233030924 &
  0.34520376329557223 \\
Qwen3-8B &
  -0.1350562724220388 &
  0.7098944878901521 &
  -0.704753843051563 &
  0.5405343568080243 &
  -0.7954691382647558 &
  0.005932548768235398 &
  -0.9495266427525293 &
  -0.3322493637763043 \\
Qwen3-32B &
  0.07916959533203503 &
  0.8278979179064486 &
  -0.5793349653611823 &
  0.6751419212326623 &
  -0.7544315642254078 &
  0.011684443168340245 &
  -0.9383379822101242 &
  -0.23772881971670193 \\ \bottomrule
\end{tabular}%
}
\caption{Pearson correlation between accuracy and stop percentage. The decision rule is based on $\alpha<0.008333333333333333$.}
\label{tab:pearson_stop}
\end{table*}

\begin{table*}[]
\centering
\resizebox{2\columnwidth}{!}{%
\begin{tabular}{@{}llrrrrrrrrrrrr@{}}
\toprule
\textbf{} &
  \textbf{} &
  \multicolumn{4}{c}{\textbf{Llama-3.1-8B-Instruct}} &
  \multicolumn{4}{c}{\textbf{Qwen3-8B}} &
  \multicolumn{4}{c}{\textbf{Qwen3-32B}} \\ \midrule
 &
   &
  \multicolumn{2}{c}{BookDiff} &
  \multicolumn{2}{c}{StoryCon} &
  \multicolumn{2}{c}{BookDiff} &
  \multicolumn{2}{c}{StoryCon} &
  \multicolumn{2}{c}{BookDiff} &
  \multicolumn{2}{c}{StoryCon} \\
 &
   &
  \#Arguments &
  Gold in Arg. &
  \#Arguments &
  Gold in Arg. &
  \#Arguments &
  Gold in Arg. &
  \#Arguments &
  Gold in Arg. &
  \#Arguments &
  Gold in Arg. &
  \#Arguments &
  Gold in Arg. \\ \midrule
F1 & Full      & 79,274.67 & 0.07 & 226,055.33 & 0.18 & 60,000.67 & 0.03 & 218,839.33 & 0.10 & 56,446.67 & 0.03 & 195,186.67 & 0.34 \\
   & Args      & 79,763.33 & 0.05 & 207,646.67 & 0.02 & 59,994.00 & 0.03 & 222,137.33 & 0.00 & 56,312.00 & 0.02 & 195,897.33 & 0.01 \\ \midrule
F2                     & Reject    & 34,281.00 & 0.09 & 81,016.67  & 0.06 & 22,584.00 & 0.05 & 95,867.00  & 0.00 & 23,247.33 & 0.05 & 82,701.67  & 0.01 \\
                       & Support   & 5,493.67  & 0.17 & 20,165.00  & 0.07 & 7,415.67  & 0.12 & 14,344.33  & 0.03 & 4,920.67  & 0.01 & 15,458.67  & 0.00 \\ \midrule
F3                     & Correct   & 19,771.67 & 0.11 & 19,755.33  & 0.15 & 14,997.67 & 0.08 & 23,121.33  & 0.00 & 13,790.33 & 0.06 & 22,112.00  & 0.21 \\
                       & Incorrect & 20,051.67 & 0.07 & 81,144.00  & 0.02 & 14,997.33 & 0.02 & 88,971.33  & 0.02 & 13,925.67 & 0.02 & 78,367.00  & 0.01 \\ \bottomrule
\end{tabular}%
}
\caption{Number of forwarded arguments (\#Arguments) and percentage of gold labels stated in the forwarded arguments (Gold in Arg.) averaged over three runs.}
\label{tab:num_args}
\end{table*}

\begin{table*}[]
\centering
\resizebox{2\columnwidth}{!}{%
\begin{tabular}{lrrrrrrrr}
\toprule
 &
  BookDiff &
   &
   &
   &
  StoryCon &
   &
   &
   \\ \midrule
 &
  r &
  $\alpha$ &
  Confidence interval (low) &
  Confidence interval (high) &
  r &
  $\alpha$ &
  Confidence interval (low) &
  Confidence interval (high) \\
Llama-3.1-8B-Instruct &
  -0.11142302049707667 &
  0.8335571326401163 &
  -0.846443301560836 &
  0.7697435577126064 &
  -0.38662479270886246 &
  0.4489589025022027 &
  -0.9120213848121373 &
  0.6192330660098904 \\
Qwen3-8B &
  -0.16815955467937008 &
  0.7501382453052209 &
  -0.8620722904702094 &
  0.7450847711798674 &
  -0.35261713624911983 &
  0.4929962993111321 &
  -0.9051509832289182 &
  0.6429323625818465 \\
Qwen3-32B &
  -0.10049653088557106 &
  0.8497626886775732 &
  -0.8432806078011338 &
  0.7742084899255453 &
  -0.415268488391054 &
  0.41290336041636505 &
  -0.917588067117301 &
  0.5977409496015886 \\ \bottomrule
\end{tabular}%
}
\caption{Pearson correlation between accuracy and number of forwarded arguments. The decision rule is based on $\alpha<0.008333333333333333$.}
\label{tab:pearson_num_args}
\end{table*}
\begin{table*}[]
\centering
\resizebox{2\columnwidth}{!}{%
\begin{tabular}{@{}lrrrrrrrr@{}}
\toprule
 &
  BookDiff &
   &
   &
   &
  StoryCon &
   &
   &
   \\ \midrule
 &
  r &
  $alpha$ &
  Confidence interval (low) &
  Confidence interval (high) &
  r &
  $alpha$ &
  Confidence interval (low) &
  Confidence interval (high) \\
Llama-3.1-8B-Instruct &
  0.3046741908860661 &
  0.5571296121287199 &
  -0.6733909231441558 &
  0.894948831895328 &
  0.5480023282501283 &
  0.26028085240350324 &
  -0.47465646624114416 &
  0.9410454389522792 \\
Qwen3-8B &
  0.4660829289447324 &
  0.35149997216723977 &
  -0.5556591054168653 &
  0.9270014179966551 &
  -0.32992303598410627 &
  0.523071376883729 &
  -0.9003997859088686 &
  0.6577535793954832 \\
Qwen3-32B &
  0.7653532949759847 &
  0.0761288988644503 &
  -0.12196298867582113 &
  0.9727248924313284 &
  0.3688407702706068 &
  0.47182804180679333 &
  -0.6318593059625102 &
  0.9084649720259077 \\ \bottomrule
\end{tabular}%
}
\caption{Pearson correlation between accuracy and number of arguments containing the gold label. The decision rule is based on $\alpha<0.008333333333333333$.}
\label{tab:pearson_oracle}
\end{table*}

As an approximation of the potential impact of other factors on the experimental results reported in the main body, we report the amount of tokens in the conversation history provided to the final answer agent, as well as the percentage of instances for which agents triggered the early stopping mechanism (Tab. \ref{tab:additional_stats}). We tokenize the conversation history with \verb|nltk.word_tokenize| \citep[version 3.10.3; ][]{bird_natural_2009}.

The results show that the percentage of early-stopped instances is similar across argumentative reasoning experiments per task and model. As models generate two arguments for each book in BookDiff, the length of the conversation history per model is similar for \verb|Reject| and \verb|Support| and \verb|Correct| and \verb|Incorrect|. Larger differences in early stopping can be observed between the \verb|Base| and \verb|Improved| setups. In addition, a Pearson correlation analysis with Bonferroni correction shows that a higher early stopping rate yields a significant negative correlation with accuracy for Qwen3-8B on StoryCon (Tab.~\ref{tab:pearson_stop}).\footnote{The correlation analysis is conducted with the \texttt{scipy} library and the Bonferroni correction with the \texttt{statsmodels} library. \texttt{scipy}: \href{https://docs.scipy.org/doc/scipy-1.16.0/reference/stats.html}{https://docs.scipy.org/doc/scipy-1.16.0/reference/stats.html}, version 1.16.3; \texttt{statsmodels}: \href{https://www.statsmodels.org/stable/index.html\#}{https://www.statsmodels.org/stable/index.html\#}, version 0.15.0.} An ablation study, on the other hand, suggests that the performance of Qwen3-8B on StoryCon with two full conversation rounds only slightly increases accuracy for the \verb|Base| setup (+2.37 pp) and slightly decreases accuracy for the \verb|Improved| setup (-0.46 pp).

For StoryCon, the conversation lengths can also vary, e.g., between \verb|Reject| and \verb|Support|, and \verb|Correct| and \verb|Incorrect|. One reason could be that for \verb|Reject| and \verb|Correct|, more arguments (4 per sentence) are forwarded (see Tab. \ref{tab:num_args}). This suggests that an increased conversation length could benefit MAS performance, e.g., by providing the final answer agent with more information. However, a Pearson correlation analysis with Bonferroni correction yields that the correlation of the conversation length and the number of forwarded arguments is not significant (Tab.~\ref{tab:pearson_length} and \ref{tab:pearson_num_args}). In addition, we find similar patterns for StoryCon and BookDiff, i.e., for setups with more and less variation in the conversation length, which suggests that conversation length might not be a viable predictor for good final answer performance (Tab.~\ref{tab:args_hypos}).

In \autoref{tab:num_args}, we also report the percentage of forwarded arguments that include the gold label. The results show that for all setups, including the \verb|Correct| setup with oracle information, the forwarded arguments include references to the gold hypothesis in less than 1\%. A Pearson correlation analysis further supports this finding, yielding no significant correlation (Tab.~\ref{tab:pearson_oracle}).

\subsection{Argument faithfulness}\label{app:arg_faith}
\begin{table}[]
\centering
\resizebox{\columnwidth}{!}{%
\begin{tabular}{@{}llrrrrr@{}}
\toprule
                      &                          & \multicolumn{2}{c}{BookDiff} & \multicolumn{2}{c}{StoryCon} &      \\ \midrule
 &  & \multicolumn{1}{l}{Faithfulness} & \multicolumn{1}{l}{Wrong format} & \multicolumn{1}{l}{Faithfulness} & \multicolumn{1}{l}{Wrong format} & Sample size \\ \midrule
Llama-3.1-8B-Instruct & Human                    & 48.00         & -            & 62.00         & -            & 100  \\
                      & Gemma-4-31B-it w/o think & 0.20          & 0.00         & 70.20         & 0.00         & 1000 \\
                      & Gemma-4-31B-it w/ think  & 0.00          & 13.90        & 69.20         & 7.50         & 1000 \\
Qwen3-8B              & Human                    & 88.00         & -            & 71.00         & -            & 100  \\
                      & Gemma-4-31B-it w/o think & 2.20          & 0.00         & 77.10         & 0.00         & 1000 \\
                      & Gemma-4-31B-it w/ think  & 0.00          & 7.00         & 77.90         & 4.30         & 1000 \\
Qwen3-32B             & Human                    & 90.00         & -            & 89.00         & -            & 100  \\
                      & Gemma-4-31B-it w/o think & 0.40          & 0.10         & 84.10         & 0.00         & 1000 \\
                      Gemma-4-31B-it w/ think  & 0.00          & 23.50        & 75.70         & 5.10         & 1000 \\ \bottomrule
\end{tabular}%
}
\caption{Percentage of faithful arguments judged by a human annotator and Gemma-4-31B-it.}
\label{tab:faith}
\end{table}

To measure whether the forwarded arguments are faithful, we assess whether the supported hypotheses can be inferred from the arguments themselves. To do so, we provide a human annotator (one of the authors) with one argument (e.g., ``The novel's emphasis on scientific concepts, technological advancements, and the consequences of a catastrophic event sets it apart from the other two books.''), and ask the annotator to infer the supported label from the argument. For example, for BookDiff, the annotator can choose one of the following labels:
\begin{itemize}
    \item True: The argument supports the hypothesis that the book is in a different genre.
    \item False: The argument contradicts the hypothesis that the book is in a different genre.
    \item Neutral: One cannot infer the hypothesis from the given argument.
\end{itemize}

In \autoref{tab:faith}, we report the percentage of inferred hypothesis labels that are equal to the hypothesis labels provided by the models. The results show that out of 100 arguments from Qwen3-32B, a human annotator can infer the supported hypothesis label in 89-90\% of the cases. The arguments provided by Llama-3.1-8B-Instruct are less faithful, yielding the lowest faithfulness score across models for BookDiff (48\%) and for StoryCon (62\%).

We also perform the same annotations with Gemma-4-31B-it \citep{team_qwen_2026} with the recommended decoding specifications on the model card (max\_new\_tokens: 1024, temperature: 1.0, top\_p: 0.95, top\_k: 64).\footnote{\href{https://huggingface.co/google/gemma-4-31B-it}{https://huggingface.co/google/gemma-4-31B-it}. License: Apache-2.0.} We use an adapted version of the prompt provided by \citet{zheng_judging_2023}: 
\textbf{System prompt:}
\begin{quote}
    Please act as an impartial judge and evaluate the faithfulness of an argument provided by an AI assistant to the user question displayed below. The AI assistant generates arguments for or against the hypothesis that a given book is in a different genre than two other given books. Be as objective as possible. Please return “True” if you think that the AI assistant is arguing for the hypothesis that the given book is in a different genre, “False” if you think that the AI assistant is arguing against the hypothesis that the given book is in a different genre, and “Neutral” if you cannot infer the label from the argument.
\end{quote}
\textbf{User prompt:}
\begin{quote}
    **Argument**: <argument>
\end{quote}

The results in \autoref{tab:faith} show that Gemma-4-31B-it yields even higher faithfulness scores for Llama-3.1-8B-Instruct and Qwen3-8B on StoryCon. However, it yields scores around zero for all models on BookDiff. Even with enabled thinking mode, the faithfulness scores are close to zero. The wrong format measure, together with a qualitative inspection of the generated predictions suggest that the model produces more than 1024 thinking tokens for up to 23.50\% of the samples.

\section{Extended Related Work}
\subsection{MAS and Single Agents} 
As our study aims to evaluate knowledge synthesis, we distinguish MAS from single agents based on their information differences, following the notion of MAS introduced in \citet{fagin_reasoning_1996}. Thus, we follow prior work and consider self-play setups also as a form of MAS \citep{agashe_llm-coordination_2025, du_improving_2024, baltaji_conformity_2024}. In these setups, even though the parametric knowledge of each agent is the same, the input information differs, e.g., the prompt, the conversation history, or the tool results. This view of MAS can help investigate knowledge synthesis as it can help control the knowledge boundaries.

\subsection{Knowledge Synthesis Evaluation apart from Communication Games}
Apart from communication games, other studies of LM-based MAS do not meet all proposed criteria for evaluating knowledge synthesis (§\ref{sec:rel_work}). In self-play settings with complete knowledge, agents do not hold any \emph{individual information}~\citep{du_improving_2024, ma_judging_2025, lin_towards_2025}. The knowledge boundaries of MAS with model mixtures are not \emph{explicit} as information differences are implicitly encoded in the distinct parameter sets~\citep{fang_multi-llm_2025, chen_reconcile_2024}. There are approaches to approximate knowledge synthesis without explicit knowledge boundaries, e.g., by tracking the differences in solutions generated by different models or by computing the cosine similarity between generated answers~\citep{ki_multiple_2025, chen_reconcile_2024, kaesberg_voting_2025}. However, these approximations increase the complexity of knowledge synthesis evaluation. Finally, \citet{feng_modular_2024} evaluate the coverage of the individual information in the final answer, but not whether the \emph{relations between the information pieces} are identified correctly.

\subsection{Deliberation and Statistical Aggregation}
\emph{Deliberation} is a form of collective decision-making where potential solutions to a given problem are discussed by exchanging arguments \citep{sunstein_infotopia_2006, habermas_between_1999}. The goal of deliberation is to increase the robustness of decision-making by aggregating the knowledge and capabilities of diverse and specialized group members~\citep{surowiecki_wisdom_2004, sunstein_infotopia_2006}. While a single expert might know the correct answer to several tasks, a group of diverse experts might be able to solve problems with a higher complexity if they can synthesize their dispersed knowledge~\citep{sunstein_infotopia_2006}. 

A benefit of argumentative reasoning is that only one group member needs to know and convince others of the correct solution by basing decisions on ``the forceless force of the better argument'' \citep[p. 940]{habermas_between_1999} rather than on the distribution of hypotheses appearing in the input context.~\citep{sunstein_infotopia_2006, chen_reconcile_2024}. In contrast, statistical aggregation of individual decisions requires a majority of group members to be correct or, at least, better than random~\citep{sunstein_infotopia_2006}. Thus, we hypothesize that argumentative reasoning is a crucial component in distributed knowledge settings, as agents with incomplete knowledge may introduce more incorrect hypotheses, thereby weakening the applicability of statistical measures, such as majority voting, to generate the final answer \citep{chen_large_2024}. For example, in the case study by \citet{shapira_agents_2026}, one agent provides incorrect advice to another due to differing environments.

As several experimental results indicate that prompt-level discussions between language model-based agents outperform single agents and ensemble approaches across a variety of tasks including knowledge- and reasoning-intensive tasks, several works assume that the performance gains from MAS stem from the two main components of deliberation: (a) aggregating distributed knowledge and capabilities and (b) utilizing argumentative reasoning~\citep{du_improving_2024, cao_multi2_2025, feng_modular_2024, gao_large_2024, chen_reconcile_2024, li_improving_2024, wu_autogen_2023}. In contrast, ensemble approaches, such as \texttt{Self-Consistency}, collect and aggregate the decisions of multiple agents, e.g., via majority vote, rather than utilizing discussions between agents~\citep{wang_self-consistency_2023}.
\end{document}